\documentclass[10pt,a4paper]{article}
\usepackage{iftex}
\usepackage[T1]{fontenc}
\usepackage{amsmath,amssymb,amsthm,mathtools}
\usepackage{newtxtext,newtxmath}
\ifPDFTeX

\fi
\usepackage[margin=25mm,top=23mm,bottom=23mm,footskip=12mm]{geometry}
\usepackage{microtype,booktabs,array,enumitem,needspace}
\usepackage{tikz}
\usetikzlibrary{arrows.meta,decorations.pathreplacing}
\makeatletter
\def\ps@reading{%
  \def\@oddfoot{\hfil\normalfont\thepage\hfil}%
  \let\@evenfoot\@oddfoot
  \def\@oddhead{\normalfont\small\itshape
    \textcolor{black!65}{\rightmark}\hfil
    \textcolor{black!55}{Two-way complementation}}%
  \let\@evenhead\@oddhead
  \def\sectionmark##1{\markboth{}{\thesection\enspace ##1}}%
  \let\subsectionmark\@gobble}
\makeatother
\makeatletter
\renewcommand*\@seccntformat[1]{\csname the#1\endcsname.\hskip .55em\relax}
\renewcommand*\section{\@startsection{section}{1}{\z@}%
  {-2.4ex \@plus -.6ex \@minus -.3ex}{1.2ex \@plus .3ex}%
  {\normalfont\large\bfseries}}
\renewcommand*\subsection{\@startsection{subsection}{2}{\z@}%
  {-2ex \@plus -.5ex \@minus -.3ex}{.8ex \@plus .2ex}%
  {\normalfont\normalsize\bfseries}}
\makeatother
\usepackage{hyperref}
\definecolor{ink}{RGB}{25,63,111}
\definecolor{altink}{RGB}{132,57,31}
\title{The Exact State Complexity of Complementing\\[3pt]
  Two-Way Deterministic Finite Automata}
\author{Sudais Arif}
\date{}
\makeatletter
\renewcommand{\maketitle}{%
  \begingroup\centering
    {\LARGE\bfseries \@title\par}
    \vspace{.9em}
    {\large \@author\par}
    \smallskip
    {\small\itshape Carnegie Mellon University in Qatar\par}
  \endgroup}
\makeatother
\renewenvironment{abstract}
  {\noindent\rule{\linewidth}{.45pt}\par\smallskip
   \small\noindent\textbf{Abstract}\par\smallskip\noindent\ignorespaces}
  {\par\smallskip\noindent\rule{\linewidth}{.45pt}\par}
\hypersetup{colorlinks=true,linkcolor=ink,citecolor=ink,urlcolor=ink,
 bookmarksdepth=2,bookmarksnumbered=true,
 pdftitle={The Exact State Complexity of Complementing Two-Way Deterministic Finite Automata},
 pdfauthor={Sudais Arif},pdfsubject={Automata and formal languages},
 pdfkeywords={two-way deterministic finite automata, complementation, state complexity}}
\setlist{leftmargin=*,topsep=.4em,itemsep=.25em,parsep=0pt}
\setlist[enumerate,1]{label=\textup{(\roman*)}}
\makeatletter
\newcommand{\keepstart}[1]{\par\if@nobreak\else\needspace{#1\baselineskip}\fi}
\makeatother
\numberwithin{equation}{section}
\newtheorem{theorem}{Theorem}[section]
\newtheorem{lemma}[theorem]{Lemma}
\newtheorem{proposition}[theorem]{Proposition}
\newtheorem{corollary}[theorem]{Corollary}
\theoremstyle{definition}
\newtheorem{example}[theorem]{Example}
\AddToHook{env/lemma/before}{\keepstart{4}}
\AddToHook{env/theorem/before}{\keepstart{4}}
\AddToHook{env/proposition/before}{\keepstart{4}}
\AddToHook{env/corollary/before}{\keepstart{4}}
\newcommand{\head}[1]{\keepstart{3}\smallskip\noindent\textbf{#1.}\enspace\ignorespaces}

\newcommand{\LL}{\mathsf L}
\newcommand{\RR}{\mathsf R}
\newcommand{\scomp}{\operatorname{sc}}
\newcommand{\Sym}{\mathfrak S}
\newcommand{\Alt}{\mathfrak A}

\newcommand{\ex}{\mathbb E}

\newcommand{\dirA}{\mathsf A}
\newcommand{\dirB}{\mathsf B}
\newcommand{\OK}{\checkmark}
\newcommand{\fail}{\bot}
\newcommand{\floor}[1]{\lfloor #1\rfloor}
\newcommand{\ceil}[1]{\lceil #1\rceil}
\tikzset{arrow/.style={-{Stealth[length=2.1mm]},line width=.74pt},
         patha/.style={arrow,ink},pathb/.style={arrow,altink,densely dashed}}
\begin{document}
\pagestyle{reading}
\thispagestyle{plain}
\maketitle
\begin{abstract}
The worst-case cost of complementing an $n$-state two-way
deterministic finite automaton is $4n-3$ states for every
$n\ge12$. We use the model of Geffert, Mereghetti, and
Pighizzini. A final state accepts anywhere on the tape
and an infinite run rejects. We save three states in their
$4n$-state construction for every $n\ge1$, retaining the
guarantee that the complement halts. For the lower bound we
give a family over finite alphabets that grow with $n$.
Even a complementing automaton allowed to loop must use
all $4n-3$ states. We identify paths that carry permutations
of the original states and count the states these paths need
at a single cell. Verification code accompanies the finite
enumerations in the proof.
\end{abstract}

\section{Introduction}\label{sec:intro}

If an $n$-state automaton recognizes $L\subseteq\Sigma^*$, how
many states does an automaton of the same kind need to recognize
$\overline L=\Sigma^*\setminus L$?

For a complete one-way deterministic automaton, $n$ states suffice.
Simply exchange the final and nonfinal states.
Allowing the head to move in both directions leaves the class of
languages unchanged~\cite{RabinScott1959,Shepherdson1959}, but introduces
a second way of rejecting an input. A two-way deterministic finite
automaton (2DFA) may stop without accepting, or it may run forever.
On an input of the latter kind there is no last decision to reverse.

Sipser's method for halting space-bounded computations~\cite{Sipser1980}
gives a quadratic bound on the number of states in a complementing
2DFA. Geffert, Mereghetti, and Pighizzini (GMP) reduced this bound
to $4n$, independently of the size of the input alphabet. Their
automaton halts on every input~\cite[Theorem~3.3]{GMP}. In the same
paper they asked whether complementation can ever require even one
additional state~\cite[Section~6, p.~1186, problem~(e)]{GMP}.

In earlier work~\cite{Arif2026}, we gave examples over three letters
for which the two state complexities in the GMP model are $n$ and
$2n-1$, for every $n\ge23$. Here we allow the alphabet to grow with $n$.
We prove that $4n-3$ states are sufficient for every $n$ and
necessary in the worst case for every $n\ge12$.

\subsection{The model and the result}\label{sec:model}

A 2DFA is a five-tuple $A=(Q,\Sigma,\delta,s,F)$. Here $Q$ and
$\Sigma$ are finite sets, $s\in Q$, $F\subseteq Q$, and
\[
 \delta: Q\times(\Sigma\sqcup\{\LL,\RR\})
            \rightharpoonup Q\times\{-1,0,+1\}
\]
is a partial function. We call a pair $(q,a)$ a \emph{row}
of the transition table. The symbols $\LL$ and $\RR$ are distinct
endmarkers outside $\Sigma$.
On input $v$ the tape contains $\LL v\RR$, with cells numbered
$0,\ldots,|v|+1$. A configuration $(q,j)$ records the current state
and the position of the head. Initially it is $(s,0)$. If cell $j$
contains $a$ and $\delta(q,a)=(p,e)$, the next configuration is
$(p,j+e)$. No move takes the head off the tape.

The input is accepted as soon as the state belongs to $F$, on any
cell. We may therefore leave all rows of final states undefined.
A computation that never reaches a final state rejects, whether it
stops at an undefined transition or is infinite. We call the states
of $Q\setminus F$ \emph{working states}, or \emph{workers}. All
states are counted. These are the conventions of~\cite[Section~2]{GMP}.

Write $L(A)$ for the language of $A$. The \emph{state complexity}
$\scomp(L)$ of a regular language $L$ is the least number of states
of a 2DFA recognizing $L$. For $n\ge1$ put
\[
 C(n)=\max\{\,\scomp(\overline L):\ \Sigma\text{ finite},\
                 L\subseteq\Sigma^*\text{ regular},\ \scomp(L)\le n\,\}.
\]
The alphabet can vary, but is the same for $L$ and $\overline L$.
The uniform upper bound ensures the maximum exists.

\begin{theorem}\label{thm:main}
For every $n\ge12$, $C(n)=4n-3$. The value is unchanged if
we require $\scomp(L)=n$, if we require the complementing
automaton to halt on all inputs, or if we impose both conditions.
\end{theorem}

The upper bound holds for every $n\ge1$. For the lower bound a
single alphabet of $(2n)^{n-1}$ letters suffices at size $n$.
The theorem leaves open how small one can make this alphabet and
how far one can lower the threshold $12$. We will also see that
the same exact bound holds for making a 2DFA halt on all inputs
while preserving its language (Corollary~\ref{cor:halting}).

\subsection{Related work}
For background see Pighizzini~\cite{Pighizzini2012} and, for
other operations, Jir\'askov\'a and Okhotin~\cite{JiraskovaOkhotin2017}.
In our earlier examples~\cite{Arif2026} each state can be entered
in just one direction. Two copies per state then suffice to search
for predecessors, as in the graph-walking construction of Kunc and
Okhotin~\cite[Lemma~4]{kuncokhotin2020}, also given
in~\cite[Lemma~8]{martynovaokhotin2021}. Here a worker can travel
in either direction, even on neighboring cells.

Large alphabets also occur in Sakoda and Sipser's one-way
liveness problem~\cite{SakodaSipser1978}. Kapoutsis~\cite{Kapoutsis2018}
studied the 2DFA cost on inputs of length two and three.
Recent preprints give exponential lower bounds for recognizing
one-way liveness by a 2DFA~\cite{OpenAILiveness2026} and for
complementing two-way \emph{nondeterministic} automata by machines
of the same kind~\cite{OpenAIComplementation2026}.

\subsection{Why four?}

The upper bound uses four states for each worker. To see where
they come from, fix the input and draw the graph of configurations.
At each vertex we need to look for predecessors on the left
and on the right. On either side we can be starting this search
or returning to it. We show how to recognize the end of the
walk using just the left endmarker and the remaining final state.

For the lower bound put $N=n-1$. We give the source $N$ workers
and one final state. On part of the tape we let some workers
travel right and the rest left. At each step their labels can be
permuted. A machine for the complement must give the right answer
even when the rest of the input tests a single value of one of
these permutations. This observation lets us identify two paths
in the complementing machine for each worker of the source. One
reads the permutation and one reads its inverse.

Each path crosses a cut between consecutive cells an odd number
of times. Together the two paths cross at least four times unless
\emph{both} cross just once. We have to rule out even a saving of
one state per cell. To do so we take two inputs, cut them in the
middle and join the pieces. If two paths use the same state at the
cut, this operation connects them. We can then test whether that
connection gives the required answer. These tests limit which pairs
of paths can cross just once. Counting also the states left unused
at a cell gives the full lower bound.

Section~\ref{sec:upper} proves the upper bound.
Sections~\ref{sec:witness}--\ref{sec:finish} give the lower-bound
argument. The guide on page~\pageref{sec:guide} explains
where the auxiliary results enter the proof.
\section{The upper bound}\label{sec:upper}

\begin{theorem}\label{thm:upper}
Every $n$-state 2DFA has a halting complement with at most $4n-3$ states.
\end{theorem}

We modify the predecessor traversal of Sipser and GMP~\cite{Sipser1980,GMP}.
We start at the initial configuration, even when its component
has no root. Two special transitions at the left endmarker let
us start the walk and detect its return without extra states.

\subsection{Walking through the predecessors}
Write $A=(Q,\Sigma,\delta,s,F)$ and $W=Q\setminus F$.
If $s\in F$ or $F=\varnothing$, one state suffices. Otherwise
order $W$ with $s$ first. For each worker and symbol, follow
stationary moves until the first move $(q,e)$ to a worker on
a neighbor. Record $+$ instead if a final state is reached
(including on a moving step), and $-$ on an undefined row or
a repetition before moving. This defines a table $\tau$.
We can assume $\tau(s,\LL)=(r_0,+1)$, since otherwise the
language is constant.

Fix the input and draw an edge for each move of $\tau$ on
working configurations. A vertex marked $+$ or $-$ is a sink.
Following edges from any vertex leads to a sink or a cycle.
The ends of an edge lead to the same one, so the same is true
throughout a component, ignoring edge directions. A component
with a sink is a tree, since only the sink lacks an outgoing
edge. The source accepts precisely when the component of
$(s,0)$ contains a positive sink.

List each vertex's predecessors, or children, in two groups,
left neighbors first, then right neighbors, both in
the order of $W$. Give a vertex $v$ two events, entry $E_v$
and completion $C_v$. From $E_v$ enter its first child, or
complete $v$ if there is none. From $C_v$ enter the next
sibling, or complete the parent if $v$ was last. From a
sink's completion return to its entry.

\begin{lemma}\label{lem:walk}
These successors permute the events, with just one orbit
in any component with a sink.
\end{lemma}
\begin{proof}
Each nonsink entry follows its parent's entry or the preceding
child's completion. A sink entry follows its own completion.
Each $C_v$ follows the last child's completion or $E_v$.
Thus every event has one predecessor, even in a component with a cycle.
In a tree the walk from entry to completion visits both events
of every descendant by induction on subtree size. Apply this
at the sink.
\end{proof}

\begin{figure}[!htbp]
\centering
\begin{tikzpicture}[x=1.05cm,y=.85cm,every node/.style={font=\small}]
  \foreach \x/\y/\q in {0/0/a,1.8/0/b,3.6/0/c,1.8/1.45/v}{
   \node[circle,draw,minimum size=6mm,inner sep=1pt] (\q) at (\x,\y) {$\q$};}
  \foreach \q in {a,b,c}{\draw[arrow] (\q)--(v);}
  \draw[patha] (0,-.95) node[right] {start} -- (a);
  \node at (1.8,-1.6) {Edges of the component};
  \begin{scope}[xshift=6.55cm]
    \node (ev) at (0,1.45) {$E_v$};
    \node (dv) at (5.4,1.45) {$C_v$};
    \foreach \x/\q in {0/a,2.2/b,4.4/c}{
      \node (e\q) at (\x,0) {$E_\q$};
      \node (d\q) at (\x+1,0) {$C_\q$};
      \draw[arrow] (e\q)--(d\q);}
    \draw[pathb] (ev)--(ea);
    \draw[arrow] (da)--(eb);
    \draw[arrow] (db)--(ec);
    \draw[arrow] (dc)--(dv);
    \draw[arrow] (dv)--(ev);
    \draw[patha] (0,-.95) node[right] {start} -- (ea);
    \node at (2.7,-1.6) {Successors of the events};
  \end{scope}
\end{tikzpicture}
\caption{A sink $v$ with children $a,b,c$ in that order.
Starting at $E_a$, the walk reaches $C_v$ before it returns to $E_a$.
The dashed arrow marks this return.}
\label{fig:events}
\end{figure}
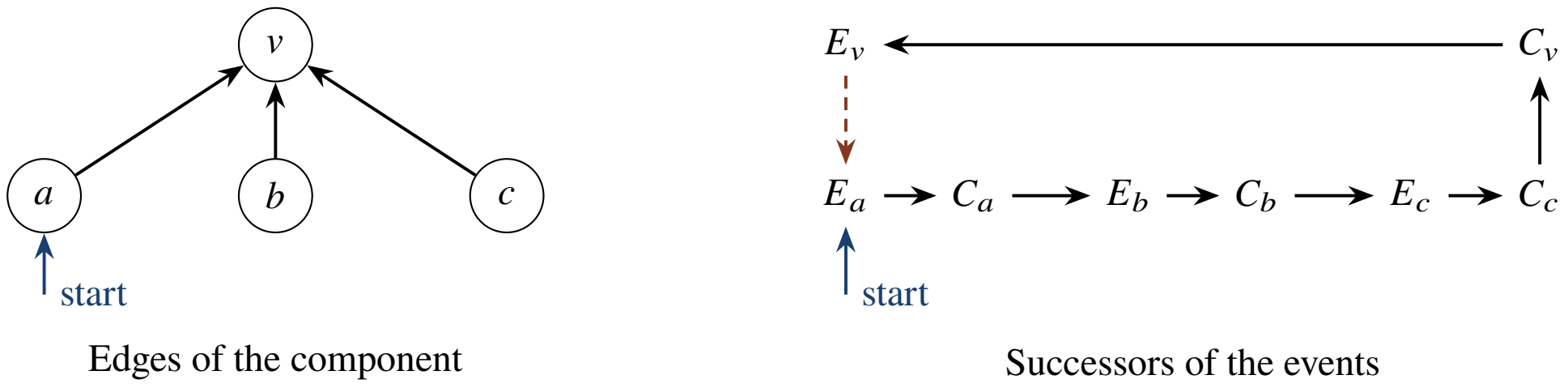

Start at $E_{(s,0)}$, reject on completing a positive sink
and accept on returning to the start. By Lemma~\ref{lem:walk}
this gives the required answer. On a cyclic component it
suffices that the initial event returns.

\subsection{The four controls}

We make four copies of each worker. In copies $\ell$ and $r$ the
head is on the left or right neighbor of the vertex being visited,
looking for children. In copies $c_1$ and $c_2$ it is back at the
vertex, having finished the left list or both lists, respectively.
With one new final state $Y$ the complement is
\[
 A'=\bigl((W\times\{\ell,c_1,r,c_2\})\sqcup\{Y\},\
              \Sigma,\eta,(s,r),\{Y\}\bigr).
\]
For $e=+1,-1$ let $P_e(q,a)$ be the ordered list of $p\in W$ with
$\tau(p,a)=(q,e)$. We use $+$ and $-$ as subscripts for the two
directions. Each instruction below gives one transition of $\eta$.

\keepstart{8}
\head{Entry}
At cell $0$ the left list is empty and we skip it.
When the symbol is $a$, start the visit to worker $p$ by the move
\[
 E(p,a)=
 \begin{cases}
   ((p,r),+1) & a=\LL,\\
   ((p,\ell),-1) & a\ne\LL.
 \end{cases}
\]

\head{Completion}
Write $C(p,a)$ for an undefined transition if $\tau(p,a)=+$,
and for $E(p,a)$ if $\tau(p,a)=-$. If $\tau(p,a)=(q,e)$, look
for the member $t$ immediately following $p$ in $P_e(q,a)$.
When $t$ exists, use $E(t,a)$. Otherwise use $((q,c_1),+1)$
if $e=+1$, and $((q,c_2),-1)$ if $e=-1$.

Table~\ref{tab:walk} implements the walk. At $\RR$ the
right list is empty, so a $c_1$ row completes the parent
immediately.
\begin{table}[!htbp]
\centering
\caption{The transition $\eta((q,h),a)$ before the two special rows
at the left endmarker are set. A row outside the indicated domain is
undefined.}\label{tab:walk}
\smallskip
\begin{tabular}{@{}c l p{.66\linewidth}@{}}
\toprule
$h$ & Symbol & Instruction\\
\midrule
$\ell$ & $a\ne\RR$ & Use $E(p,a)$ for the first $p$ in $P_+(q,a)$.
 If empty, use $((q,c_1),+1)$.\\[2pt]
$c_1$ & $a\ne\RR$ & Use $((q,r),+1)$.\\
$c_1$ & $a=\RR$ & Use $C(q,a)$.\\
$r$ & $a\ne\LL$ & Use $E(p,a)$ for the first $p$ in $P_-(q,a)$.
 If empty, use $((q,c_2),-1)$.\\[2pt]
$c_2$ & all $a$ & Use $C(q,a)$.\\
\bottomrule
\end{tabular}
\end{table}

\begin{proof}[Proof of Theorem~\ref{thm:upper}]
Set the two special rows
\[
 \eta((s,r),\LL)=((s,r),+1),\qquad
 \eta((r_0,\ell),\LL)=(Y,+1).
\]
The first starts the walk and is never used again, since all
moves into $r$ go right. The second detects the return.
Indeed $(s,0)$ is the first child of $(r_0,1)$, since we
placed $s$ first. The walk would therefore reenter $(s,0)$
precisely on looking for the first left child of $(r_0,1)$.

Every other entry inspects the two lists in order. A completion
advances in a list or finishes it, rejecting on a positive sink.
The finitely many moves between events stay on the tape even
for the empty input. Leave all rows of $Y$ undefined.
The table thus gives a halting complement with
$4|W|+1\le4(n-1)+1=4n-3$ states. All searches in the lists
take place when constructing the table.
\end{proof}
\section{The lower bound and its witness}\label{sec:witness}

For a positive integer $d$, write $[d]=\{1,\ldots,d\}$. From now on
$N=n-1\ge11$. For each $N$ we will use just one language, regardless
of which automaton is proposed for its complement.

\subsection{The five-tuple}

Let
\[
 B_N=([N]\times\{-1,+1\})\sqcup\{\OK,\fail\},\qquad
 \Sigma_N=B_N^{[N]} .
\]
Thus a letter $a$ is a column with $N$ rows, one for each worker.
Row $q$ is the instruction $a(q)$. This use of letters as complete
transition tables is a two-way deterministic instance of the full
automata technique~\cite{SakodaSipser1978,Yan2008}. Define
\begin{equation}\label{eq:witness}
 \boxed{\displaystyle
 A_N=\bigl([N]\sqcup\{f\},\ \Sigma_N,\ \delta_N,\ 1,\ \{f\}\bigr).}
\end{equation}
The only defined endmarker transition is
$\delta_N(1,\LL)=(1,+1)$. For $q\in[N]$ and $a\in\Sigma_N$ put
\[
 \delta_N(q,a)=
 \begin{cases}
   (p,e) &\text{if } a(q)=(p,e),\\
   (f,+1)&\text{if }a(q)=\OK,\\
   \text{undefined}&\text{if }a(q)=\fail .
 \end{cases}
\]
All other rows are undefined. In particular, $\OK$ in the last
ordinary cell accepts by entering $f$ on the right endmarker.
Write $L_N=L(A_N)$. The automaton has $N+1=n$ states and
$(2N+2)^N=(2n)^{n-1}$ letters.

\begin{example}\label{ex:loop}
Take the following two columns, with every unshown row equal to
$\fail$.
\[
 \begin{array}{c|cc}
           &a&b\\\hline
      1 &(2,+1)&\fail\\
      2 &\fail &(1,-1)
 \end{array}
 \qquad\qquad
 (1,0)\longrightarrow(1,1)\longrightarrow(2,2)
                       \longrightarrow(1,1)\longrightarrow\cdots
\]
The word $ab$ is rejected. Changing $b(2)$ to $\fail$ makes the
computation stop, still rejecting. Changing it to $\OK$ makes it
accept. In the first two cases a complementing machine must reach a
final state. In the third it may stop without accepting or loop.
\end{example}

\begin{theorem}\label{thm:lower}
Every 2DFA recognizing $\overline{L_N}$ has at least $4N$ working
states.
\end{theorem}

The empty word is outside $L_N$, and the one-letter word with
$a(1)=\OK$ belongs to $L_N$. A complement must therefore have at least
one final state. Theorems~\ref{thm:upper} and~\ref{thm:lower} give
$\scomp(\overline{L_N})=4N+1$. They also give $\scomp(L_N)=N+1$,
since a source with at most $N$ states would have a complement with
at most $4N-3$ states. This proves Theorem~\ref{thm:main} once
Theorem~\ref{thm:lower} is established.

\subsection{What has to be counted}\label{sec:countintro}

Suppose a complement has at most $4N-1$ workers,
with any number of final states.
Add unused nonfinal states as necessary. We have now fixed a
2DFA $T_0$ recognizing $\overline{L_N}$ with exactly
\begin{equation}\label{eq:width}
                      w=4N-1
\end{equation}
workers. Call $A_N$ the \emph{source} and $T_0$ the \emph{target}.
The words below can depend on $T_0$. The alphabet and the
language in~\eqref{eq:witness} are fixed independently of $T_0$.

A computation on an interval may start at either end in a specified
state. It need not occur in the computation from the initial state.
If two such computations have different eventual exits, they
cannot visit the same configuration in the interval. Also, one
computation with a finite exit cannot repeat a configuration.
Consequently, to get a contradiction it suffices to exhibit
$4N$ visits to one cell, all in working states, on paths that must
be disjoint there. We will count visits by counting arrivals from
the two neighboring cells.

Kapoutsis~\cite{Kapoutsis2005} calls the pair of sets of states
in which a computation crosses a boundary in the two directions
its \emph{frontier} there. Here we keep a separate list for
each of several computations at a boundary. In particular we
need to know which of them cross only once.

\begin{figure}[!htbp]
\centering
\begin{tikzpicture}[x=1cm,y=.68cm,every node/.style={font=\small}]
\foreach \x/\txt in {0/{Two crossings ($1+1$)},7.4/{Four crossings ($3+1$)}}{
 \begin{scope}[xshift=\x cm]
  \fill[black!3] (0,0) rectangle (5,3.2);
  \draw[densely dotted,thick] (2.5,-.13)--(2.5,3.42) node[above] {cut};
  \node at (2.5,-.54) {\txt};
  \draw[pathb] (4.8,.45)--(.2,.45);
  \fill[altink] (2.5,.45) circle[radius=1.65pt];
 \end{scope}
}
\draw[patha] (.2,2.7)--(4.8,2.7);
\fill[ink] (2.5,2.7) circle[radius=1.65pt];
\begin{scope}[xshift=7.4cm]
 \draw[patha,rounded corners=3mm] (.2,2.8)--(3.7,2.8)--(3.7,2.0)
                --(1.3,2.0)--(1.3,1.2)--(4.8,1.2);
 \foreach \y in {2.8,2.0,1.2}
   \fill[ink] (2.5,\y) circle[radius=1.65pt];
\end{scope}
\end{tikzpicture}
\caption{Two paths carrying one worker label in opposite directions.
Each dot marks a crossing of the cut. Each path crosses an odd
number of times, so the only total below four is $1+1$.}
\label{fig:cross}
\end{figure}
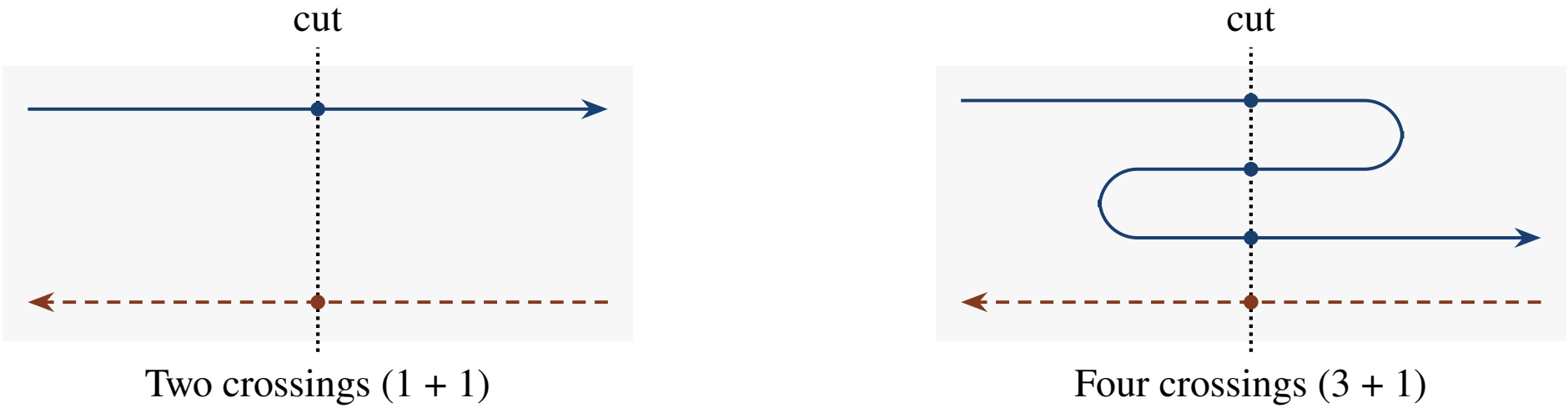

The proof has three steps. First we find computations in the target
that carry the permutations written in the source columns.
Next we show how to test, by joining two pieces of different inputs,
whether two of these computations can use the same state. Finally
we choose the columns so that enough of the computations must cross
the cuts more than once.
\section{How the target represents permutations}\label{sec:actions}

Suppose the source permutes some workers going right and
others going left. Must the target carry the same permutations?
It may cross the interval many more times than the source.
We first put a fixed word at each end. This makes the
passages through the interval act by permutations too.

\subsection{Tables and channels}

The \emph{table} $D_v$ of a nonempty interval $v$ lists
what the target does from each entrance, specified by a
side and a worker. Record the first exit, with its side and
worker. An exit at the far end is a \emph{through}, one at
the near end a \emph{return}. Record acceptance instead if
a final state is reached before or on leaving. An undefined
transition or an infinite run in the interval gives rejection.

To join two tables, follow each exit at the join into the
next table. A repetition at the join rejects. Thus equal
tables are interchangeable in every context, including the
endmarkers \cite{Birget1989,Arif2026}. We write words in
tape order. Like functions, tables multiply from right to
left, so $D_uD_v=D_{vu}$.

\head{The source permutations}
We call a source worker's index a \emph{label} and a target
state at a cut a \emph{name}. A \emph{letter} of a permutation
is one of the labels on which it acts. The number of these
labels, including fixed points, is its \emph{degree}. A test
on four letters therefore puts no restriction on the input alphabet.

Fix disjoint nonempty $R,L\subseteq[N]$. Use words on
which the source crosses to the right by a permutation
$f$ of $R$ and to the left by a permutation $g$ of $L$.
Other entrances are unrestricted. The \emph{ranks} are
$(|R|,|L|)$. Write $\Sym_R,\Alt_R$ for the symmetric and
alternating groups, using $d$ in place of $[d]$.

\begin{lemma}\label{lem:quotient}
The target tables of these words form a finite semigroup
$\mathcal M$ mapping onto $\Sym_R\times\Sym_L$ by
$D_v\mapsto(f,g^{-1})$.
\end{lemma}
\begin{proof}
We can test an individual value using end columns called
\emph{caps}. Launch the source on the chosen input of $f$
and accept at the right cap just on the desired answer.
To test $g$, go right on any label of $R$ and turn every
answer onto the chosen input of $g$. Test the result at
the left cap. A preliminary column can send worker $1$
into the cap on a row outside $L$, keeping launch and test
separate.

Different answers force different target answers, since
the target recognizes the complement. This also distinguishes
arbitrary maps in place of permutations.
All permutation pairs occur on single columns since $R,L$
are disjoint. The two travel directions give
$f_{uv}=f_vf_u$ and $g_{uv}=g_ug_v$, explaining the inverse.
\end{proof}

\head{A word with as few exits as possible}
Call each distinct through output, including its side,
a \emph{channel}. The entrances yielding it form its
\emph{fiber}. Choose one through path per channel.
Their configurations are disjoint, since paths that meet
must have the same exit. Each visits every cell, so there
are at most $w$ channels.

The same observation applies to any subinterval. Each
chosen path uses a through of that subinterval in its own
direction. All these throughs have distinct signed outputs.
Even two traversals by one path cannot give the same output,
since the path finishes. Thus adjoining columns cannot
increase the channel count in either direction.

Choose a table of $\mathcal M$ with the fewest channels.
Some positive power $e$ satisfies $e^2=e$, since the
powers eventually repeat \cite{Howie1995}. This
\emph{idempotent} is still minimum by the preceding count.
Call $e$, or a word realizing it, a \emph{guard}. On the
source it induces two identities. Write $X_+,X_-$ for its
rightward and leftward channels, $X=X_+\sqcup X_-$.

\begin{lemma}[The guard]\label{lem:guard}\label{lem:channels}
The tables $G=e\mathcal M e$ form a group with identity
$e$, still mapping onto $\Sym_R\times\Sym_L$. Its elements,
called \emph{units}, have the returns, terminal outcomes
and through fibers of $e$. They send the fibers to the
channels by permutations $\alpha$ of $X_+$ and $\beta$
of $X_-$. The action $(\alpha,\beta^{-1})$ is faithful.
\end{lemma}
\begin{proof}
In a word bracketed by guards, a return or terminal
outcome at the first guard persists. Entrances in the
same through fiber already agree on leaving that guard.
The last guard restricts the possible outputs to its own
channels. By minimality no fiber can be lost and no two
can merge. This gives the two permutations.

At a join of two guards an output $x$ starts a sequence
of returns, possibly empty, followed by a through of the
second guard in the fiber of $x$, since $e^2=e$. The
same returns and fibers occur at every join of units.
Thus the permutations compose in their travel directions.
They determine the table, so the action is faithful.
This finite set of permutations is closed under products,
hence contains inverses. Bracketing preserves the source
permutations, proving surjectivity.
\end{proof}

\subsection{A direct and an inverse copy}

The guard lets us compare two permutations. One acts
on source labels, the other on target channels.
We want to find the first permutation inside the second.

Consider one direction with $d$ source labels.
We may name either source direction first, including the
leftward one. A \emph{section} is a subgroup of units acting
as follows. On the source we can apply any even permutation
of these labels, fixing the other direction. On the
target the same permutation acts simultaneously on
$t$ disjoint lists of $d$ channels, called \emph{copies},
fixing every other channel. A list lies in one physical
direction. If the source applies $\pi$ in its direction
of travel, the actual answers at label $i$ are
\[
 \pi(i)\quad\text{on a \emph{direct} copy},\qquad
 \pi^{-1}(i)\quad\text{on an \emph{inverse} copy}.
\]
Direct means traveling with the source, inverse against it.
This holds for either source direction, since both group
actions invert the leftward permutation.

The \emph{profile} counts direct and inverse copies in
that order. A \emph{pair} has profile $(1,1)$.
We say the labels are \emph{transported} if every unit,
even one inducing an odd permutation, carries these labels
correctly. It may permute the copies of one sign separately at each label.
On a pair, knowing the sign and label specifies the channel.
For example, if a rightward source permutation sends $2$
to $5$, the direct path starts at $2$ and finishes at $5$.
The inverse path starts at $5$ and finishes at $2$.

\head{What a path can ask}
Vary a section in a fixed context. Entering a moving
fiber asks a \emph{question}, specified by a copy and an
argument. Its \emph{reply} is a channel. There is one
continuation per reply, since a reply enters the same
fixed context on the same side in the same state.
In particular there is no record of
the caller. At each occurrence of the interval a path
with a finite exit cannot repeat a question, nor can two
paths with different exits share one. Changing only
questions a path never asks leaves it unchanged.

We use $G$ also for the guard itself and $M_G$ for its
number of channels. Sections on disjoint channels commute.
Appendix~\ref{app:groups} shows how to find copies and
compare their numbers at different ranks.
\section{Counting crossings of a cut}\label{sec:paths}

We now count actual visits to cells. On the source, workers
in a given direction will pass once across each cut. In the
target we want two paths for each of them, one traveling
each way. A pair gives exactly these paths.

\subsection{Choosing the paths}\label{sec:mark-test}

At a \emph{full split} the two source sets partition $[N]$.
Take a guard $G$ at this split and an interval between
copies of $G$ whose entire table is $G$. Choose one
through path per channel, with a fixed entry in each fiber.
These $M_G$ paths are disjoint in configurations.

If a direction has a pair, mark its direct and inverse
paths. We can change a permutation at either end on just
these two lists, for instance by varying four labels evenly.
We say we can \emph{test} the direction if we can make
the comparisons of Appendix~\ref{ct:main} with any one
label prescribed on each side. In such a comparison we
change the input at the two ends and watch which paths
can join at the cut. We call each variable interval a
\emph{stage}. Some tests use only three labels. We can
sometimes test a direction even with more than two copies.

\head{Passing to fewer labels}
Retain some labels each way. Use a column $C$ fixing them
and sending every omitted label to a retained one in its
direction. For a guard $e$ on the retained labels take an
idempotent power
\[
                          F=(G\,C\,e\,C\,G)^k .
\]
This too is a minimum guard on them, since its word
contains $e$. It satisfies $FG=GF=F$ and groups omitted
labels as prescribed on entry from either side. If some labels have
already been dropped, set their rows to failure.

Thus we can insert $G$ between copies of $F$ without
changing $F$. Each through of $F$ traverses this $G$ an
odd number of times, with all signed exits distinct across
all paths. A \emph{short} path uses one traversal. Every
other path uses at least three. Section~\ref{sec:short-transfer}
shows how two short paths at one label can pass a test
from $F$ to $G$.

\subsection{The two arms of a cut}\label{sec:arms}

A \emph{strip} is a string of columns. At each cell
partition $[N]$ into workers going right and workers going
left, with the same part sizes as at $G$. Send each part
bijectively to its counterpart in the next cell in its
direction of travel. Across a cut the two cells thus carry
\begin{equation}\label{eq:wire}
 \begin{array}{ccc}
   H&\xrightarrow{\ \pi\ }&J\\
   S=H^c&\xleftarrow{\ T\ }&J^c .
 \end{array}
\end{equation}
Read the top row in the source direction under study,
reflecting the picture if necessary. Put $m=|H|=|J|$
and $p=N-m$. Complements are in $[N]$. A \emph{wire}
is a label with a direction. The two sets of crossing
labels $J,S$ need not be disjoint.

To connect the strip to $G$, put one extra column at
each end with the partition of $G$. Use the same rule
to join it to the strip and send its outward workers
on unchanged. We count only cuts inside the strip.
With the guards this gives a unit $W$.
Add units $U_L$ on the left and
$U_R$ on the right so that $U_R W U_L=G$ in table order.
This \emph{normalizes} the strip. Either end unit determines
the other, and the source now acts identically.

Unless specified otherwise, choose the partitions
independently and uniformly, then all the allowed
bijections independently and uniformly. Choose $U_L$
uniformly in the group, using fixed representatives
bracketed by $G$.
For any bare strip each end unit separately is uniform.
Thus $\pi$ remains uniform even given all partitions,
all other bijections and the end unit on the receiving side.

\head{What each arm determines}
Cut the normalized strip in two. Call the piece emitting
a wire $y\in J$ its arm $P$ and the receiving piece $Q$,
including their connectors, units and guards. Follow the
source bijections to identify $y$ at either end. Mark the
direct path from its label at $P$ and the inverse path
from its label at $Q$.

Monitor the through questions at the end guards.
After the initial reply a path reaches the cut before
another such question, which would take it out the wrong
end. After the last crossing it reaches the question for
its prescribed exit. Returns into an arm are allowed.
For nested guards Section~\ref{sec:both-paths} specifies
which questions to monitor.

The first crossing state is determined by the issuing
arm alone. Start at the specified reply and run to the
cut. The receiving arm alone determines the \emph{entrance
set}, all states on arrival leading to the required
question before crossing back or asking another monitored
question. Write these data as
\[
\begin{array}{c|cc}
       &\text{first state}&\text{entrance set}\\ \hline
 \text{direct}\ (P\to Q)& f_P(y)&\mathcal F_Q(y)\\
 \text{inverse}\ (Q\to P)& i_Q(y)&\mathcal I_P(y).
\end{array}
\]
These descriptions still apply when the end permutations
vary, since the intervening operations stay fixed.

Call a crossing list a \emph{singleton} if the path crosses
only once. Its first state must lie in its entrance set.
A \emph{double} at $y$ means both paths are singletons,
giving two contacts
\begin{equation}\label{eq:double}
 f_P(y)\in\mathcal F_Q(y),\qquad i_Q(y)\in\mathcal I_P(y).
\end{equation}
For instance, if $f_P(y)$ also belongs to
$\mathcal F_{Q'}(z)$ for a different arm $Q'$, we can
join $P$ to $Q'$. The path issued at $y$ then asks the
question for $z$ on the far side. This is how we test
a coincidence of names from two different inputs.

\subsection{Counting unused states}\label{sec:arrivals}

Order each entrance set so that a state precedes every
other member visited on that cell on its way to the
question. These continuations terminate, so the order
can be completed, using only the arm. Number from zero.

\begin{lemma}\label{lem:unused}
If the last crossing of a marked path arrives in position $j$, the $j$
preceding states at that cell are unused by the selected
paths. The unused states from both cuts at a cell count
separately.
\end{lemma}
\begin{proof}
Visiting any member commits the path to the indicated
exit before crossing back. Only the path to that exit can
visit, and only from its last crossing onward. The ordering
rules out the earlier states. Different entrance sets on an
arm are disjoint. At one cell the sets for the two neighboring
cuts require opposite first nonstationary moves.
\end{proof}

Count $M$ disjoint paths, usually $M_G$, including two
marked paths on each of $u$ wires. A double saves two
crossings compared with four. Charge against this saving
the unused states at its direct entrance, up to two.
Thus its \emph{cost} is $(2-j)_+=\max(0,2-j)$ for direct
entrance number $j$. For example, at $j=1$ the two
crossings and one unused state already account for three
positions, saving just one. At cut $i$ let $C_i$ sum these costs
and let $Z_i$ count marked wires with no singleton.

\begin{lemma}[The strip inequality]\label{lem:strip}
On $\ell$ consecutive internal cuts,
\begin{equation}\label{eq:cost}
 \sum_{i=1}^{\ell}(C_i-2Z_i)\ \ge\ \ell(M+2u-w)-w .
\end{equation}
\end{lemma}
\begin{proof}
Count each crossing at its cell of arrival. A marked pair
uses at least two, four or six crossings according as it
has two, one or no singletons. Including the unused states
on doubles, this gives at least $4-(2-j)_+$, four or six
positions respectively. Each unmarked path uses at least
one. The total at cut $i$ is at least $M+2u-C_i+2Z_i$.
The positions are distinct even across adjacent cuts, and
the $\ell+1$ cells offer only $(\ell+1)w$ positions.
\end{proof}

An unmarked nonsingleton gives two additional crossings,
so we may subtract two more on the left for each such
occurrence. If $B(m,p)$ bounds the expected cost in a
tested direction at every cut, averaging~\eqref{eq:cost},
dropping $-2Z_i$ and taking arbitrarily long strips gives
\begin{equation}\label{eq:mark-count}
          M+2u-w\le\sum_{\text{tested directions}}B(m,p).
\end{equation}
No independence between cuts is needed. Our aim is
$M=2N$ and $u=N$. Then the right hand side of
\eqref{eq:cost} is $\ell-w$. We need only find more than
$w$ consecutive cuts on which $C_i\le2Z_i$.
\section{Finding two paths for each worker}\label{sec:both-paths}

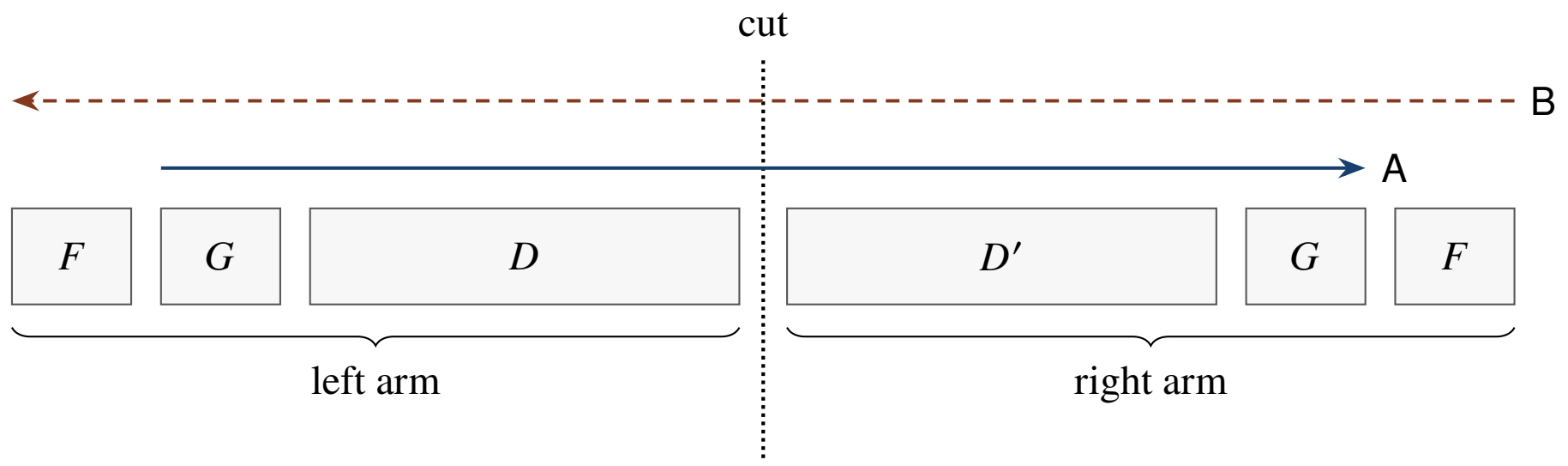
\begin{figure}[!htbp]
\centering
\begin{tikzpicture}[x=.92cm,y=.74cm,every node/.style={font=\small}]
\foreach \a/\b/\q in {0/1/F,1.25/2.25/G,2.5/6.1/D,6.5/10.1/D',10.35/11.35/G,11.6/12.6/F}{
 \draw[draw=black!65,fill=black!3] (\a,0) rectangle (\b,1);
 \node at ({(\a+\b)/2},.5) {$\q$};}
 \draw[thick,densely dotted] (6.3,-1.6)--(6.3,2.55);
 \node at (6.3,2.91) {cut};
 \draw[patha] (1.25,1.42)--(11.35,1.42);
 \draw[pathb] (12.6,2.12)--(0,2.12);
 \node[right] at (11.35,1.42) {$\dirA$};
 \node[right] at (12.6,2.12) {$\dirB$};
 \draw[decorate,decoration={brace,mirror,amplitude=4pt}] (0,-.24)--(6.1,-.24)
     node[midway,below=5pt] {left arm};
 \draw[decorate,decoration={brace,mirror,amplitude=4pt}] (6.5,-.24)--(12.6,-.24)
     node[midway,below=5pt] {right arm};
\end{tikzpicture}
\caption{We count the $\dirA$ paths between the inner
guards and the $\dirB$ paths between the outer guards.
Here $D,D'$ include the normalizing units. Arrows indicate
the direct paths' overall directions. Intermediate guards
and reversals inside the intervals are omitted.}
\label{fig:nested}
\end{figure}

A \emph{nearest split} has part sizes $\floor{N/2}$ and
$\ceil{N/2}$, in either order. We need a direct path and
an inverse path for every label. We might find the two
pairs at different ranks. The point of this section is
that we can still count their paths together. The inner
interval carries all the labels. We place two more guards
around it to use fewer labels in one direction only.
Figure~\ref{fig:nested} shows where we count the paths for
the two directions.

\begin{proposition}\label{prop:access}
At each ordered nearest split we can name the directions
$\dirA,\dirB$, of sizes $a,b$, so that
\begin{enumerate}
\item the full guard $G=(a,b)$ has a pair on $\dirA$,
\item a guard $F=(t,b)$, $3\le t\le a$, has pairs on both.
\end{enumerate}
Ranks here are listed in the named order. Each pair
admits even permutations fixing all other channels.
Every unit transports its labels.
\end{proposition}

\begin{proof}
Proposition~\ref{prop:nearest} gives the first pair.
Its main step is to omit a label. Either two short paths
pass a test to the larger guard, or the retained labels
cost at least four traversals each. If neither direction
had a pair, the two counts together would exceed $w$.
Proposition~\ref{prop:shifted} obtains the second pair
without dropping any of its labels. In fact $t=3$ suffices.
\end{proof}

Nest the guards by dropping one $\dirA$ label at a time,
grouping each with the same retained label, the \emph{mate}.
After the first step send unused rows to failure.
By Lemma~\ref{lem:same-ranks} we may choose these nested
guards at the successive ranks. The $\dirA$ pair passes down the chain by
Corollary~\ref{ct:pairchart}. At three labels it admits
the ordered tables of Section~\ref{ct:grouping}, including
maps that merge two inputs.
The two pairs at $F$ are disjoint. Varying one fixes
every channel of the other, since its sign and label stay
unchanged.

Let $V$ be a normalized strip with its end guards $G$.
Its table is $G$. Put the successively smaller guards
around $V$, ending with $F$ on both sides. The resulting
table is $F$ by the nesting identity of
Section~\ref{sec:mark-test}. If $F=G$ use $V$ alone.

\begin{lemma}\label{lem:nested}
We can count disjoint paths and use the four-letter tests
in both directions with
\begin{equation}\label{eq:nested-total}
                 M=M_F+2(a-t)+s\ge 2N+s,
\end{equation}
where $s$ is fixed, nonnegative and even. At $s=0$ both
paths at every unmerged $\dirA$ label of $F$ traverse $V$
just once, on their own channels of $G$.
\end{lemma}
\begin{proof}
Choose one path per channel at $F$. Keep all but the
$2t$ paths of the $\dirA$ pair intact. On those $2t$
paths count each traversal of $V$ separately.

\head{Why all the labels occur}
At a single deletion the two questions at each retained
label occur on the corresponding paths of the smaller
pair. Both questions of the omitted label occur at the
mate, by Lemma~\ref{ct:projection} and
Corollary~\ref{ct:pairchart}. No other path can
use them or the retained questions. This holds through
the chain. Indeed a return already takes place in the
first guard, and all entries of a through fiber agree
on leaving it. Thus we may expand each through into its
path at the next step.

The $2t$ paths therefore use all $2a$ channels of the
$\dirA$ pair at $G$. Write $2a+s$ for their total number
of traversals. It is fixed since $V$ always has table $G$,
and even since each path crosses an odd number of times.
At equality only the indicated channels occur, proving
the assertion for unmerged labels. Adding the $M_F-2t$
intact paths gives~\eqref{eq:nested-total}, since
$M_F\ge2t+2b$. All counted pieces are disjoint inside
the strip, being parts of the original disjoint paths.

\head{Where to stop an arm}
Mark $\dirA$ at $G$ and $\dirB$ at $F$. For $\dirA$
stop the arms at $G$. For $\dirB$ use the whole arms,
monitoring throughs of $F$ and $\dirA$ throughs of $G$.
A $\dirB$ path avoids the latter, by the separation just
proved. Every monitored exit still identifies a unique
counted path. In particular a separately counted traversal
belongs to an $\dirA$ path at $F$, so cannot reach a
$\dirB$ exit there. This justifies Lemma~\ref{lem:unused}
for these paths.

Vary four labels evenly on the marked pair at its own
guard. Number the inputs and outputs independently, placing the
prescribed mark. The twelve permutations then form one parity
class in these numberings. The tests cover both classes.
For $\dirA$ all $b$ opposite routes remain available.
For $\dirB$ use an even permutation at $G$ to send
the two required opposite wires to distinct retained
$\dirA$ labels. We have $t\ge3$ and $a\ge5$, leaving
room to correct parity. This leaves all recorded $\dirB$
links unchanged since they avoid the $\dirA$ channels
at $G$. We can prepare the two arms independently.
\end{proof}
\section{How much the two paths can save}\label{sec:pressure}
\label{sec:random-prices}
Choose the nearest part sizes and use a random strip as in
Section~\ref{sec:arms}. We want to bound the total saving
from paths that cross a cut only once. Give a label score
$-2$ if neither path is a singleton, zero if exactly one is,
and $(2-j)_+$ if both are. Here $j$ is the direct entrance number.
Thus the sum of the scores at cut $i$ is $C_i-2Z_i$.

\begin{lemma}[The two orders]\label{lem:random-prices}
\label{lem:pressure}\label{lem:tight-pressure}
Use the tests on four letters or the ordered tests on three
letters in Appendix~\ref{ct:main}. For each direction use
the same test size on all masks being compared. Suppose
that at each arm we can choose two opposite passages. If both directions can be tested, the number
of disjoint paths counted in the strip satisfies
\[
                  M\le2N+1.
\]
If this is possible for both orders of the part sizes, the
two counts satisfy $M_1+M_2\le4N+1$. In particular one order
gives $M\le2N$. For equal sizes we repeat the same experiment.
With a test on just the side of size $m$, we have $M+2m-w<4$.
We may also mark $k\le3$ extra lists on the other side, one
path per label in each list. They need only the comparisons
of singletons used below, within and between lists. Then
$M+2m-w\le(3-1/N-k)\alpha_m$ with $\alpha_m$ specified below.
At $N=11$ this gives the following upper bounds on $M$.
\[
\begin{array}{c|rrrr}
 &k=0&k=1&k=2&k=3\\ \hline
 m=5&35&34&33&32\\
 m=6&34&33&32&30
\end{array}
\]
\end{lemma}

Here is why the two orders help. A state which can be used in
both directions of the source must occur very rarely. A state
used in just one direction is charged at the rate for the larger
part in one experiment, but only at the rate for the smaller
part in the other. It is essential that the same machine has to
handle both experiments.

\head{One label}
Use the notation of~\eqref{eq:wire}. A \emph{mask} is a possible
receiving set $J$ of size $m$. Its complement has size $p=N-m$.
Put $D=\binom Nm$ and
\[
                      a_m=\frac{2m}N+\frac{1+2m-N}{2N-1}.
\]
At $N=11$ replace the two values by
\[
                a_5=2111/2310,\qquad a_6=2274/1925 .
\]
\begin{lemma}\label{lem:random-site}
Fix $J$ and $y\in J$. Take any $c\ge1$ state names. Count the
cost at $y$ on doubles using only these names, and zero otherwise.
Its conditional mean is at most $(c-1)a_m/m$, strictly less
if $c\ge2$, $N\ge12$ and $m\ge p$.
\end{lemma}

Appendix~\ref{sec:slots} proves this numerical estimate. To see
what is being counted, fix the receiving arm and the emitting
set $H$ as well. The inverse first name and the first two
direct entrance names are fixed. If the two entrances are
possible on sets $U,V$ of preimages of $y$, the conditional
mean is at most
\[
                  \frac{|U\cup V|+\max(|U|,|V|)}m.
\]
Indeed $\pi^{-1}(y)$ is still uniform in $H$. One unit can be
earned on the union and the second only at entrance zero.
We cannot choose the two sets anew for every $H$. Whenever
the same two names are used again, the test of
Lemma~\ref{ct:preimage} restricts the possible preimages.

\begin{proof}[Proof of Lemma~\ref{lem:random-prices}]
Write $\alpha_m=a_m$, decreasing it by a small positive rational
when $N\ge12$ and $m\ge p$ so that Lemma~\ref{lem:random-site}
still holds and $\alpha_m\ge2m/N$. This is possible because
the strict estimates there are uniform in the strips and
$c\le w$. Set $L=\alpha_m/m$.

\head{Dividing the cost}
Pay $L$ at each label with a singleton, adding its cost on
a double. Divide the payment among the singleton names at
that label. On subtracting $L$ at every label, the result
is at least the original score.
On each extra list pay $\alpha_m/p$ per singleton and
subtract this shift at every label. A nonsingleton costs
at least two further crossings in~\eqref{eq:cost}, so its
score is $-2$ and the same argument applies.
Given $J,y$, each name need receive at most $L$ on average.
Indeed, the payments for which all eligible names belong
to a fixed set of $c$ names total at most $L+(c-1)L=cL$
in conditional mean, by Lemma~\ref{lem:random-site}. This suffices
by Hall's marriage theorem~\cite{Hall1935}. Clear denominators,
then match units of payment on individual trials to units of
capacity at their allowed names.

For the extra lists the same bound holds with $L=\alpha_m/p$,
since a name can be used at most once in a trial.

\head{One name on many masks}
Here $m$ denotes the size of the side on which we count
payments, and $L$ its own shift, also for extra lists.
Fix a name and let $a(J)$ be its mean payment given $J$,
summed over labels in this direction. The name occurs at
most once in a trial, by disjointness and
Lemma~\ref{ct:opposite}(i). We show that a mask with
$a(J)>mL/N$ pays at a unique label $y$, and replacing $y$
by any point outside $J$ gives a mask with zero payment.

Two uses at different labels of $J$ require disjoint opposite
sets by Lemma~\ref{ct:fresh}. If there are two paid labels
fix a witness at each. Every use avoids the opposite set
of one of the two witnesses. The probability is at most
$2\binom mp/D$.

Suppose instead $y$ is the only paid label and fix a paid
trial on $J'=J-\{y\}+\{z\}$. Prime its data. Put $t=|S\cap S'|$.
For $t>0$ the paid label there must be $z$, since if it were
common we could put it on the issuing arm and use
Lemma~\ref{ct:fresh} with two common landings away from $y$.
Then we must have
\[
\begin{aligned}
 T(z)&=(\pi')^{-1}(z) &&\text{or }t=1,\ T(z)\in S',\\
 T'(y)&=\pi^{-1}(y) &&\text{or }t=1,\ T'(y)\in S.
\end{aligned}
\]
Indeed, put the primed issuing arm against the unprimed
receiving arm. The output $z$ turns back at $T(z)$. Outside
$S'$ it then reaches a common landing unless the first equality
holds. Inside $S'$ it returns along an opposite route, with
another available for the initial passage if $t\ge2$.
In both excluded cases two more common landings are available,
contrary to Lemma~\ref{ct:fresh}. Reverse the roles to obtain
the second requirement.

Put $b_t=\binom pt\binom m{p-t}/D$. Both equalities together
have probability $1/(N(N-1))$, since $T(z)$ and $\pi^{-1}(y)$
are a uniform ordered pair of distinct points. Conditional on $t=1$,
each of $T(z),T'(y)$ can instead be the common point.
Both exceptions occur with probability $1/p^2$. Each alone
occurs with probability $(p-1)/p^2$, and the remaining
equality then has chance $1/m$ by symmetry outside $S'$ in
the first line and by uniformity on $S^c$ in the second.
Thus
\[
 \frac{Na(J)}{2+L}\le
 \max\left\{2Nb_0,\ Nb_0+\frac1{N-1}
   +\frac{Nb_1}{p^2}\left(1+\frac{2(p-1)}m\right)\right\}
 \le\frac17+\frac1{10}+\frac16<\frac{mL}{2+L}.
\]
Indeed $Nb_0$ and the last term are at most $1/7,1/6$
at $N=11,12$. Adding one to each part multiplies
$Nb_0,Nb_1/p^2$ by $(m+1)^2/(N(N+1))<1/2$, and the
parenthesis less than doubles. Finally $mL\ge9/10$ and
$m\ge5$.

Each mask with $a(J)>mL/N$ has $p$ zero neighbors, obtained
by replacing its unique paid label. Each zero neighbor can
arise at most $m$ times. Two predecessors with the same
inserted point would exclude each other. Give $L/N$ of each
zero mask's allowance to each predecessor. This covers the
excess since $a(J)\le L$ at a mask paying at just one label.
Thus the overall mean per name is at most $mL/N$.

\head{Adding the two directions}
Use the physical source directions, right and left, in
both experiments. If a name is paid in both directions,
compare each use with one fixed witness in the other.
By Lemma~\ref{ct:opposite}, one use is direct and the other
inverse, and either $J\cap S'$ or $S\cap J'$ must be empty.
Here each trial is read in its own direction. Otherwise
there would be a common route each way and a forbidden
inverse to direct link. If $|J|=|J'|$, the first
disjointness fixes $J$ and the second fixes $S$. If the sizes
differ, one event is impossible and the other allows at most
$\ceil{N/2}$ choices of the relevant set. Both $J$ and $S$
are uniform, each with $D$ possibilities. Thus each direction of either experiment pays this
name at most $(9/4)\ceil{N/2}/D<9/(20N)$ on average.
The inequality follows at $11,12$ and persists by taking ratios.

For one tested direction with $k$ extra lists the shift
is $(1+k)\alpha_m$. A name used on both sides receives
at most $9/(10N)\le\alpha_m/N$, so
\[
           M+2m-w\le(w/N-1-k)\alpha_m.
\]
This is less than four even at $k=0$, since $\alpha_m<6/5$.
Substitution at $N=11$ gives the stated table.
In one experiment the mean payment to each name is at most
$\max(\alpha_m,\alpha_p)/N$. On arbitrarily long strips,
averaging~\eqref{eq:cost} and subtracting the shifts gives
\[
 M+2N-w\le(w/N)\max(\alpha_m,\alpha_p)-\alpha_m-\alpha_p<3.
\]
Here $\max(\alpha_m,\alpha_p)<6/5$ and $\alpha_m+\alpha_p\ge2$.
This proves the first assertion by integrality.

In both experiments together the mean per name is at most
$(\alpha_m+\alpha_p)/N$. A name paid only in one direction
is charged once at each rate. For one paid in both directions
even four payments of $9/(20N)$ suffice. Hence
\[
 M_1+M_2-4N+2
 \le (2-1/N)(\alpha_m+\alpha_p)
 <4.
\]
For $N\ge12$ use
$\alpha_m+\alpha_p<2+2/(2N-1)$.
At $N=11$ the middle expression is
$(21/11)(2111/2310+2274/1925)=4-1/6050$.
This proves the second assertion.
\end{proof}
\section{Forcing the last state}\label{sec:finish}

Until now the two parts could change from cell to cell.
This flexibility will give one order of the part sizes with
exactly two paths per label. We can then keep the parts
fixed and choose just the permutations at each cut.

\begin{proof}[Proof of Theorem~\ref{thm:lower}]
Take the paths of Lemma~\ref{lem:nested} for each order,
repeating the experiment when the sizes agree. For each
order we have $M\ge2N+s$. Lemma~\ref{lem:random-prices}
gives
\[
                  M\le2N+1,\qquad M_1+M_2\le4N+1.
\]
Even one extra round trip contributes two to $s$, and
the first inequality gives $s\le1$. So $s=0$ in both
orders. The second inequality rules out an extra path in
each order simultaneously. Fix an order with $M=2N$. By
\eqref{eq:nested-total},
\[
                            M_F=2t+2b .
\]
This equality means that every through at $F$ belongs to
one of the two pairs. A computation going from one end to
the other must therefore use one of the specified channels.

\head{Keeping a partition fixed}
We now allow all partitions of these sizes, but use the same
partition at every cell of a strip. We still allow arbitrary
permutations within the two parts, independently at every cell,
including permutations with fixed points.
A \emph{site} consists of a worker $y$ and a source direction.
The part containing $y$ in that direction is its \emph{mask}.
For a particular partition there are $N$ sites in use.
Before choosing a partition, record every singleton name
with its site, mask and role (direct or inverse) over all such
strips, partitions and normalizations. The list of distinct
records is finite, regardless of the strip length. A \emph{slot} at a site
is a direct name and an inverse name. A double of positive
cost using these two names records a row $x$ in the slot
when $\pi(x)=y$ and $x\ne y$.

There are only $4N-1$ names for the $2N$ possible sites.
If each name belonged to just one site, some site would
lack a second name. At that site the two paths could never
both be singletons. The difficulty is that a name can be
used at different sites on different inputs. The following
restrictions on such sharing will suffice.

\begin{enumerate}
\item A name cannot occur in opposite physical directions.
If it occurs in two roles in the same physical direction,
the two masks must be nested, that is, one contains the other.
\item Two records of a name in the same role have the same
label whenever both the masks and their complements meet.
\item For a fixed slot at $y$, delete $y$ from each mask in
which it records a row. If two of the resulting sets meet,
every row on either belongs to their intersection.
\end{enumerate}

We justify these tests before using them. The first assertion
of (i) is Lemma~\ref{ct:opposite}(i). For its second assertion
the two records are in different source directions. If neither
mask contained the other, their two differences would give a
common route each way. Putting the arms together would make
an inverse first state a direct entrance for the other direction,
contrary to Lemma~\ref{ct:opposite}(ii).

For (ii) use Lemma~\ref{lem:exact-names}. Here is where
$M_F=2t+2b$ is needed. We can keep just three labels in
each direction, accounting for all twelve throughs at the
resulting guard. This allows us to determine the behavior
at the two ends of an input and test for a coincidence at
different labels. Section~\ref{sec:caps} gives this argument.

For (iii) the two records of the slot give both links
in~\eqref{eq:double} even after exchanging arms. We may
use the triple tests of Appendix~\ref{ct:main} on either side.
Indeed Section~\ref{sec:caps} shows how to keep three
labels, with one marked, in each direction. For $\dirA$
we pass the mark from $F$ to $G$ on an unmerged label.
There are at least two such labels since $t\ge3$, and
both signs have short paths by Lemma~\ref{lem:nested}.
An even permutation at $G$ places the mark and the two
other labels as required. For $\dirB$ we use the pair at
$F$ and place the opposite passages as before.

If the two masks have another common label besides $y$,
there are two common forward wires. The opposite parts
also meet, since $N-2m+2\ge1$ for either part size $m$.
Lemma~\ref{ct:preimage} in both orders proves (iii).

\head{Choosing the permutations}
The three tests are the hypotheses of the assignment lemma
(Lemma~\ref{lem:small-assignment}). Its remaining requirement
holds by Section~\ref{sec:arms}. Once the receiving arm is fixed
at a site we know the inverse first state. Only the first two
direct entrances can give positive cost. The assignment lemma
chooses a partition and permutations on a strip of any prescribed
length so that $C_i\le2Z_i$ at every internal cut. Briefly,
it treats the rows in the slots as forbidden positions in a
permutation. At sites with two or more available names we
also forbid the diagonal. With at most one name a double
is impossible. If a perfect matching avoiding these positions
does not exist, the matching deficiency bounds the number of
positions we need to allow. Sites without a singleton offset
their cost. Appendix~\ref{sec:large-static} proves that a
single partition works at every step.

Take $\ell>w$ internal cuts. The strip inequality now gives
\[
           0\ \ge\ \sum_{i=1}^{\ell}(C_i-2Z_i)
             \ \ge\ \ell(2N+2N-w)-w=\ell-w>0.
\]
This contradiction proves Theorem~\ref{thm:lower}.
\end{proof}

\head{The count at twelve states}
Here $N=11$ and $w=43$. Both orders of the split into
five and six give at least 22 paths. Together they give
at most 45, so one order has exactly 22. At 44 consecutive
cuts the last inequality already gives a contradiction.
The complement thus needs at least 44 workers and a final
state, for a total of $45=4\cdot12-3$ states.

\keepstart{7}
\subsection{The cost of making a 2DFA halt}
\begin{corollary}\label{cor:halting}
For every $n\ge12$, the worst-case number of states required
to replace an $n$-state 2DFA by an equivalent halting 2DFA
is $4n-3$.
\end{corollary}

\begin{proof}
A halting 2DFA can be complemented without adding states,
preserving halting~\cite[Corollary~3.2]{GMP}. For a nonconstant
language keep one final state. Make moves into old final states
undefined and send each previously undefined working row to the
retained final state by a stationary move. For a constant
language one state suffices. Apply this observation to our
halting complement for the upper bound, and to any halting
recognizer of $L_N$ for the lower bound.
\end{proof}

\keepstart{8}
\head{Remaining questions}
It remains to determine the least $n_0$ for which the formula
holds for every $n\ge n_0$. There is also a separate alphabet
question. The witness uses the ability to prescribe the
instruction of every worker at a cell. Can a fixed alphabet
force the same state count?

\head{Reproducing the finite checks}
Run \texttt{python3 -B verify.py} in the directory of ancillary
files to reproduce the computations. We include a guide to
the programs and their expected output. The programs
enumerate finite tables, permutation actions and integer
inequalities used in the appendices. They need no list of
candidate automata as input. In particular the calculations
do not impose a time limit, a bound on the number of head
reversals or a halting requirement on the target.
\subsection{Guide to the proof}\label{sec:guide}
The lower bound rests on two questions. Where do the two
paths per label come from? Once we have them, how can we
prevent them from saving even one state per cell?
The first question is Proposition~\ref{prop:access}. The second
is the counting argument of Sections~\ref{sec:pressure}
and~\ref{sec:finish}.

\begin{center}
\begin{tabular}{@{}lrp{.77\linewidth}@{}}
\toprule
Appendix & Page & What it proves\\
\midrule
\ref{app:groups} & \pageref{app:groups} & How to recognize copies of a source permutation in the target.\\
\ref{ct:main} & \pageref{ct:main} & Which crossings can use the same target state at a cut.\\
\ref{sec:slots} & \pageref{sec:slots} & How much a pair of paths can save at one label, on average.\\
\ref{sec:large-static} & \pageref{sec:large-static} & How to choose permutations once exactly two paths per label remain.\\
\ref{app:transfer} & \pageref{app:transfer} & How omitting labels affects the number of crossings.\\
\ref{app:rectangles} & \pageref{app:rectangles} & Why the two directions cannot share an orbit at the small splits.\\
\ref{app:six} & \pageref{app:six} & How to obtain the first pair, including the cases of five and six labels.\\
\ref{app:shifts} & \pageref{app:shifts} & How to obtain the other pair while keeping the first.\\
\bottomrule
\end{tabular}
\end{center}
\appendix
\section{Finding copies of a permutation}\label{app:groups}\label{app:smallgroups}

\subsection{How to find copies}\label{sec:sections}
Fix a direction with $d$ labels at a guard $G$.
Let $H\le G$ consist of all units inducing even permutations
in both directions. Write $\theta:H\to\Alt_d$ for the chosen
projection and $P\le H$ for the subgroup fixing all opposite
source labels. A channel $x$ is
\emph{affected} if its stabilizer $H_x$ satisfies
$\theta(H_x)\ne\Alt_d$. Some even permutation then requires
moving $x$. The \emph{support} of a group consists of all
points moved by at least one element.

\subsection{Comparing two pairs of ranks}\label{sec:comparison}

We can count the available questions even before we know
the target's action. Put a variable interval inside a
larger one. Each outer path whose answer can vary must
ask its own question at the inner interval.

\head{Connecting the intervals}\label{sec:routes}

Let the outer guard $e$ use source sets $R_0,L_0$.
At the inner guard identify them with $R'\subseteq R$
and $L'\subseteq L$. For an inner unit $W$ use
$e\,C_1C_2\,W\,B_1B_2\,e$ in tape order, with columns
\begin{equation}\label{eq:connectors}
 \begin{array}{c|cc}
    &\text{rightward}&\text{leftward}\\ \hline
 C_1&R_0\longrightarrow R' & L_0\longrightarrow L_0\\
 C_2&R'\longrightarrow R' & L'\longrightarrow L_0\\
 B_1&R'\longrightarrow R_0 & L'\longrightarrow L'\\
 B_2&R_0\longrightarrow R_0 & L_0\longrightarrow L'
 \end{array}
\end{equation}
Use the identifications or identities shown, failing on
unused rows. Two columns at each end avoid any conflict
between rows, however the two guards' sets overlap.
When $W$ permutes the retained labels this \emph{aligned}
comparison gives an outer unit.

The inner guard has at least as many channels of each
sign as the outer one, by the subinterval count. At
equal ranks compare both ways. Thus the total $M(a,b)$
depends only on the ranks and is nondecreasing in each.
With $t_1,t_2$ copies in disjoint sections we have
\begin{equation}\label{eq:dimension}
                     at_1+bt_2\le M(a,b)\le w .
\end{equation}

\begin{lemma}\label{lem:same-ranks}
At fixed ranks any identification of the source labels
matches the two groups of units up to renaming target
channels within each sign.
\end{lemma}
\begin{proof}
Equality of channel counts forces every outer path
to traverse $W$ exactly once. The routes to the first
questions are fixed bijections on the two signs. So are
the routes from the replies to the outer exits, since
every reply is used already at the identity. The resulting
permutation in each direction is therefore a fixed
bijection, followed by the inner action and another fixed
bijection. Composing with the inverse of the reference
unit at identity gives a conjugation without changing the source
action. This embeds the inner group into the outer one
by Lemma~\ref{lem:channels}. Interchanging guards gives
equal orders.
\end{proof}

\begin{figure}[!htbp]
\centering
\begin{tikzpicture}[x=1cm,y=.8cm,every node/.style={font=\small}]
 \filldraw[fill=black!4,draw=black!45] (2,0) rectangle (9,3.24);
 \node at (5.5,3.66) {inner interval $W$};
 \node at (1.4,3.66) {$C_2$};
 \node at (9.6,3.66) {$B_1$};
 \draw[patha] (0,2.55) -- (5.5,2.55);
 \draw[ink,semithick,rounded corners=3mm] (5.5,2.55) -- (9.65,2.55)
                       -- (9.65,1.5) -- (9,1.5);
 \draw[pathb] (9,1.5) -- node[above,fill=black!4,inner sep=1.5pt] {$j=\pi(i)$} (2,1.5);
 \draw[ink,semithick,rounded corners=3mm] (2,1.5)--(1.35,1.5)
                        --(1.35,.45)--(2,.45);
 \draw[patha] (2,.45)--(11,.45);
 \foreach \a/\b/\c in {2.55/a_i/a_i,1.5/c_j/c_i,.45/b_j/b_j}{
  \node[above] at (2.45,\a) {$\b$};
  \node[above] at (8.55,\a) {$\c$};}
 \node[above] at (.25,2.55) {$i$};
 \node[above] at (10.75,.45) {$j$};
\end{tikzpicture}
\caption{A turned comparison. An outer rightward path takes the
value $j$ of a leftward permutation. The dashed segment is the
only one on which the permutation varies.}
\label{fig:turn}
\end{figure}
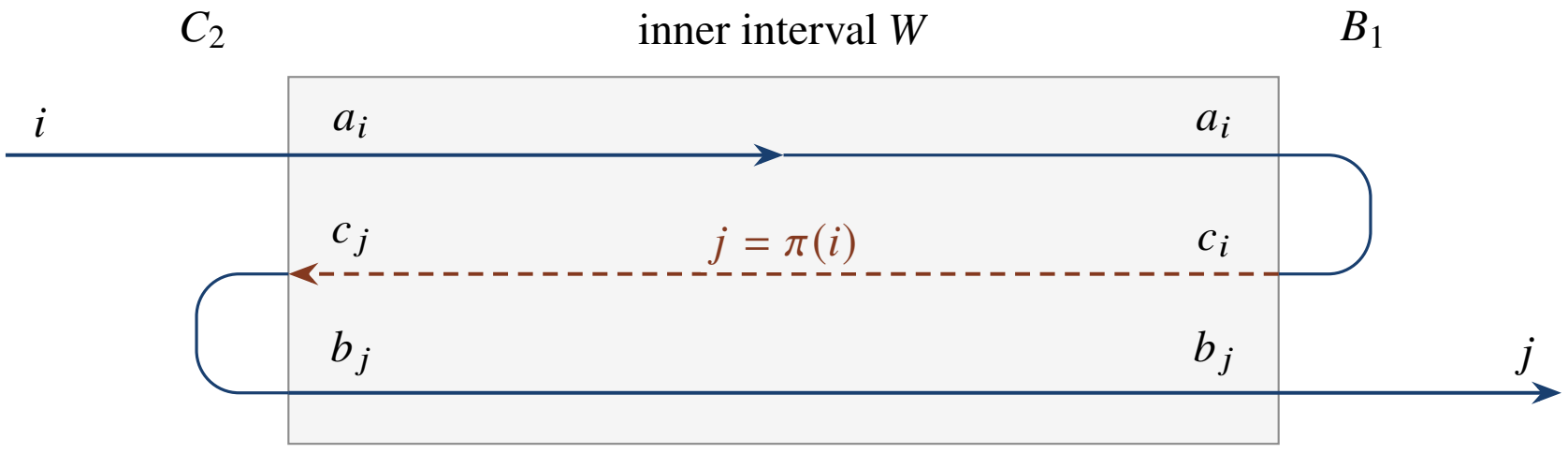

\head{Changing direction}
To read a leftward permutation on $s$ rightward labels
$a_i\in R'$, give each its own spares $b_i\in R\setminus R'$
and $c_i\in L\setminus L'$. At $B_1$ turn $a_i$ onto $c_i$,
at $C_2$ turn $c_i$ onto $b_i$, and at $B_1$ send $b_i$
to the old destination of $a_i$. Permute only the $c_i$
in $W$. Figure~\ref{fig:turn} shows the resulting
\emph{turned} comparison. Reflection exchanges the roles.

\head{Counting questions}\label{sec:smallranks}

Test $s$ labels by an inner section with $t'$ copies.
Let $V_\pi$ be the outer unit for permutation $\pi$ and
$V_1$ the reference. At reference count one through path
per channel. Name a rightward path by its input fiber,
a leftward one by its output, since the action inverts
leftward permutations. If all answers along the path
stay unchanged, $V_1^{-1}V_\pi$ fixes this point.
Thus changing $j$ arrows moves at most $jt'$ points.
The whole group of these ratios moves at most $st'$ points,
since only paths asking one of the $st'$ questions can
change. Testing all even permutations on an outer factor
alone now gives a subgroup of $P$ projecting onto it.

\begin{lemma}\label{lem:saturate}
In either comparison suppose the outer factor has $t$
transported copies and $s\ge4$. Then $t\le t'$. At equality
each of the $st$ corresponding paths asks just one varying
question, with the required argument and sign. In particular
the profiles agree.
\end{lemma}
\begin{proof}
Vary $\pi$ evenly on the $s$ labels, fixing the rest.
Each of the $st$ exit labels varies, so each path needs a
distinct question. At equality its only question is fixed
before reading $\pi$. To obtain $\pi(i)$ one cannot ask for
$\pi(j)$ at $j\ne i$, since $\pi(i)$ may still vary. Nor
can one ask for $\pi^{-1}(j)$, choosing a reply other than
$i$. Indeed any two compatible arrows extend to either
parity. The same argument with $\pi$ inverted proves the
other sign, giving equality of the two profiles.
\end{proof}

We call equality \emph{saturation}. This comparison works
with either fixed parity under separate identifications of
the inputs and outputs. When testing several permutations,
hold all but one fixed.

\begin{lemma}[Two transpositions]\label{lem:two}
Suppose both outer degrees are at least two and the
inner degrees are each at least two larger. For disjoint
transported lists with $t_1,t_2$ outer copies and a
section with $t'$ copies on either inner factor,
$t_1+t_2\le2t'$.
\end{lemma}
\begin{proof}
Keep two ordinary rightward labels and turn two leftward
ones through spare rightward labels. Interchange the two
ordinary and the two spare labels simultaneously.
This even permutation induces a transposition in each
outer direction. By transport, including for odd permutations,
$2t_1+2t_2$ paths change, with only $4t'$ changed questions.
Reflect for the other choice of inner factor.
\end{proof}

\subsection{Small supports}\label{app:aligned}\label{app:indices}
For $d\ge5$ the group $\Alt_d$ is simple and perfect.
A proper subgroup has index at least $d$ by the order
of a faithful coset action. Intersections of normal
subgroups projecting onto $\Alt_d$ still do so, since
the intersection of two contains all their commutators.
We call a subgroup of $P$ mapping onto $\Alt_d$ a
\emph{lift} of $\Alt_d$ alone. A lift of an element
means any preimage.

\head{Ruling out a single orbit}
Suppose a group induces $\Alt_d$ alone with two opposite
letters available. If just one orbit moves, every reply
there is possible at the first varying question. Thus for
a nonconstant test it suffices to allow source acceptance
at every such reply. No reply could then lead by fixed
operations to target acceptance, leaving an accepting
target run without a last question.

A first reply prescribes a coset of the projected point
stabilizer, possibly inverted. If this stabilizer fixes
no letter, launch on $1$ and accept unless its image
is $1$. If it fixes one letter and is transitive on the
rest, try two inputs, accepting if either answer lies in
a specified two-set. A failure returns on one opposite
letter to retry the second input, so two failures loop.
At least one input can still hit the two-set. The second
opposite letter allows a reflected launch. Both tests
are nonconstant.

The same exclusion holds with an additional moving orbit
whose every answer permits all permutations, when the
original orbit acts through $\Alt_d$. Indeed any replies
on the two orbits can occur together while allowing source
acceptance. Some reply on the first orbit visited must
request the second. Make it the very first reply. Now
every reply on that second orbit is excluded too.

\head{Kernel blocks}
Take a subgroup minimal among those projecting fully.
Its moving points have proper stabilizer images by
minimality. Each orbit splits into kernel orbits of equal
size, called blocks. These give the coset action on the
projected stabilizer. Indeed a permutation preserves a
block exactly when some lift fixes a specified point there.

\begin{lemma}\label{lem:natural-block}
If these blocks are permuted naturally on $d$ letters
and have size $r\le 2$, or $r\le5$ at $d\ge7$, they are singletons.
\end{lemma}
\begin{proof}
The normalizer of any Sylow subgroup of the kernel projects
fully by Sylow conjugacy. Thus the kernel is nilpotent.
The block stabilizer induces the same action on the block
as the kernel. Indeed the quotient is an image of
$\Alt_{d-1}$ of order at most $r!$, trivial by simplicity
and size or, at $r\le2$, by generation by three-cycles.
If $r>1$ it is a prime power, say $p^a$. The kernel
induces a $p$-group, since the
orbits of any normal Sylow subgroup have equal size dividing $r$.

Lift three-cycles to elements of three-power order, or
at $r=3$ lift double transpositions to elements of
two-power order. They fix stationary blocks pointwise.
Take two such lifts $g,h$ whose moving blocks meet just
at $x$. On this orbit their commutator consists of the
cycles $(u,g(u),h(u))$ over the points $u$ in block $x$.

On any triple we may thus number the points of its blocks
so that a lift rotates the blocks preserving numbers.
To add a block $z$, take a numbered rotation on $x,y,v$
and a conjugate supported on $x,z,w$ with $w$ outside that triple.
Their commutator rotates $x,y,z$ respecting the numbers
at $x,y$. Number $z$ accordingly. The rotations generate
the alternating group on the enlarged set by transitivity
on unordered pairs. This gives a subgroup projecting fully
but preserving numbers, contrary to minimality and
transitivity on this orbit.
\end{proof}

\head{When a kernel is transitive}
On an unaffected orbit the kernel of the projection
is transitive. If the pointwise stabilizer cannot project
fully it projects trivially by normality. Thus the action
there retains the quotient with transitive kernel.

\begin{lemma}\label{lem:fewmoves}\label{lem:primitivepart}
A permutation group of degree $h$ mapping onto $\Alt_d$ with
transitive kernel has $h\ge\max(2d,16)$.
\end{lemma}
\begin{proof}
Otherwise choose a prime power $p^a$ exactly dividing
$h$ with $h/p^a<d$, automatic below $2d$ and possible
through fifteen. A Sylow $p$-subgroup of the kernel
has at most $h/p^a$ orbits by orbit-stabilizer.
Its normalizer projects fully, hence so does the subgroup
preserving each orbit. On some orbit the action retains
the quotient by intersecting pointwise stabilizers.

Here we have a transitive normal $p$-group. The elements
of order dividing $p$ in its center form a nontrivial
characteristic elementary abelian subgroup of order $p^j$,
acting freely by transitivity. Conjugation on it and
permutation of its orbits have abelian common kernel,
acting by translations on each orbit. If conjugation
does not retain the quotient, the centralizer still
projects fully. Repeat on the smaller set of orbits of the elementary
abelian group. Thus
$|\Alt_d|$ divides $|\mathrm{GL}_j(p)|$ for some $p^j\le h$.

Through fifteen this fails by order. In characteristics
two and three the linear group order lacks a factor five,
and higher primes allow only dimension one. At $d\ge7$ use
$|\mathrm{GL}_j(p)|\le h^{\floor{\log_2h}}<d!/2$
for $h\le2d-1$. Check seven and eight directly. From
nine on, the inequality holds without the floor, since
$\log^2(2d-1)/\log 2$ has derivative below one.
\end{proof}

\head{Fixing unaffected orbits}
In any lift, take the intersection $D$ of pointwise
stabilizers of all unaffected orbits which can be fixed
while retaining projection. In $H$ intersect also with
$P$. This normal subgroup still projects fully. For $H$, it
is normal in the full unit group by conjugation. Consider
a remaining unaffected orbit. At any point $x$ there,
$D_x$ is normal in the full point stabilizer, which
projects onto $\Alt_d$. The image of $D_x$ is therefore
full or trivial. On each of its orbits there $D$ retains
the quotient. Otherwise the pointwise stabilizers of
all of them would project fully by conjugacy, hence so
would their intersection. We call these orbits residual.

Each residual orbit costs at least $2d$, or at least
sixteen at five. Indeed its kernel is transitive or the
orbit costs at least $|\Alt_d|$. Thus any lift
on fewer than $4d$ points, or at most $22$ at five, can
fix every unaffected point. Indeed there could be at most
one residual orbit. Fewer than $2d$ other points leave
at most one more moving orbit of $D$, acting through
$\Alt_d$ by the block count. Its projected stabilizer
fixes no letter or is a full point stabilizer by index.
The two tests exclude both possibilities.

For later use in $H$, any perfect lift on at most $5d$
points preserves each residual orbit. Indeed at most two
whole orbits could move. In this case $D_x$ projects fully.
Otherwise the orbit maps onto $\Alt_d$ by $ux\mapsto\theta(u)$
for $u\in D$. Choose $x$ fixed by the lift, possible by
size. The lift acts on these images by conjugation, thus
moving at least $|\Alt_d|-1$ points. Together with $D$
it still induces the quotient on each residual orbit. Indeed the new pointwise stabilizer
centralizes the action of $D$ and hence its quotient.
This applies to any minimal lift, since its commutator
subgroup still projects fully.

\head{Natural copies with a transitive kernel}
An action with transitive kernel cannot have a lift on
at most four natural copies and fixed points. Induct on the number of points. Write $G$ for
this group, $K$ for its kernel. Color the ordered pairs
of distinct vertices by $K$-orbits. Each color has equal
positive in- and outdegree everywhere. Its stabilizer in
$\Alt_d$ contains, for every arc of this color, all even
permutations fixing its endpoint labels. An unnumbered
endpoint imposes no condition. These alternating groups
act on sets of at least $d-2$ letters, hence intersecting
pairwise. They generate the alternating group on their
union by conjugating three-cycles. Thus if a color moves,
one label occurs on every arc. Fewer than half the vertices
carry that label, impossible by regularity.

Hence $G_x$ preserves each $K_x$-orbit and projects fully
by transitivity of $K$. On some such orbit the induced
action retains the quotient, by intersecting pointwise
stabilizers. The kernel is again transitive there. Choose $x$
fixed by the lift if possible. Then induction applies directly. If none is fixed and
$d\ge6$, restrict to the preimage of $\Alt_{d-1}$ fixing
its label and use the remaining permutations of the lift.

This leaves $d=5$ and degree $5r$ with $1\le r\le4$.
A Sylow five-subgroup of $K$ has only orbits of size
five by orbit-stabilizer. Its normalizer projects fully
by Sylow conjugacy, hence so does the subgroup preserving
each orbit, since $r<5$. But on each orbit it normalizes
a five-cycle group, so is solvable, a contradiction.

\begin{lemma}[First questions and last replies]\label{lem:firstlast}
Keep all $d$ letters in one direction and at least two opposite
letters. If the outer
guard has $s$ copies whose labels are transported by all units,
then in any inner group lifting
the alternating or symmetric group alone we need $sd$
distinct first varying questions and as many distinct
last replies. No orbit whose projected stabilizer fixes
no letter can supply both.
\end{lemma}
\begin{proof}
Each of the $sd$ disjoint paths must give a prescribed
image or preimage, so needs a varying question.
If one orbit supplied both, some assignment would give
the last reply directly to a first question. This fixes
the path's exit, yet multiplying by the stabilizer of
the question or reply can change the required answer.
\end{proof}

\begin{lemma}\label{lem:section}\label{lem:cheap}\label{lem:eight-cost}\label{lem:smallfive}\label{lem:six-small}
Suppose at least two opposite letters are available
and $\Alt_d$ alone lifts on $b$ points, with
\[
 b<4d\quad(d=5,6),\qquad b\le37\quad(d=8),\qquad
 b<5d\quad(d=7\text{ or }d\ge9).
\]
There is an isomorphic lift on just the affected points.
It has between two and $b/d$ natural copies. At five or six
it may have two natural copies and one extra orbit $E$,
of size six or ten as described below. This requires $b\ge3d$.

At five and six these are also the possible orbit types
of a minimal lift before removing unaffected points.

For each affected point, the image of its stabilizer in
$H$ is the stabilizer of its label. All units transport labels. On $E$
use the point stabilizers themselves as labels, acted on
by conjugation. If this holds on both sides, a shared
point requires at least the product of the degrees in
each support.
\end{lemma}

\begin{lemma}[Aligned comparison]\label{lem:aligned-small}
From a section on $t\le4$ copies, retaining any $d\ge5$ letters
and at least two opposite letters gives between two
and $t$ copies on the affected points, again with transport.
\end{lemma}

\begin{corollary}\label{cor:anchors}
At $(d,2)$ in either orientation there are two to four
copies on the $d$ letters, $5\le d\le N-2$.
\end{corollary}

\begin{proof}[Proof of the three statements]
The last claim about shared points follows since every
pair of labels occurs on the orbit of such a point.
We first treat a lift consisting of at most four natural
copies. Every affected point moves. Its projected stabilizer in
$H$ remains the point stabilizer by maximality, hence
all units transport its label by conjugation. Every
unaffected orbit can be fixed while retaining projection.
Indeed the preceding color argument applies to its
induced action.

If any copies are lost, at most three remain. Inside $D$
take a minimal lift. Its moving stabilizers still fix
letters. A proper subgroup inside a point stabilizer
costs at least $d(d-1)$, or fifteen at five. The latter
uses the whole support with a Klein stabilizer transitive
on the four other letters, excluded by the two-input test.
This test also excludes one orbit with natural blocks.
Hence block sizes are at most two, giving the section by
Lemma~\ref{lem:natural-block}.

This proves Lemma~\ref{lem:section} for $d\ge9$. In a
minimal lift the small-index theorem
\cite[Theorem~5.2A]{DixonMortimer1996} leaves only
point and two-set stabilizers, since $b<\binom d3$ and
$d(d-1)>b$. A two-set orbit would leave fewer than $d$
points, hence be the only one, contrary to the first test
above. Natural blocks are singletons by
Lemma~\ref{lem:natural-block}.

\head{Aligned comparisons}
First use affectedness relative to the group of ratios.
Its support is at most $td$. If all $4d$ questions occur
on distinct paths, each reply leads by fixed operations to
its reference exit. Hence each list's $d$ paths have the
same exit sign and are permuted among themselves. Each orbit
costs at most $d$, so cannot be residual. Otherwise the
support costs less than $4d$. Either way we can fix all
unaffected positions.
Take a minimal lift on the affected points alone. There
are at least $2d$ such points by the two cap tests.
Indeed fewer would give one moving orbit, whose projected
stabilizer fixes no letter or is a full point stabilizer.

Each affected point reads at least one real question.
Its projected stabilizer $J$ in this ratio group contains all even
permutations of the unread letters. Unless $J$ is a
point stabilizer, each path on its orbit therefore
reads at least two letters, giving index at most $2d$.
If $J$ is intransitive it then fixes no letter, by the
index bound above. Its index is at least
$\binom d2\ge2d$, using every available question on
this orbit. Our minimal lift must be transitive there
by index, contrary to the first cap test.

If $J$ is transitive, its stabilizer of a letter has order
at most $|\Alt_{d-1}|/d<|\Alt_{d-2}|$. Hence each path
on this orbit needs at least three letters. Since at
least $2d$ paths need one question each, the budget
of $4d$ questions allows only an orbit of size $d$, reading
exactly three letters per path. But the stabilizer in
$J$ of one of these letters would contain $\Alt_{d-3}$
at index
\[
                     (d-1)(d-2)/d ,
\]
which is not an integer.

Thus all affected points have natural labels, transported
by all ratios. If there are $td$ points every real question
is on a separate path. Each reply leads directly to its
reference exit, so the ratios permute the paths of each
list among themselves. Each list is transitive, hence
has one point per label and gives a natural copy.

Otherwise the minimal lift acts on at most $3d$ points.
A projected stabilizer properly inside a point stabilizer
would require the entire $3d$ at five, with a four-group
transitive on the remaining letters. This is excluded
by the two-input test, which also excludes one orbit
with natural blocks. Thus block sizes are at most two,
giving the section by Lemma~\ref{lem:natural-block}.

In either case apply the transport argument in $H$.
This proves Lemma~\ref{lem:aligned-small}. Apply it from
$(N-2,2)$, where $N-2\ge9$ and $w=4(N-2)+7<5(N-2)$,
to obtain Corollary~\ref{cor:anchors}.

\head{The remaining small supports}\label{sec:six-actions}
Take a minimal lift in Lemma~\ref{lem:section} for
$d=5,6,7,8$. Moving orbits whose projected stabilizer
fixes a letter are natural copies. Indeed at five and six a proper subgroup
inside a point stabilizer or a block of size three would
use the whole moving support, excluded by the two-input
test as before.

Every other moving orbit leaves $2d$ points outside it
by Lemma~\ref{lem:firstlast} at $(d,2)$. Its size is thus
at most $9,11,20,21$, respectively. All these stabilizers
are transitive, since the index is below $\binom d2$.
At seven and eight only index fifteen remains by
\cite[Theorem~5.2A]{DixonMortimer1996}. At five we have
the six Sylow five-subgroups, since a transitive proper
subgroup of index below ten has order ten.

At six a transitive proper subgroup of index below fifteen
either has index six or preserves a partition into triples
and has index ten. Indeed if it contains a three-cycle,
the supports of its conjugates cannot be connected, since
they generate the alternating group on each component.
The components must be two triples. The order then divides
$36$ and exceeds $24$, hence is $36$. Without a three-cycle the order
is not divisible by nine, since a Sylow three-subgroup
of $\Alt_6$ contains a three-cycle. The order is divisible
by six, leaving sixty or thirty. Order thirty would require
six Sylow five-subgroups, since the normalizer has order
ten. The remaining five nonidentity elements allow only
one subgroup of order three. Its normalizer preserves
a partition into triples, impossible since $30\nmid36$.

An index-six transitive subgroup of $\Alt_6$ is $\Alt_5$,
by the faithful coset action. Its action on the letters
is on the six Sylow five-subgroups, since a letter
stabilizer has order ten. Thus all such subgroups are
conjugate even in $\Alt_6$. Indeed this action extends
faithfully to $\Sym_5$, which cannot lie in $\Alt_6$ by index.
We call either nonnatural six-point action exceptional.

\head{Two nonnatural orbits}
All the listed orbits have singleton blocks. At five
and six we need at least one natural copy, since otherwise
each of the $2d$ paths would require two questions.
With just one natural copy there must be two nonnatural
orbits, since at least $d$ paths avoid the natural copy.
At seven or eight, two fifteens are possible only at seven,
with no natural copy. Indeed at eight neither could supply
the sixteen first questions.

In the cases with two nonnatural orbits call them $X,Y$.
By first and last, every path avoiding natural questions
must start on one, say $X$, and finish on $Y$. At least $3,1,12$
such paths, respectively at $d=5,6,7$, must ask exactly
twice. Indeed if $u$ paths avoid natural questions, the
cost is at least $2d+2u$ less the number asking exactly
twice among them. Here $u\ge5,6,14$ and $b\le17,23,30$,
taking $b$ to count only moving points.

The joint stabilizer of a point in each orbit fixes at
most $s=1,0,4$ letters respectively. At five and seven
it is nontrivial by order, and at five it has no element
of order three. At six at least one orbit is exceptional.
Two exceptional stabilizers intersect in order twelve
or sixty, by double transitivity on the six points.
With a partition stabilizer the intersection has order
at least six dividing twelve. None divides ten, the
order after fixing a letter.

\head{Counting paths with two questions}
Count only paths avoiding all natural questions and asking
exactly twice. Their expected number is at most $2s$, a
contradiction in every case. Use a uniform permutation
$p$ in the reading on $X$. Write $x\mapsto r$ for the
first answer, $y\mapsto v$ for the last. The instruction
$r\to y$ is fixed when $r$ leads directly to a question on
$Y$. The set of first questions is fixed before any answer.
It contains more than half of $X$, so any two replies can
occur together. Hence they must lead to distinct next questions.

For a request $p(i)$ the joint stabilizer of the two
arguments of $p$ must fix $i$, by multiplication on the
right. The same holds for the two images for a request
$p^{-1}(i)$, by multiplication on the left. With either
point fixed, at most a fraction $s/d$ of partners on
each orbit of its stabilizer can meet this condition.
Indeed that stabilizer is transitive on the letters,
so count incidences with fixed letters.

If $Y$ reads $p$, the arguments are $x,y$. For fixed
$x$ the uniform $r$ gives distinct destinations $y$ on
$Y$, hence success probability at most $s/d$ since
$|X|=|Y|$ unless $s=0$. For the images $r,v$, condition on
$r$. Then $v$ is uniform on an orbit of its stabilizer.
If $Y$ reads $p^{-1}$ the arguments are $x,v$, again
with $v$ uniform on an orbit of the stabilizer of $x$
given $r$. For the images $r,y$ fix $r$ instead. On
each inverse list at most $s$ first questions have a
suitable $i$, each receiving $r$ with probability $1/|X|$.
Summing over $r$ gives at most $s$ per list as claimed.

\head{The extra orbit}
We are left with two or more natural copies and at most
one nonnatural orbit $E$. If $E$ occurs, exactly two
natural copies fit. All projected stabilizers on
$E$ are maximal by index. If affected, they persist
in $H$, giving transport by conjugation. This rules
out an affected fifteen. Indeed a unit inducing an odd
permutation on these source labels would preserve it
by uniqueness. Composed with an even lift
it can fix a point, giving an odd permutation normalizing
its projected stabilizer. The latter is self-normalizing
in $\Alt_d$ by maximality and simplicity. Its normalizer in
$\Sym_d$ is therefore an index-fifteen
subgroup of $\Sym_d$, impossible by
\cite[Theorem~5.2B]{DixonMortimer1996}.

Any residual orbit must contain $E$ by the color argument.
First and last for $D$ require $2d$ other moving points,
necessarily the two natural copies. Thus on the residual
orbit the lift acts on $E$ and fixes all other vertices.
The setwise stabilizer in $H$ retains the quotient there
since it contains $D$ with transitive kernel. By uniqueness
an odd unit preserves the orbit and normalizes this action
and its kernel.

As in the color argument take a fixed vertex, available
by Lemma~\ref{lem:fewmoves}. If a color moves, its arcs
from this vertex end on $E$. The map from $E$ to colors
is equivariant, hence bijective onto the moving colors by
maximality. The same map occurs at every fixed vertex
since these point stabilizers are self-normalizing.
Thus the color has outdegree one and indegree at least
the number of fixed vertices. This forces one fixed vertex
and $|E|=15$. But the odd unit would normalize the action
on fifteen moving colors, impossible as above.

Hence all colors are fixed. As before, pass to the action
on a smaller orbit of neighbors retaining the quotient.
It must contain $E$, so it is unique. Indeed the lift is
transitive on $E$ and fixes every other point here.
At each step multiply the odd unit by a kernel element
to fix our vertex. It then preserves the smaller orbit and
normalizes its induced action. We cannot descend indefinitely
since the degree remains at least sixteen.

Thus we can fix every unaffected orbit. Minimize again
on the affected points. The same classification applies
and all stabilizer images are maximal, giving the stated
transport. With only two copies, no extra orbit and
three opposite letters,
Lemma~\ref{ct:short} gives a pair.
\end{proof}

\begin{lemma}\label{lem:keep-pair}
In an aligned comparison keeping all $d\ge5$ letters
and at least two opposite ones,
suppose the outer guard has a pair on them and a group at
the inner guard lifts $\Alt_d$ alone on fewer than $3d$
points. Then the inner guard has a pair on them.
\end{lemma}
\begin{proof}
Lemma~\ref{lem:section} gives just two copies. Their
signs agree with those of the outer pair by
Lemma~\ref{lem:saturate}.
\end{proof}

\begin{corollary}\label{lem:symmetric-small}
For $N=11,12$ at ranks $(d,3)$, $d=5,6$, the affected
points in degree $d$ have natural labels transported
by all units. There are between two and five positions
per label. With at most three there is a section.
\end{corollary}
\begin{proof}
Start at $(\ell,3)$ where $\ell=N-3\in\{8,9\}$. Take a minimal lift
of $\Sym_\ell$ alone. A moving orbit whose projected
stabilizer fixes no letter leaves $2\ell$ positions by
Lemma~\ref{lem:firstlast} at $(\ell,2)$. It costs at most
$2\ell+11<\binom\ell2$, so this stabilizer is $\Alt_\ell$
by \cite[Theorem~5.2B]{DixonMortimer1996}. Its two kernel
blocks have at most fourteen points each. The preimage
of $\Alt_\ell$ can fix them pointwise while retaining
projection. Otherwise the action on one such block
contradicts Lemma~\ref{lem:fewmoves}. Take a minimal
alternating lift after fixing all such blocks. Every
moving stabilizer now projects onto a point stabilizer by
index, since $\ell(\ell-1)>w$. Lemma~\ref{lem:natural-block}
gives at most five natural copies.

Align down to $d$. In the ratio group, first and last
at $(d,2)$ leave at least $2d$ other points for any
orbit whose projected stabilizer fixes no letter. Thus
an unaffected orbit retaining the quotient costs at most
$3d\le18$. Lemma~\ref{lem:fewmoves} leaves only sixteen
at $d=6$, since the Sylow argument also excludes seventeen
and eighteen using primes seventeen and three.

\head{Why sixteen cannot occur}
In the action on these sixteen points write $K$ for
the transitive kernel. The Sylow argument forces a Sylow
two-subgroup to have a central elementary abelian subgroup
of size sixteen, since no smaller linear group suffices.
Thus it is itself this regular translation group and
$K_x$ has odd order. Some orbit of $K_x$ is moved by
the quotient. Otherwise one such orbit would retain the
quotient with transitive kernel at smaller degree.
Thus at least six equal odd orbit lengths occur among
fifteen neighbors. They must be ones. Classes of vertices
with equal $K$-stabilizer have size at least seven,
dividing sixteen. Even with two classes, $K_x$ acts on
the other eight with equal odd orbit lengths, so fixes
them. Hence $K$ is regular.

The action is therefore affine over $\mathbb F_2^4$.
Any lift of a three-cycle moves at least twelve points,
since fixing an affine hyperplane pointwise gives order
at most two. But the sixteen reference paths together
ask at most $5d-2d=18$ varying questions. A random triple
rotation changes only nine or fewer in expectation,
impossible.

\head{Counting the labels}
Thus all unaffected points in the ratio group can be
fixed. As in the aligned proof each affected point has
a natural label. Indeed a proper subgroup inside a point
stabilizer costs $3d$ paths with at least two questions
each. An orbit whose stabilizer fixes no letter has at
most $3d$ questions by first and last. This excludes an
intransitive stabilizer since it needs $2d$ paths of
two questions. A transitive one needs $d$ of three,
with equality impossible by the same nonintegral index.

Take a minimal lift on these labeled positions and return
to affectedness in $H$. Each residual orbit must contain
at least $3d$ moving positions of this lift. With fewer,
the projected stabilizers fixing labels are point stabilizers
by index. Block sizes are at most two, so we have natural
copies, impossible by the color argument. Thus there
could be only one residual orbit. By first and last it
leaves at least $2d$ affected positions outside it, also
moved by our lift. This exhausts all $5d$ questions on
separate labeled paths, giving five natural copies as
in the aligned proof. Exactly three lie in the residual
orbit, again impossible by the color argument. Hence all
unaffected orbits can be fixed. The transport argument
now gives the claim.
\end{proof}
\section{Testing a crossing}\label{ct:main}
\subsection{Small supports and directions}\label{app:directions}
\begin{lemma}[Small supports]\label{lem:tiny-groups}\label{ct:support}\label{lem:binary-switch}
An element interchanging two source labels moves at least four
channels.
A three-cycle alone moves at least six. A subgroup
inducing just the Klein four-group on four labels
moves at least six channels in all. Each assertion
requires an unchanged opposite route and one further
route for a reflected launch.
\end{lemma}
\begin{proof}
Restrict to the indicated labels. The source acts there by translations on a group
of order two, three or four. Take the group generated by the
indicated element in the first two cases. In each case pass to
a Sylow subgroup for the relevant prime, still projecting fully.
A smaller support
would give, respectively, a transposition, a three-cycle,
or a two-group on four points. Indeed all moved orbits
have size divisible by that prime. In the last case the
action is regular, on two pairs, or dihedral on a square, by the subgroups of a Sylow
two-group of $\Sym_4$.

The square is impossible. Each point stabilizer has
nontrivial projection because the kernel is the central
half-turn. Launch the source at zero, accepting just on
a nonzero image. At the target every possible first reply
occurs for a nonidentity translation. None can lead to
acceptance without another question, leaving no possible
last question for the identity.

Use four copies in succession with independent translations.
Choose $g\ne0$, interchanging both pairs in the two-pair
case. Launch at zero. Output zero calls input zero of the
next copy, or rejects at the last copy. Output $g$ at
copy one or three calls input $-g$ of copy two. All other
outputs accept. Only the link from three back to two
needs an opposite route. The complement must accept just
\[
           (0,0,0,0),\qquad (g,g,0,0),\qquad
           (g,g,g,x)\quad\text{for all }x,
\]
the last assignments giving a loop.

The target now reads four independent variables by
regular actions, or eight independent bits on the pairs.
Each question can receive any reply at its variable for exactly
one setting.
Call the questions and replies on the all-zero accepting
run \emph{ordinary} and the others \emph{spare}. Every variable occurs
exactly once in this run. Otherwise we could change just
that variable, either missed entirely or by giving its
first question its last reply, and still accept.

Order the variables by this run. A link from a spare
reply to a spare question of a later variable gives
acceptance on changing just those two variables.
Choose the changes to take that link from the first
ordinary question involved and rejoin the ordinary
run at the second ordinary reply.

Now set every translation to $g$, changing every variable.
Consider the first link leaving the first variable after
one or more questions there. It must go from a spare reply
to a spare question. Indeed a return to its ordinary reply
or a jump to a later ordinary question would allow acceptance on
changing just the first variable. The same excludes an immediate
acceptance. This already excludes the two-pair
case, since no two-bit change is accepted.

Only the last ordinary reply can lead to acceptance,
as any spare reply could be reached by one change.
Consider the last link into the last variable from a
different one. It too goes from a spare reply to a spare
question, since entering at the ordinary question would
allow acceptance on changing just the last variable.
Both links must therefore give the unique accepted
two-variable change. So the first link goes to the
last variable, and the unique two changes are those of
copies one and two. With those two changes the link
joins the ordinary prefix to the ordinary suffix, both empty.
The other two variables are never read. This wrongly accepts $(g,g,0,g)$.
\end{proof}
\subsection{The common finite check}\label{ct:trace}
Join two fixed arms. Vary only words at their far ends.
Expose each target through that may change. For example on
a direct and inverse pair, permutation $p$ in word $X$ gives
\[
 D_X(a)\longmapsto f_X(p(a)),\qquad
 I_X(b)\longmapsto i_X(p^{-1}(b)).
\]
We call the two sides of each arrow a question and a reply.
A reply is a configuration, so it has a single next instruction
regardless of the question. Follow the fixed part of the computation
to the next exposed question, acceptance or rejection.
An infinite run rejects. We can follow a reply even when the
initial computation never reaches it.

A contact $f_P(u)\in\mathcal F_Q(v)$ at the cut now prescribes
$f_X(u)\to D_Y(v)$ at the variable words. The inverse contact
similarly prescribes $i_Y(v)\to I_X(u)$. If two first states
arriving from opposite sides are equal, insert one column
between the issuing arms. Both replies reach the same
configuration on this column, so their instructions agree.

The small tests below are specified by their source connections.
At the cut leave the arms unchanged, with an inserted column
only when comparing first states. Elsewhere two columns suffice
to connect consecutive stages. In the first prescribe the
arrivals from the left, in the second those from the right.
Make local turns and terminal decisions there. For each distinct
destination across the gap send its wires through one unused
row of the other column. At most four rows per direction are
needed in the local tests, including any initial passage.
For larger comparisons the two retained degrees sum to at most
$N$. At an outside end use a free row for the initial approach.

\head{Tracing the target}
An unknown row gives the instruction at a start or after a
reply. Each assignment of the variable words specifies the
reply to each question. For that assignment we give a list of
allowed tuples of ends, one entry per start, permitting wildcards.
Initially there is one start and the required end is the opposite
of the source answer. For a source cap with $d$ letters,
digits $0,\ldots,d-1$ return to the indicated input, $d$ means
success and $d+1$ failure. Thus $324$ accepts on 0, returns
to input 2 on 1 and rejects on 2. Launch at 0 unless specified.
\begin{enumerate}
\item Impose all prescribed links and equalities. Under each
assignment trace each start to an end, a repeat or an unset
row. A repeat means rejection.
\item Eliminate alternatives disagreeing with a determined end
or requiring different ends after two traces meet. Abandon a
branch if any list becomes empty.
\item If each list allows all its pending entries to be free
simultaneously, record the partial table. Otherwise choose
a pending constrained row, try every end and every exposed
question there, and recurse.
\end{enumerate}
Each branch fixes a new row. No valid table can be lost.
To expose another stage, fix that stage first. The preceding
tables are now its allowed tuples, keeping the old starts and
reply rows as starts and the old questions and terminal outcomes
as ends. We may keep fewer rows and combine unwanted ends,
including rejection, as \emph{other} when only an exclusion is
needed. The recursion is in \texttt{gates.py} and
\texttt{instructions.cpp}.

\subsection{A test with three letters}\label{ct:grouping}
Call the direction under consideration forward, even when it
points left. In the latter case reserve an opposite passage for
the initial approach. Counts of return passages below exclude
this one.

Order each fiber of a map $p$ from inputs to outputs.
The \emph{ordered table} starts the list at $b$ by sending
$I(b)$ to the inverse reply at the first input, or to $f(b)$
for an empty list. The direct question at a list member gives
the inverse reply at the next member or, at the end, $f(b)$.
For a permutation these are a direct and an inverse copy.
Under composition the outer lists prescribe in which order to
concatenate the inner ones. On three letters there are $60$
ordered tables (three letters in order with two separators).
An \emph{edit} sends just $a$ to $b$ and uses the order
$b,a$, or consistently the reverse. In either convention,
closure under the six edits gives all $54$ nonbijective tables
and identity, by appending each edit to every new table.

\subsection{Grouping one letter}\label{sec:three-copy}
We give one argument for two and three copies. Let the inner
guard $G$ have $q+1$ letters in one direction and the outer
guard $K$ just $q$. At $G$ vary the even permutations on $m$
copies, fixing all else. Use $q$ inputs, leaving a spare, and
group two outputs together. Keep the wiring fixed. Even when
the induced map is singular, the source follows it into the
groups and the opposite source action stays unchanged.
An assignment sending the spare to that group is \emph{ordinary}.
It gives a unit at $K$ with the induced permutation and the other
source action fixed. Normalize one ordinary assignment to identity
by multiplying at the output end by the inverse unit. Name the spare
$h$ and its mate $y$. Call arrows from the retained inputs
\emph{real}. On an inverse copy it is the reply that must be retained.

\begin{lemma}\label{ct:projection}\label{ct:transport}\label{lem:triple-chart}
Let $m=2,3$ and $q\ge m+1$. Suppose every lift of a three-cycle
alone at $K$ moves at least $3m$ channels. For two copies this
holds by Lemma~\ref{ct:support}. Allow $m-1$ return passages,
$m$ if all signs agree.

Then both signs occur. At $K$ we have all permutations on
$m$ simultaneous copies of the same signs as at $G$, fixing
everything else. One direct and one inverse copy, called active,
give ordered edits on every pair. A third, passive copy either
stays fixed under these edits or is direct and follows the source.
The active lists are unique. Every unit preserves the lists and
transports their labels, up to a possible Klein translation on
a passive list at $q=4$.

In ordinary use all $mq$ real arrows occur on separate paths,
and no outside path visits the lists. Exposing just these lists,
real direct questions come first and real inverse replies end
immediately. At reference exactly two spare questions occur on
active paths, both on one path at the mate. Every spare reply
occurs in some ordinary assignment.
\end{lemma}

\begin{proof}
With the spare arrow fixed, rotating three real letters must
change $3m$ paths. Thus each of their $3m$ arrows lies on
a different path. This holds at every ordinary assignment.

\head{The local wiring}
Keep three real letters including $y$, and $h$. Expose only
these $4m$ questions. At reference put the $m$ spare questions
one by one anywhere on the $3m$ paths, on new paths or nowhere
($210$ or $9\,242$ possibilities). Name each terminal by its start.
For each unused reply try every noninitial question and terminal.
Indeed the same starts must reach distinct terminals on all six
ordinary assignments. A reply never used can be filled arbitrarily.
Require the real arrows to remain separate.

For fixed spare arrow a real rotation rotates three paths per
copy, since their suffixes use only fixed questions. Give each
triple and each extra path either sign. Require sign preservation
throughout. Inverting the permutations on paths of inverse sign,
discard any system where a product of at most four ordinary
assignments lifts a three-cycle on fewer than $3m$ paths.

The checks here and below are in \texttt{three.py}. Every reply
occurs in ordinary use. Thus all continuations are known even
for singular assignments. At a join the returns between two guards
still carry each output to its own fiber.
An extra path occurs only with three
copies of one sign, thirty systems per sign. In these systems
cycling $x,y,h$ in that order for an unpaired $x$ permutes all
paths of just one sign. A power therefore gives identity although
the source merges $x$ into $y$, impossible.

In the remaining systems each real path has the sign of its copy.
Real direct questions come first and real inverse replies are
terminal. For unpaired letters direct replies are terminal too
and inverse questions first. This extends to all $q$ letters
by taking each two unpaired letters with $y$. A path containing
another real arrow would show it in one of these triples, and
a path using only spares would be extra.

\head{Testing the collapse}
Let $C$ be the diagram obtained by cycling $x,y,h$ in this
order. Its source map sends $x$ to $y$ and fixes the other
letters. The local check
shows that $C$ affects only these two letters on the lists,
with the same table for either unpaired $x$. Even permutations
fixing $h$ act simultaneously on the lists, so we can place
$C$ on any ordered pair. For $q=3$ the two choices of $x$
cover both orbits under rotations. Swapping $y,h$ and the two
unpaired letters gives the latter transposition, possibly
permuting copy indices at $y$.

Here is the test used now and below. Use $m+1$ letters numbered
from 0 and take all products of at most five of the given tables
relabeled on these letters. For now the only table is $C$.
In the all-direct case with no index change include the
ordinary permutations too. Equal diagrams with different source
maps rule out the wiring.

Launch at 0. Output 0 accepts, and each other output returns
to its own input, except that output $m$ rejects for mixed
signs. Call a table positive if the target must accept.
For each positive table, try to list the questions in order of
use. Stop when no negative table agrees on the answers so far.
Before then another question is necessary. Try each unused
question unless some agreeing positive table would give it
no exit or a reply already seen. Indeed the same computation
would fail or repeat on that table. Failure to build a list
for even one positive table rules out the wiring. The search
needs at most $2^{12}$ sets of questions per table.

In order of increasing number of direct copies, the counts are
\[
\begin{array}{c|rr}
m &\text{without extra paths}&\text{survivors}\\\hline
2&(12,9,24)&(0,2,0)\\
3&(120,62,80,300)&(0,8,12,0).
\end{array}
\]
In each survivor there is no index change. The diagram
$E=C^2$ acts by one of the cycles $(D_x,D_y,I_x)$ or
$(D_x,I_y,I_x)$ on one direct and one inverse copy.
Only a passive direct copy may also change, by sending $x$ to $y$.
These are the claimed edits. The two active mate paths at
reference have lengths one and three.

\head{Transport}
Compare the simultaneous transposition $T$ on $x,y$ with a
second such lift $T'$ on $m$ transpositions. This includes
lifts obtained by conjugation, after correcting the source
permutation. For any third letter $z$, the commutator of $T'$
with the original lift on $x,z$ moves at least $3m$ points.
It is the square of a product of matchings with $2m$ edges
altogether. Isolated edges contribute nothing and $r\ge2$
connected edges contribute at most $r+1$ points. Hence there
are $m$ paths of length two.

Each edge of $T'$ therefore has exactly one endpoint labeled $x$ or
$z$, and likewise one labeled $y$ or $z$. Thus it joins $x$
to $y$ or avoids both. In particular $T'$ preserves the set of
positions labeled $x,y$. On these positions try
every partial matching between them on each sign. Apply the
same test using $E$ and its conjugate by $T'T$, whose source
action is identity. With one copy of a sign there are two
matchings, with two there are seven. Trying all styles of
edit excludes every matching missing an active edge
($6$ cases for two copies, $72$ for three).

So in any second system of simultaneous permutations the old
active positions at $x$ move under all transpositions $xy$.
They must be labeled $x$ there too, and following these
transpositions identifies the whole lists. If the active
choices differed, reversing the argument would identify all
three labeled lists. But applying the test with both edits
excludes all $13$ possibilities up to interchanging the two
majority lists (three unordered pairs of styles with one
direct list, ten with two).

Apply this to conjugation by any unit. For two copies we may
even restrict to a semantic triple preserved as a set.
On a third list an edge avoiding $x,y$ must have an endpoint
at every other $z$, so this can happen only for $q=4$ and
the edge is complementary. A permutation preserving each
partition into two pairs is a Klein translation.
\end{proof}

\begin{corollary}\label{ct:pairchart}
Suppose at active degree $d\ge4$ even permutations move just
a direct and an inverse copy. Group one spare with one mate,
keeping the opposite wires and at least one return passage.
At the smaller guard we have a transported pair and all
permutations on it alone. If the number of throughs drops
by at most $2d-3$, every prescribed mark at the larger guard
can be used in a triple test with any two companions.
\end{corollary}
\begin{proof}
By the lemma each triple admits all $60$ ordered tables.
Each path makes a positive odd number of through traversals
of the larger guard, all with distinct signed exits. One path at the mate makes at least
three. If every unmerged letter had a long path on either sign,
the loss would be at least $2+2(d-2)$. Thus one unmerged letter
has both paths short. At loss two this holds for every unmerged
letter. Splitting at the larger guard preserves both contacts
since no other through is visited. Place the mark by an even
permutation, exchanging the companions to correct parity.
\end{proof}

\subsection{Recognizing a pair by its support}
\begin{lemma}\label{ct:short}
Suppose the active degree is at least four and the symmetric
group is available. If a lift of a three-cycle alone moves
fewer than nine positions, then there is a fully transported
pair with all even permutations on it alone. Every lift by
two physical three-cycles uses these same two lists. Allow
two return passages, or just one when the given lift already
has one three-cycle of each sign.
\end{lemma}
\begin{proof}
Raise the lift to a power so that its order is a power
of three and its image is still a three-cycle.
The support bound forces two three-cycles. Take any two such
lifts $g,h$ on different semantic triples in a four-set.
They generate a group mapping onto $\Alt_4$. Call the
support of each physical three-cycle a triangle. Join two
of the four triangles when they intersect.

If connected, they give a single moving orbit of at most nine
points, so its point stabilizers have nontrivial image.
If these images fix no letter, test whether the image of 0
differs from a given letter. Otherwise each first answer
specifies just one arrow. Test whether either of two inputs
lands in a given two-set, using one return. Both tests are
nonconstant but every first answer allows source acceptance.
All replies occur as first answers, so none can lead to target
acceptance.

A component of three triangles gives the alternating group
on six or seven points. Indeed, say one triangle of $h$ meets
both triangles of $g$. Its conjugates by powers of $g$ cover
this component and intersect, either at a seventh point or
on the triangle met twice. Two common points let us add one
new point by conjugation, obtaining the alternating group on
the enlarged set. With one common point, conjugating one
triangle by the other first gives a two-point overlap. The kernel of the action
on this component acts only on the fourth triangle and has
order at most three. Its image is therefore trivial by
normality in $\Alt_4$.
Neither $\Alt_6$ nor $\Alt_7$ maps onto $\Alt_4$, by simplicity.

It remains to consider components of at most two triangles.
The cube of the commutator of $g,h$ is trivial except where
two triangles meet in two points. Indeed a one-point overlap
gives a three-cycle. On the letters this cube is a nonidentity
double transposition and together with its conjugate by $g$
generates the Klein group. By Lemma~\ref{ct:support} both
components must therefore be four-sets. The kernel on either
cannot have nontrivial image, since such a normal image
would contain the Klein group, lifted on at most four points. Thus each
four-point action projects onto $\Alt_4$ and is contained
in $\Alt_4$ by parity. It is the natural action, labeling each point by the letter
fixed by its stabilizer. The signs are opposite by
Lemma~\ref{ct:projection}, or immediately if given.

On either sign a competing triangle meets the other three
triangles in two points each. Hence it contains the three
separately omitted points and is the original triangle.
Units preserving the four letters transport the omitted points.
Two four-sets sharing a triple agree there by equivariance
under its full symmetric group, whose center is trivial.
Changing one companion at a time gives one name per sign
for every letter. The rotations generate all even permutations.
A subgroup inducing $\Alt_4$ alone on at most eight points
contains these rotations by taking powers. Their eight points
exhaust its support and transport determines its action.
\end{proof}

\subsection{The tests at a cut}\label{ct:cut}
Use a pair on four letters with the twelve permutations of
either parity, or a pair on three with the 54 nonbijective
ordered tables. All other questions are fixed.
These choices allow independent numbering of inputs and outputs.
We may use an independent triple at either end, with one
return passage unless otherwise stated.

\head{Detecting the launch}
For a triple with cap $324$ launched at $a=0,1$ the recursion
forces $i(1-a)\to D(1-a)$ and forbids any direct question at
$i(a)$. Prepend a triple sending its outputs to $001$ in that
stage. This gives the same rule on all three inputs of the
new stage. Prepending four letters with destinations $0012$
gives it on four. Call each such continuation a \emph{relay}.

In detail, to prepend a stage $X$ feeding a relay $Y$,
keep starts $i_Y(j)$ and ends $D_Y(j)$, combining all other
ends. For each assignment at $X$, every start requires its own
end except the one at the launch of $Y$, which requires other.
Expose $X$ and inspect the instructions at its inverse replies.
For a variant return the last output $e$ of $X$ to its input
1 and send the others in order to the relay. Launch at 0.
The same rule holds with end $I_X(e)$ replacing $D_X(1)$,
and $i_X(0)$ cannot ask any direct question or $I_X(e)$.
These checks and the next comparisons are in \texttt{relay.py}.

\begin{lemma}\label{ct:fresh}
Join two stages $X,Y$ of the same size. A landing is the first
retained input at $Y$ reached from an output at $X$.
Neither $f_X(u)\to D_Y(v)$ nor $i_Y(v)\to I_X(u)$ is possible if
\begin{enumerate}
\item three distinct landings include $v$ and the different landing of $u$,
\item $u$ and another output give distinct landings both different from $v$, or
\item $u$ turns back by an opposite wire and there are two
distinct landings. On four letters require that two landings
different from $v$ are available, or that three are available.
\end{enumerate}
\end{lemma}
\begin{proof}
Use a relay at $Y$. On four letters use the following lists
of landings at $X$, omitting dashed outputs and writing $r$
for the return to input 1:
\[
 (012-,0,1),\quad (01--,0,3),\quad(01r-,2,3),\quad
 (01r2,2,v).
\]
The last two entries of each tuple give $u,v$, with the final
$v$ arbitrary. On three letters use $012,01-,01r,01r$,
changing 3 to 2. Launch at 0 and omit assignments with a
dash or repeated turn. Impose each link separately. No table
survives except for the first two four-letter tests. There
repeat for launches 1 and 2. Prepend a triple feeding $012$
to $X$, retaining just the four starts $i_X(j)$ from the
preceding tables for the indicated launch. Neither link survives.
\end{proof}

\begin{lemma}\label{ct:preimage}
Write $\pi:H\to J$ for the issuing column and
$T:(J')^c\to(H')^c$ for the receiving one.
Suppose both links hold at a common $y$.
With three common forward wires, or two for triples,
$x=\pi^{-1}(y)$ belongs to $H'$. Allow a common opposite
wire in reflected travel.
For triples and equal $J,J'$ two forward wires suffice even
without a common opposite passage.
\end{lemma}
\begin{proof}
Otherwise $p=T^{-1}(x)$ turns to $y$ at the join.
Number $y$ by 0. On four letters return output 3 of $Y$
locally to input 0 via $p$ and use the relay variant.
Launch through other common outputs 1 and 2, so the list at
$X$ is $-12-$. Require $i_Y(0)\to I_X(0)$ and end other
at $f_X(0)$, since $D_Y(0)$ differs from the replacement end
$I_Y(3)$. Six partial tables survive in each parity, none
after prepending the same triple as above.

On three letters fix an edit at $X$ sending 0 to 1 and missing 0.
By both links $i_Y(0)$ must now ask $D_Y(0)$.
If $p\in J$, name that output 1 and launch $Y$ at 0,
contrary to the relay. If $p\notin J$ in reflection, use $p$
itself on the initial approach to obtain the same contradiction.
In rightward travel with another common forward wire, use it
to launch $Y$ at 1. Return output 0 along $p$. Cap $034$
forbids the required instruction. When $J=J'$ we necessarily
have $p\notin J$.
\end{proof}

\begin{lemma}\label{ct:opposite}
\begin{enumerate}
\item First states in opposite physical directions cannot agree.
Use one opposite wire per arm, allowing two on each arm for
two inverse states, and two on the receiving arm for a reflected
direct--inverse comparison.
\item With one common wire each way an inverse first cannot
be a direct entrance in the other source direction.
\end{enumerate}
\end{lemma}
\begin{proof}
Here are all the source connections for \texttt{opposite.py}.
Use stages $X,Y$ of either size, with auxiliary triples $K,W$.

\head{Inverse replies}
Use order $K,Y,X,W$, traveling right except at $Y$.
Launch $K$ at 0. Its outputs 0 and 2 succeed and fail,
respectively. Send 1 to $X$ input 0 along the common passage.
Feed $X$ into $W$ by $012$ or $0120$. At $W$ send 0 back
to $Y$ input 0, and succeed on 1, fail on 2. Return $Y$
output 0 to $K$ input 1, the rest to 2, using two local
returns through $K$. For equal firsts insert a column between
$X,Y$ with distinct rows for both passages. For (ii) leave
the join untouched.

Write $j=1$ if $Y(0)=0$ and 2 otherwise. Expose $K,W,X,Y$
in order. At $K$ the cap is $(3,e,4)$, where $e$ is the
color reached at $W$ with colors $(j,3,4)$.
After $W$ retain just $f_K(1),i_K(1),i_K(2)$ and its six
replies. After $X$ there are 38 or 76 tables at degrees
three and four, for each $j$. For $a,b\in\{0,1\}$ there
are none with $i_X(a)\to D_Y(b)$, $i_Y(b)\to D_X(a)$,
or equal instructions at the inverse replies. Nonlaunch
positions can be numbered 1.

\head{Direct replies}
Use $K,X,Z,Y$, with $Y$ traveling left and $Z$ the inserted
column. Number the marked outputs 0 on both sides.
Pick a last output of $X$ distinct from both marks.
Send it through $Y$ along an opposite wire and turn to $Y$
input 0. Drop one unmarked $Y$ output, namely this last
row if present. At $K$ launch at 0, send 0 and 1 to the
same inputs of $X$, fail on 2. On $Z$ color the other $X$
outputs $13$ or $131$, returning color 1 to $K$ input 1 and
succeeding on 3. Use both colors on the retained $Y$ rows,
respecting common rows. If at least two are shared choose
one other than the $X$ mark for its unique color 3. Otherwise
a free $Y$ row supplies the missing color.

At $K$ keep starts $f_K(0),f_K(1),i_K(1)$ and ends
$D_K(1),I_K(0),I_K(1)$ and other. Use the color reached at
$Y$ as the last $X$ color. Discard the omitted output and
the case where both paths into $X$ have color 1.
Expose $X,Y$ in order. Equality at $f_X(0),f_Y(0)$ leaves
no table.

\head{One of each}
At the inserted column send every $X$ output except the last
to the corresponding input of a relay at $Y$. Number the
marks 0. In reflection choose the initial passage avoiding
that output and omit any colliding row. The relay check
excludes equality at $f_X(0),i_Y(0)$.
\end{proof}

\subsection{A third list}
If the extra list stays fixed under edits, use the ordinary
tests on three letters. Otherwise it is direct and follows
the source. Only the following three-letter check is needed.

\begin{lemma}\label{ct:shadow}
Use the ordered tables on a pair with an extra direct list
giving the source value. Allow two return passages.
With three distinct landings, a link to a wrong label is
impossible. Two matched links rule out a local return to
their label at $Y$. A direct first and an inverse first
cannot coincide if an inserted column can provide the three
landings and the requisite opposite passages on distinct rows.
With landings $012$ and a fourth retained input $3$ at $Y$,
neither link from 1 to 3 is possible.
\end{lemma}
\begin{proof}
Use all 60 ordered tables on a triple. Launched at 0 with
cap $123$, the check of Section~\ref{ct:trace} gives $2\,276$
partial tables. None permits $i(1)\to D(1)$. For a local
return at 1 fix $X$ at the edit $1\to0$. Launch through
$X$ at 0, return output 0 of $Y$ locally to 1 and output 1
through $X$ to 2. This gives the same cap at $Y$. Since
the list at 1 in the edit is empty, the two links give
\[
             i_Y(1)\to I_X(1)\to f_X(1)\to D_Y(1),
\]
a contradiction.

For landings $012$, launch $X$ at 0 and use colors $123$
at $Y$, returning to the indicated inputs of $X$.
For each permutation $p$ at $Y$ this leaves colors
$1+p(j)$ at $X$. Fixing $p$ at $X$ instead leaves launch
$p(0)$ and colors $(p(1),p(2),3)$ at $Y$. Thus each of
the twelve cases gives the same cap up to numbering.
Trace through the fixed permutation from the start and
each reply of the other stage, keeping its compatible cap
tables. At the first unset row allow any question to
the fixed stage or any end still possible. Branch on a row
with fewest choices, breaking ties in row order.
The checks for $f_X(0)\to D_Y(1)$, $i_Y(1)\to I_X(0)$,
and equal instructions at $f_X(0),i_Y(1)$ fail in
$363$, $198$ and $423$ calls respectively (\texttt{third.py}).
For equal firsts use the inserted column to send the
direct mark to an input other than the inverse mark.

Finally retain only outputs $012$ at $X$ and let 3 denote
an additional input at $Y$.
At $Y$ precede the variable triple by the fixed edit
$3\to0$, leaving the three landings unchanged. Put 3 last
in the fiber to take $D(3)$ to $f(0)$ for a direct link,
or first to take $I(0)$ to $i(3)$ for an inverse link.
Either order is available using the edits on a triple
containing 0 and 3. This would give a wrong link from 1
to 0 on three distinct landings.
\end{proof}
\section{Counting the possible preimages}\label{sec:slots}\label{sec:finite-slots}

We prove Lemma~\ref{lem:random-site}. Here is the tradeoff. If a pair of names allows many preimages
it can save more at this cut, but fewer emitting sets admit
all those preimages. We make this precise by counting sets.

Divide the $c$ names at
$J,y$ into $d$ direct and $c-d$ inverse names by
Lemma~\ref{ct:opposite}(i), assigning unused names arbitrarily.
Both kinds are needed for a double. Make $k=d(c-d)$ slots,
one column per inverse name and one slot per direct name in it.

\head{The score}
For each use of a slot on a set $S$ of opposite wires record
$\pi^{-1}(y)$. At intersecting uses, both records avoid both
sets by Lemma~\ref{ct:preimage}. Thus if the uses meet pairwise,
all recorded points form a fixed support contained in $H=S^c$
at every use. Allow the slot whenever the uniform $m$-set $H$
contains this support. Give unused slots singleton supports. We call the number
of points in a support the size of its slot.

A slot of size $r$ scores $2r$. Two available slots in one column
score $2r+u$ if the smaller adds $u$ points to the larger of
size $r$. By Section~\ref{sec:pressure} it suffices to bound the
mean best score, zero if none, by $(c-1)a_m$, strictly
for $N\ge12$, $m\ge p$ and $c>1$.

\head{Exceptions}
There are no disjoint uses when $m<p$.
Disjoint uses $U,V$ exhaust the points at equal halves and
leave just $z$ if $m=p+1$. A use meeting both needs a point
outside both. Thus at equal halves only two uses are possible.
For $m=p+1$ if all uses omit $z$, use the singleton $\{z\}$
with two extra masks. Otherwise a use containing $z$ has the
form $U-i+z$ up to symmetry. Any use meeting both $U,V$ needs
record $z$, so must miss this new use. It consists of $i$ and
$p-1$ points of $V$ and excludes another use containing $z$.
Thus there are at most $p+3$ uses then, and at most $2m$ if
none meets both. Allow full score $2m$ on the exceptional masks.

Put $a=2m/N$, $b=\min(1,a)$, $h_i=i(i+1)/2-1$. The chance of
including $i\ge1$ specified points satisfies
\[
 P_i=\binom{N-i}{m-i}/D\le a2^{-i}b^{h_i},
\]
by multiplying successive ratios. Thus $2iP_i\le a$. Also
$4m^2/D<a$ and $a+4m/D<a_m$ when $m>p$, by ratios
from $11,12$. Hence addition suffices for $c\le3$, since
$k\le c-1$. For $c>N$ use the bound $2m$.

\head{Fourteen or more names}
Take the least $j\ge0$ with $c\le20\cdot2^j$, and put $q=5+2j$.
Grant $2qb$, paying each available slot $2^{r-q}b^{-h_r}$
if $r\ge q$ and each available pair $2^{i-q-2}b^{-h_i}$
at union size $i=r+u$.
For $b=1$ this covers every score by $z-1\le2^{z-2}$
for integer $z$, applied to $i-q$, and $r-q+1\le2^{r-q}$
for $r\ge q$. For $b<1$, the grant decreases by $2q/N<1$. At $i\le q$ this is harmless, using the slot payment
at $r=q$. Above $q$ the pair payment increases by at least
$h_{q+1}(1-b)/2\ge2q(1-b)$, as does the corresponding
single payment. For a singleton the ordinary payment is zero,
so its two extra masks can use the entire single budget.
For this case and a slot with only exceptional masks the charge
after the grant is at most $2m(2m-2q)/D\le a2^{-q}$.
Check $14$--$17$ directly. From $18$ use $2^q\le N^2/3$
and $N^2(N+1)^2\le3D$, by ratios.

The mean divided by $a$ is at most
\[
 2q+2^{-q}(c-d)(d+\tbinom d2/4)
 \le 2q+2^{-q}(c^3/54+7c^2/32)<c-1 .
\]
Check endpoints by convexity, first $14,20$, then
$10\cdot2^j,20\cdot2^j$ for $j\ge1$. The margins there
are positive at $j=1$ and increase on doubling.

\head{Four to thirteen names}
There are at most 42 slots. Here is the finite calculation
in \texttt{counting\_pairs.cpp}. Grant the first $t$ levels
of the score, trying $0\le t\le8$. For $c\ge9$ start at
$t=3$, for $c\ge12$ at six. Group sizes below the respective
cutoffs $1,2,3$ with that cutoff, since a pair led by such a
smaller size cannot beat the grant. This grouping is only
for counting and leaves their possible additions unchanged.

Call sizes at least five large. For scores through eight truncate
large supports to any five points. Pay each large slot separately
for its higher single levels, at most $(2r-8)P_r\le2P_5$.

For $N<24$ treat a slot with only exceptional masks as
large. Allow at most $u=2$ masks when $m=p$ and $u=2m$
when $m>p$. Charge $\max(2P_5,(2m-t)u/D)$.
For the extra masks of a singleton add $2(2m-t)/D$ to each
slot of the lowest class when $m>p$.

From $N=24$ we may omit all exceptions, using the smaller target
$a+(1+2m-N)/(2N)$ in place of $a_m$. Indeed at most $4(c-1)$
slots each cost at most $4m/D$ extra for $m=p$, or $4m^2/D$
for $m>p$. Four times these bounds is less than
$(1+2m-N)/(2N(2N-1))$, by ratios from $24,25$.
The first calculation also uses this smaller target from
$N=12$ to $23$, after allowing exceptions.

\head{Why the calculation ends}
For $N\ge210$ the truncated supports fit on $42\cdot5=210$
points, even if we separate them all.
Pair opposite colors among the $m$ present and $p$ absent
points, leaving at most one unpaired. Select the 210 points
in random order without replacement. Given $v$ complete pairs
and whether an unpaired point of sign $\delta$ occurs
($+1$ present, $-1$ absent, $0$ none), the colors are a random
ordering of $v$ pairs, the possible extra point and
$210-2v-|\delta|$ independent fair coins. Indeed, for any partly selected
pair we can interchange its two members independently.
There are $106+105+105=316$ possibilities for $(v,\delta)$.
Check each such
law against $1+(\delta+\max(0,\delta))/210$ per unit of $c-1$.
Its average is at most the reduced target, since any unpaired
point occurs with probability $210/N$. Contributions already
bounded by a multiple of $P_i$ use the corresponding inclusion
probability in each law, averaging back to $P_i$.
This works even when the successful grant $t$ varies
between laws, since the charges for ranks above five
made before conditioning are independent of $t$.

\head{One counting rule}
Write $[x^i]_*$ for the chance of including $i$ specified
points, extending linearly to polynomials. Thus
$[x^i\prod(1-x^r)]_*$ means that $i$ points are present and
disjoint sets of the listed sizes all miss. We may separate
groups of slots to bound the chance that some group succeeds
by an increasing rule. Indeed, for independent choices of
probability $x$, splitting a shared point between one group
and the rest increases that chance by $x(1-x)$ times the
probability that changing that point alone would change
both answers. Apply the bracket. For 210-point laws each
such difference is nonnegative because all the points fit.

For $N<210$ we use this rule on at most $p+2$ slots.
Even with more formal points than $N$, a record of $i$
presences and $s\le p+1$ absences has nonnegative bracket
$[z^{m-i}](1+z)^{N-i-s}/D$, by binomial expansion.
Record which slots are ready apart from the shared point
and the first missing point at each other slot. At least
two must be ready, so even the additional absence for $1-x$ fits.
The records are disjoint when we inspect the points of
each slot in a prescribed order.

\head{The calculation}
At each level $l>t$ through eight separate the slots with
$2r\ge l$ from one another and from the rest. For their
truncated sizes $A$ charge $1-[\prod_{s\in A}(1-x^s)]_*$.
If the array exceeds the slot limit, use this for up to
$p+2$ such slots, add the individual probabilities for
the rest and cap at one.

In each column order the slots by increasing size.
A slot of size $r\le5$ has $j$ earlier partners adding
$u_1,\ldots,u_j$ points. Charge for its extra levels $l>2r,t$
up to $3r$
\[
 \left[x^r Q_l\left(1-
  \prod_{i:\,2r+u_i\ge l}(1-x^{u_i})\right)\right]_*,
 \qquad Q_l=\prod_{\substack{s\le4\\2s\ge l}}(1-x^s),
\]
where the product for $Q_l$ uses the whole array.
A bonus is needed only if the single tests fail.
We keep only failures from sizes at most four.
Dropping any other failure enlarges the bound, since
a record for the difference includes at least two successes. Add over
possible later slots, separating their partners' added sets
within each term by the same rule. The records for this
addition have at least two successes. Above the slot limit
use $Q_l=1$ throughout. With more than five partners take
five uniformly and multiply by $j/5$, since each winning
partner is retained with probability $5/j$.

For each fixed $r,j$ maximize the sum of these charges over $1\le u_i\le r$,
obtaining $w_r(j)$, with $w_r(0)=0$. For size five also
allow $jP_7$ to cover larger slots, since $uP_{r+u}\le P_{r+1}$
in the original experiment. Replace $w_r(j)$ by its maximum
so far as $j$ increases.
For each $1\le h\le j$ charge the largest positive increment
$w_s(h)-w_s(h-1)$ over sizes $s\ge r$ present in the array, or zero. Thus we can pack
the sorted sizes into columns one at a time. Indeed, in
any prefix with column counts $b_i$ the number charged at
index $h$ is $\sum_i(b_i-h)_+$, greatest under this packing.
This bound only increases on replacing $d<c/2$ by $c-d$.

Try all multiplicities of the sizes in the retained
classes. Round probabilities outward in
units $2^{-43}$. For the 210-point laws the inclusion
probabilities are the elementary symmetric means of $v$
ones, $v$ zeros, the possible unpaired color and the remaining
weights $1/2$. To adjoin a weight $w$, replace the mean
of order $i$ by $(1-i/h)$ times that mean plus $(i/h)w$
times the previous mean of order $i-1$, where $h$ is the new
length. Multiplication by $1-x^s$ subtracts the entry
at $i+s$ from the entry at $i$.
Of $30\,422\,786$ lists only 345 need sharpening, all at
$N\le29$.

\head{The remaining lists}
Expanding the lowest and highest classes gives 493 lists or
801 with both orientations. In \texttt{counting\_pairs.py}
try all column arrangements, with no grant and the original prices.
Charge exceptional masks in full, assigning a dummy size $m$
to a slot with only such masks.

Bound the number of sets containing some support recursively.
If the total size fits, separate the supports and use inclusion
and exclusion. Exchanging a shared point and an unused one
shows that splitting cannot decrease coverage.
Otherwise split on a point of at least average
degree, trying every possible sublist containing it.
When absent discard these supports, when present reduce their
sizes by one. Add the two counts and maximize.
Make singletons distinct by moving repeats to new singleton
locations, then remove the sets they hit. Among the sets left
over, allow all remaining supports on the smaller universe.
After sixteen
supports use addition. Apply this to single levels and to
additions given the later slot present, dropping $Q_l$.
For a later size $r$ try all additions up to the earlier size
and $m-r$. A larger addition cannot score and can be
replaced by zero. Maximize separately for each later slot.

For each repeated size $r$ ask whether two supports of that size
in one column differ by one point each. If no, exclude additions
of one between such slots. If yes, at every single level with
both eligible and at most $p+2$ eligible slots, also bound coverage
by separating the slots with this pair kept together. Its miss
factor is $1-2x^r+x^{r+1}$. Take the minimum of these
bounds, using only one such pair at a time. All choices
of the yes and no answers pass, proving
Lemma~\ref{lem:random-site}.
\section{Choosing the permutations}\label{sec:large-static}
\subsection{Two paths per label}\label{sec:caps}
\begin{lemma}\label{lem:exact-names}
Suppose the pairs at $F$ account for all $2(t+b)$ throughs.
For constant partitions with a common wire in each direction,
two singletons of the same role using the same state have the same label.
\end{lemma}
\begin{proof}
First reduce to three labels each way. At each deletion group a label
with a retained mate as in Corollary~\ref{ct:pairchart}.
At degrees $d,e$, deleting on the first side leaves $2(d-1)$
transported channels. A three-cycle on the other side fixes them
and moves at least six channels by Lemma~\ref{lem:tiny-groups}.
Only six questions vary, so each lies on a different reference
path outside those $2(d-1)$. As any two labels occur in a triple,
this accounts for $2e$ further paths. One path at the grouped
label uses three traversals. Thus all $2d+2e$ old throughs are
used, all other paths are short, and we have equality again.
The opposite pair is transported unchanged, including its ordered
tables when present. Indeed each of its paths uses one through
and the other paths use none of them, so a return in an ordered
table simply takes the fixed exit part of the indicated path.
We may keep two labels in each direction unmerged throughout.

Write $A_i,B_i$, $0\le i\le2$, for the rightward and leftward
labels. Start at $A_0$. Return $A_0,A_1$ on $B_0,B_1$ at the
right end and $B_0,B_1$ on $A_1,A_2$ at the left. Accept on
$A_2$ or $B_2$. We use the same finite recursion
(Section~\ref{ct:trace}) twice. The check is in \texttt{test\_cut.py}.
\begin{enumerate}
\item
Put any ordered table on $A$ and any permutation on $B$.
Demand the opposite answer on these $60\cdot6$ assignments.
At the start and after each of the twelve replies, allow either
terminal answer or any of the six questions on that side.
There are no other throughs. Exactly two tables survive.
Both start at $D(A_0)$ and have the following rows, where $+,-$
mean acceptance and rejection. The only choice is the starred
entry, which can instead restart and hence still rejects.
\[
\begin{array}{c|cccc}
i&D(A_i)&I(B_i)&D(B_i)&I(A_i)\\ \hline
0&D(B_0)&I(A_0)&D(A_1)&+\\
1&D(B_1)&I(A_1)&D(A_2)&I(B_0)\\
2&-&D(B_2)&-^*&I(B_1)
\end{array}
\]

\item Suppose a singleton state is shared at $u\ne v$.
Join the issuing arm at $u$ to the receiving arm at $v$, calling
this source direction forward. If just one of $u,v$ is common take
it as $u$. Then $u$ cannot reach $v$. Indeed $u$ passes unchanged
if common, and otherwise every arrival belongs to the issuing
mask, which omits $v$.

Retain the marks, a common forward passage different from $v$
(possibly $u$), and a common opposite passage. Insert ordered
tables sending forward input 0 to $u$, and 1 and 2 to the common
passage. If all three go to $u$, put 0 last for a direct mark
or first for an inverse one. At the receiving end send just $v$
to 1 and everything else to 0. Send every opposite input through
the common opposite passage and all opposite outputs to 0.
Thus in this interval $W$ every input passes to output 0 in
its direction, except that forward input 0 may instead turn to
opposite output 0 or loop. The shared state forces
$D(0)\to D(1)$ or $I(1)\to I(0)$ on the forward pair.

Insert independent ordered tables on both triples between $W$
and each end. Folding them into the ends leaves 558 different
left tests and 114 right tests, including both source and target
responses and the launch. For each pair of tests follow the
source. For the target expose the two ends together. Its first
question asks for the launch. Each reply entering $W$ has one
unknown instruction, either a terminal answer or a question
asking the corresponding end about one of the twelve exits.
An end may also terminate immediately. Fix only the forced
instruction above. Requiring opposite answers leaves no table
for either direction, either mark, or any of the three possible
behaviors at input 0.
\end{enumerate}
\end{proof}
\subsection{The assignment problem}\label{sec:small-prices}

We use the sites, masks, names and slots of Section~\ref{sec:finish}.
Only the three tests there are needed. Recall that the partition
selects one site per label. The direction of that site is determined
by the part containing its label.

\begin{lemma}[Assignment]\label{lem:small-assignment}
Let $N\ge11$. Suppose the three tests hold, there are at most
$4N-1$ names, and fixing the receiving arm leaves at most one
inverse and two direct names for a positive double at a site.
A single partition permits permutations on strips of any length
with $C\le2Z$ at every internal cut.
\end{lemma}

\head{Reserving names}
Set $M=\ceil{N/2}$. A name that occurs at several sites or in
several roles is exceptional. Each such name occurs on at most
$b_N$ partitions, where $b_N=2$ for even $N$ and $b_N=M+1$
otherwise. Indeed, across roles each smaller mask lies in every
larger one by (i). Across labels in one role take the smaller
parts of the partitions. By (ii) parts from different labels are
disjoint, so at most two labels occur. In either comparison two
different parts on one side allow at most one on the other,
and one part allows at most $M$ choices, just one at equality
of sizes.

Ignore the $e$ exceptional names. Of the remaining names let $c$
be the number at a site. Count the sites with $c\le1$ as free,
those with $c=0$ as vacant. Their respective totals $F,V$ satisfy
\begin{equation}\label{eq:static-budget}
        e+\sum (c-2)_+\le F+V-1 .
\end{equation}
We can assume $F+V\le2N$. Otherwise write $F+V=2N+a$.
Under a uniform partition the mean selected count, with vacancies
counted twice, is at least $N-1+a/2$ since the smaller side can
supply at most $2N$ terms. Restoring the exceptional names reduces
this mean by at most $eb_N/\binom NM$, as each affects only one
site per partition by (i) and (ii). This is below $1/2$ if $a=1$ (use $e\le2N$)
and below one otherwise (use $e<4N$), by substitution at $11,12$
and increasing $N$ by twos. Thus some partition retains a count
of at least $N$. The vacancies there cover all possible doubles.

\subsection{Two matching problems}

Discard partitions using an exceptional name. On a remaining
partition, assign one direction, called passive, first. In the
permutation matrix at each column forbid every recorded row at
each site. Assign the other, active direction from its receiving
end backwards, choosing the unit there first. The receiving arm
is now known at each step, so only rows of one or two slots with
a common inverse name need be forbidden. Normalize at the other
end as in Section~\ref{sec:arms}. In both directions forbid the
diagonal at nonfree sites. A free site needs no prohibition.

On a side of size $m$ let $s$ be the largest union size of the
relevant slots at a site, over all arms. For $v$ selected free
sites, the price is zero if $s=0$ or $s<v$. Otherwise it is
$h(s)=1/(m-s)$, with the following adjustments when $v=1$.
At $s=1$ use $1/(2(m-2))$. For $m=5$ use $3/20,7/20$
at $s=1,2$ respectively.

A matching deficiency $D>0$ costs at least $1+\rho(D-1)$,
where $\rho=1/(M-3)$. Indeed by Hall's theorem~\cite{Hall1935}
some $r$ rows are forbidden in common at $m-r+D$ sites.
Thus $r\ge v+D$. At most $r$ of these sites can use the diagonal,
so all pay at least the price of $r-1$ rows and the rest pay
for $r$. For $r\ge4$ the first bound alone suffices.
For $r=3$ use
$3/(m-2)+(m-6+D)/(m-3)\ge1+(D-1)/(m-3)$.
For $r=2$ the adjustments ensure a total of one if $D=1$.
If $D=2$, there are no adjustments and the total is at least
$1+2/(m-1)$. For $r=1$, at least $m-1$ sites pay $1/(m-1)$.

Thus with $z$ selected vacancies and total price $W$ we need
only $W<1+\rho z$. Then the two deficiencies sum to at most
$z$. Completing maximum matchings arbitrarily allows at most
$z$ violations, each costing at most two, and $Z\ge z$.

\head{The mean to be bounded}
To keep expensive sites off the passive side, force $k$ of
its nonfree labels into the active part and complete the partition
uniformly. Allow $k=0$. For active and passive sizes $m,p$ put
$D'=N-k$, $\alpha=(m-k)/D'$, $\beta=p/D'$.
With vacancy totals $V_A,V_B$ it suffices that
\begin{equation}\label{eq:static-mean}
 \ex W-\rho(\alpha V_A+\beta V_B)+
 \frac{e(1+\rho\min(N,V))b_N}{\binom{D'}p}<1 .
\end{equation}
Indeed the vacancy term bounds $-\rho\ex z$ from above.
Compute $W,z$ ignoring exceptional names. The last term lets
us raise $W-\rho z$ to at least one on each discarded partition.

\subsection{Estimating one site}

Use $m$ now for the site's own side size and $f$ for its total
free count. Given selection, delete the site's label. The mask
has $q=m-1$ points, $R$ fixed and $j=q-R$ uniform among $L$
others. For unforced active, forced active and passive sites
$(R,L)$ is respectively $(k,D'-1),(k-1,D'),(0,D'-1)$.

\head{One slot}
Call a slot ordinary if the masks using it meet pairwise.
By (iii) every such mask contains all its recorded rows.
Allow the whole row set whenever present, with rank its size.

Otherwise take two disjoint masks. Each mask using the slot
meets exactly one of them, since $N-1-2q\le2<q$ and meeting both
would leave no possible row. Masks meeting the same one meet
each other. The two families have disjoint unions. Indeed if
masks in opposite families met, a row of the first mask
would have to lie both in the original mask on its side
and in the second mask.

Within each family use the ordinary rule. Write $\delta=N-1-2q$,
which is $0,1$ or $2$. A family with union of size $q+u$ and
rank $r$ has at most $\binom{q+u-r}u$ masks. Thus for any
nonnegative cost $a(r)$, a split slot costs in total at most
\[
 B(a)=\max_{u+v=\delta}\{B_u(a)+B_v(a)\},
 \qquad B_u(a)=\max_{1\le r\le q}\binom{q+u-r}u a(r).
\]
Enlarging the unions here only increases the bound. If $\delta=0$,
each family consists of one mask and we can allow all its rows.
The family with smaller union always uses at most $\sigma$ masks,
where $\sigma=q$ if $\delta=2$ and $1$ otherwise.
For $R>0$ all masks meet, so take $B(a)=\sigma=0$.

\head{Counting masks}
For $r$ required rows put $t=(r-R)_+$, $w=\min(f,L-t)$.
Bounds on masks containing the rows, and on those also selecting
at most $r$ free sites, are
\[
 p_r=\binom{L-t}{j-t},\qquad
 z_r=\sum_{i=0}^{r-f+w}\binom wi\binom{L-t-w}{j-t-i}.
\]
Keep just $t$ required random points and put as many free labels
as possible outside the fixed and required points. This minimizes
the free count under the natural exchange coupling.

For $c=2$ there is at most one slot. Sum its price over masks
using the largest of $B(h)$ and $h(r)z_r$ over ordinary
ranks $r$. At rank one separate zero and one free site in this
sum, with the corresponding prices. In these and subsequent
upper bounds take $h(0)=0$ and $h(2)=7/20$ if $m=5$.
Divide any sum by $\binom Lj$ and multiply by the selection
probability to get a bound $P_c$ on the site's mean price.

\head{Several slots}
There are at most $b=\floor{c^2/4}$ slots. Any collection of slots
is allowed on the passive side. On the active side use
one or two with the same inverse name. To count the masks on these two sides put, respectively,
\[
 K=\binom b{\floor{b/2}}\quad\text{or}\quad
 K=\max_{1\le d<c}(c-d)\max\{d,\binom d2\}.
\]
Order the $b$ slots uniformly at random, or, on the active side,
order the $d$ direct names separately for each inverse name.
A prescribed $i$-subset of a $d$-set starts a random order with
probability $1/\binom di$~\cite{Sperner1928,Lubell1966}.

At most $Kp_r$ masks reach rank $r<q$. Indeed, on each
choose a witnessing collection. Count masks whose collection
starts a random order. All use the first slot. In each of its
families the shortest counted segment requires $r$ rows present
on all counted masks there. For a single family this gives at
most $p_r$ masks. For two families delete these $r$ rows on
each side. The remaining $(q-r)$-sets are nonempty and the
two families have disjoint unions, again giving at most $p_r$
possibilities. Taking expectations gives the bound, summing over
inverse names if active.

At $r=q$ allow $2K$ if a split is possible, since both families
can leave an empty set. Alternatively discard the smaller family
of each split slot, giving $K+b\sigma$. Fixing one row per
retained slot gives $\binom Lj-\binom{L-b}j+b\sigma$ at $r=1$
when $R=0$. Also $P_3\le3P_2$, as each of two slots and
their union satisfy the one-slot estimate.

Sum by price levels, multiplying $h(r)-h(r-1)$ by the mask
bound capped at $\binom Lj$. For $r<u\le m$ we can instead
count masks with fewer than $u$ free sites and then only
those reaching rank $u$, since the others pay zero. At $R>0$
we can try every number of fixed free labels and count in
$p_u$ only masks with at least $u$ free labels. Here place as
many of the required random rows as possible among free labels
to maximize this upper tail.

\subsection{The finite calculation}

\head{An estimate for pairs}
At $N<16,k=0$ also use the following estimate for active
sites with $3\le c\le6$ and for any site with $c=3$.
With $d$ direct names consider $d(c-d)$ slots, padding if
necessary. Call ordinary slots of rank one light. Suppose
$t$ are light and $s$ others remain. At most
\[
 \binom Lq-\binom{L-t}q+s\max\{\binom{L-t-2}{q-2},B(1)\}
\]
masks are occupied. Indeed extend the light rows to $t$ points
if possible. Masks missing these need two specified rows or a
split slot.

Pay $a=h(1)$ on each occupied mask. Each nonlight slot
present at rank $i$ gets $\max(w,h(i)-a)$ more, where
$w=h(2)-a$. Its total is at most $wp_2$ by substitution in
$p_i$ or $B$. Thus only pairs can cost more.
For each pair with $j$ nonlight slots add
\[
              \max_{2\le i\le q} p_i(h(i)-a-jw)_+ .
\]
Indeed the union is fixed in each meeting family. Double the
charge if $j=2$ and $\delta>0$ to allow two families. At
$\delta=0$ split slots have full rank and need no partner.
Take the largest $(c-d)\binom d2$ pair charges and maximize
over $d,t$. For $c=3$ taking $d=2$ covers the passive case too.

\head{Checking the budgets}
The accompanying \texttt{static\_check.py} verifies
\eqref{eq:static-mean} for $11\le N\le127$ by integer arithmetic.
All site estimates round up and deductions down in units of $10^{-7}$.

For clarity, let $\gamma$ be at least the coefficient of $e$
in~\eqref{eq:static-mean}. By~\eqref{eq:static-budget} it
suffices to bound
\[
 \gamma(F+V-1)-\rho(\alpha V_A+\beta V_B)
       +\sum_{c\ge2}\bigl(P_c-\gamma(c-2)\bigr)<1 ,
\]
summing over nonfree sites. With free counts $f,g$ in the two
directions, try each count of sites above a threshold
$c\ge T$, where $T=4$ at $11$, $6$ at $12$--$31$.
Try both orders, forcing all or none of the passive sites above
threshold. Maximize each
summand separately within its class, counting at most $k$
positive increases from forced active prices and taking $P_c=0$
on excluded passive sites. Fill vacancies in order of decreasing
coefficient subject to $V_A\le f,V_B\le g,V\le2N-F$ and
the budget. Where needed, enumerate $V$ and the sorted excesses
$c-2$ above threshold. The search for $\gamma$ only needs to
find one value giving the strict inequality in each case.

For $N\ge32$ call sites with $c\ge10$ heavy and exclude
the $k$ heavy passive sites. Choose the order so that
$f\ge4k+1$. Indeed there are fewer than $F/4$ heavy sites
in total by~\eqref{eq:static-budget} and $V\le F$.
Thus $k<N/4$. For $32\le N<128$ use the same calculation,
evaluating all site prices at $f=4k+1,g=0$ by monotonicity.
Allow $k$ positive increases for forced sites and deduct
$8k\gamma$ for excluded sites. Bound the vacancy term
including $\gamma V$ by
$(\gamma-\rho\alpha)_+f+(\gamma-\rho\beta)_+g$.
The resulting linear bound needs only endpoints
$f=4k+1,N$ and $g=0,N-k$.

\subsection{The uniform bound}

For $N\ge128$ put $\theta=k/N$. In units of $1/D'$ we
claim the following bounds on $D'P_c$, ignoring discarded masks:
\[
 .46(c-2)+
 \begin{cases}
 .46 &\text{unforced active},\\
 2.5 &\text{forced active},\\
 .53+.68\theta &\text{passive}.
 \end{cases}
\]
Since $D'\rho\min(\alpha,\beta)\ge.46$, the budget makes
the total after vacancy deductions at most
\[
 .46(N-f)+2.5k+(.53+.68\theta)(N-g-k)+.46(F-1-8k)
   \le .99N-1.03k .
\]
Even $4N^2$ slots with $N$ discarded masks each and $4N^2$
exceptional incidences contribute less than $.01N$, since
$N(4N^3+16N^2)2^{-(N-1)/4}<.01N$ by ratios and
$\binom{D'}p\ge2^{\min(p,m-k)}$.

Use the site's own size $m$ and put $d=m-R$.
Then $d\ge32$, $d/L\le.51$ if active, and $d\ge64$,
$d/L\le.68$ if passive. Call the ratio bound $t$.
A fixed collection requiring $i$ random rows contributes
at most $d/(d-i)$ when present, with one extra multiplier
$D'/d<3$ for forced sites. Before that multiplier its mean
is at most
\[
 \frac d{d-i}\frac{\binom{d-1}i}{\binom Li}
      =\frac{\binom di}{\binom Li}\le t^i .
\]
Allow a base payment $d/(d-u)$ on occupied masks, $0\le u<d$.
Only $i>u$ needs more, costing in expectation at most
$(i-u)t^i/(d-u)$. Thus for $K'$ possible collections the mean is at most
\[
           \frac{d+K' Tt^u}{d-u},
  \qquad T=\max_{j\ge1}jt^j \le
      \begin{cases}.53&\text{active},\\ .95&\text{passive}.\end{cases}
\]
Active collections number at most
$\max_a(c-a)\binom{a+1}2$, passive at most $2^{\floor{c^2/4}}-1$.
For active $c=3,4$--$5,6$--$18$ take $u=1,2,9$.
At the upper endpoints this gives $1.06,1.13,1.42$.
For $c\ge19$ take $u=\floor{2d/3}$ and
$K'\le(c/2)^3\le(4d+2)^3$.
Since $(4d+2)^3(.51)^{2d/3-1}<2.5$ by ratios, the bound is $3.13$.
For passive $c=3,4$--$6,7$--$9$ use $u=1,16,37$, giving
$1.05,1.36,2.40$. These estimates, also checked in \texttt{tail\_check.py},
prove the claims for $c\ge4$.

At an active site with $k>0$, the chance of selecting at most
$k$ free labels is below $.39$. Even given one required random
point, the chance of selecting at most $k+1$ is below $.89$.
Indeed the selected count among $4k+1$ free labels has
variance at most $(4k+1)/4$ and mean at least
$(4k+1)(m-k-2)/(N-k-2)$, including any forced labels.
Apply the one-sided Chebyshev inequality with the ratio bounded
below by $.484,.45,.37,.315$ for $k=1$, $2$--$8$, $9$--$22$,
$k\ge23$ respectively. The standardized gap increases in
each range.

For $c=3$ the base payment is saved on unoccupied masks.
If both slots need random rows their probability of absence
together is at least $\binom{L-2}j/\binom Lj$, above $.24$
if active and $.099$ otherwise. If one slot is wholly forced,
rank at most $R$ costs at most $.39$ on average and a larger
union requires the other slot's random rows, adding at most $.51$.

For $c=2$, $i\ge2$ costs at most $t^2$.
Passive rank one costs $m/(D'-1)\le .53+.68\theta$.
If active with $k>0$, use $.39$ at $i=0$ and
$.51\cdot.89$ at $i=1$.
Otherwise $k=0$ and there is at least one free active site.
Given a required row, that free site is selected with probability
at least $(m-2)/(N-2)>.48$. Rank one thus costs at most
$\tfrac12(.52m/(m-1)+.48m/(2m-4))<.46$.
This completes the proof of Lemma~\ref{lem:small-assignment}.
\section{Counting visits after omitting a label}\label{app:transfer}
\subsection{A full split leaves a free state}
\begin{lemma}\label{lem:no-saturation}
If $a+b=N$, $a,b\ge5$ and $w<4N$, then $M(a,b)<w$.
\end{lemma}
\begin{proof}
Suppose $M=w$. Call a direction positive in which $d$
source letters have fewer than $4d$ channels. In every
unit the throughs visit each cell once, using all workers.
Thus entering from the wrong side turns back immediately.
At joins each channel enters its own fiber by the same
count on two guards.

\head{Turns}
Use two normalized strips $L_iR_i$ in positive order,
changing one member of the receiving set at the cut.
Keep everything before the emitting cell fixed and
normalize at the far end. At the emitting cell the positive
arrivals agree, hence also their complements, the negative
arrivals. In $L_1R_2L_2R_1$ common positive states at the
cut pass unchanged through $R_2L_2$ by normalization.
Other positive arrivals turn immediately into common
negatives. Negatives pass unchanged. On the source just
one positive letter turns.

Use all distinct conjugates of this table by units.
This gives a finite family turning any chosen positive $i$
to any negative $c$. Repeat in the other direction. Here
we write products in positive travel order and follow
entrances on the channels.
Let $S_z$ record the letters whose turns can turn channel
$z$. Equal-sized sets have equal multiplicities by conjugation.
Concatenate all turns of $i$, putting one to $c$ first.
This turns exactly the channels with $i\in S_z$ and fixes
the rest. Write $F_i(c)$ for this filter and $B_c(j)$
for its reflection.

Fix $c$. In travel order
\[
                   X_{ij}=B_c(j) F_i(c)
\]
for $i\ne j$ sends $i$ to $j$, fixing every other positive letter and
every negative except $c$. In the target too, any negative
exit from a positive entrance is a negative through fixed
by all these moves. Indeed it has passed the
filter dropping $c$, whose retained negative channels
do not depend on $j$.

\head{Four letters}
Keep two or four positive letters $D$. Products of moves
can permute $D$ arbitrarily using a vacancy. Enclose each
such sequence between positive filters retaining $D$, with a
fixed negative filter dropping $c$ outermost at the output.
Take products of these complete words. From $S_z\subseteq D$,
a path that fails to pass either loops or exits on a retained
negative channel, crossing every earlier factor unchanged.
Thus the positive partial maps compose. Choose a product
with as few positive through outputs as possible and take
an idempotent power $R$. Sandwiching by $R$ permutes its image
by minimality, with all other responses fixed or determined
by these permutations. Thus the small-support tests apply
with at least three opposite routes. In the grouping test
of Lemma~\ref{ct:projection} use $R$ as the inner block
and a minimum guard on three labels as the outer block.
Only the listed permutations and the fixed responses
elsewhere enter that argument.

Write $P_i=\{z:S_z=\{i\}\}$, of common size $p$.
Empty sets give fixed points. On two letters at most
$2p+1$ positions move since $2\binom d2\ge4d$.
Thus $p\ge2$ by Lemma~\ref{ct:support}, excluding sets
of sizes two through $d-2$ since $2d+\binom d2\ge4d$.
Rotate three of four letters through the vacancy. The
fourth's $P_i$ stays fixed, and at most one further
nonempty set besides singletons fits in the four.
At least nine points must move by Lemma~\ref{ct:short}
since all motion has one sign. Hence $p=3$, only empty,
singleton and full sets occur, and every active $P_i$
survives in $R$. Indeed, all nine positions on the
three rotated labels must occur in the image, and we may
choose any three labels of the four.

Thus $X_{ij}$ takes $P_i$ bijectively to $P_j$. Indeed
$X_{ij}X_{ji}$ cannot lose rank on any four-set containing
$i$ but omitting $j$. No other $P_k$ can receive the
image since we may include $k$ and its positions stay
fixed. Positions with empty $S_z$ are already occupied and
a turn away from the positive side also loses rank. The last filter of $X_{ij}$ excludes $P_i$ and
full sets.

\head{A repeated position}
Number the triples from a spare $s$ using $X_{si}$.
To merge $i$ into $j$ preserving numbers, first invert
$X_{si}$ on the triple by alternating $X_{is},X_{si}$
until the round trip is identity, omitting the last move.
Then apply $X_{sj}$.

Inside a single pair of exterior filters use bare moves
to merge $2\to3,1\to2,0\to1$ in this order. Launch at $0$, accept on a turn to $c$,
and return outputs $1,2,3$ to themselves. A fourth
return allows a reflected launch. The source loops even
with merges prepended. Insert words just inside the input
filter, where positives belong to the four triples or have
empty $S_z$, and negatives are retained. The accepting target run must
enter the map on each $P_i$, since otherwise prepending
$F_i(c)$ changes only the source answer. Two of the
four first entries have the same number. Prepend the
merge from the later to the earlier. This repeats a
configuration in an accepting run, impossible.
\end{proof}

\begin{corollary}\label{lem:four-seven-free}
If at $(7,4)$ the direction of the seven has fewer than
$28$ channels, and at $(4,3)$ it has a pair, then $M(7,4)<w$.
\end{corollary}
\begin{proof}
Three opposite routes suffice up to the numbered merges.
Number five letters from a sixth. The fifth as vacancy
now gives all permutations of four, acting on three
direct copies only. The pair at $(4,3)$ cannot read both
signs through these words by Lemma~\ref{lem:three-minimum}.
\end{proof}

\subsection{Passing a test to a larger guard}\label{sec:short-transfer}

Recall the construction in Section~\ref{sec:mark-test}. The guard $F$
retains a subset of the labels of $G$ in each direction, and $FG=GF=F$.
A short path of $F$ in $FGF$ crosses the middle guard just once.

\head{A short pair}
Suppose that $F$ has a direct and an inverse list on which
we have the contact tests. These can be its ordinary two copies,
or the two active lists of Lemma~\ref{lem:triple-chart}.
Here we use at least four retained labels in the tested direction.
Take a retained label $i$. Suppose the direct and inverse paths
at $i$ in $FGF$ are both short. If $G$ has a section, the two
throughs they use in $G$ are a direct and an inverse through
at $i$. To see this, vary the even permutation of the retained
labels at $G$. A path avoiding these questions would have a
fixed exit. A path using a single question at a different label
could keep that question fixed while changing its required
exit. The sign of the question is forced by the direction of
the short path.

This works also at an ordinary assignment that moves the
spare. Write $u$ for the permutation at $G$ and $\bar u$
for the induced permutation after grouping. Pair the direct
start at $i$ with the inverse start at $\bar u(i)$. Vary
the real inputs by even permutations before applying $u$,
leaving the spare arrow fixed. A single direct question
must read $i$ and a single inverse reply must be $i$,
by the same argument. The readings at $G$ are therefore
$i\to u(i)$ and $u(i)\to i$, even if $u(i)$ is the omitted
output. Normalize the outer comparison at the output end.
We may vary the other factor independently whenever the
retained sets still give a unit at $F$.

\head{Using the two paths}
We say that the direction can be \emph{tested at $G$} if we can
use such a pair for the contact comparisons at any label of $G$.
Here is why a single short pair suffices. Number the two
throughs by their copies in the section at $G$. Take these
same two copies at each label of $G$. In a strip whose full
guarded table is $G$, a direct start in one of these copies
has a prescribed through exit, as does the corresponding
inverse start. A singleton crossing gives a first state on
one arm and a last entrance on the other arm.

A contact comparison prescribes one label on each arm. To
test an emitting arm at its exterior label $j$, put the
smaller guard followed by a unit of $G$ on the outside of
the arm. In the tested direction choose the unit to send
$i$ to $j$ on its direct copy, so that it also sends $j$
to $i$ on the inverse copy in reverse travel. On a receiving
arm use the reverse placement and the inverse transport.
For a nonidentity reference unit $u$, the copies themselves
may be permuted. Record the copy of the direct question and
that of the inverse reply, both at the source input end.
In function order write $u=(u v^{-1})v$, choosing $v$ from
the section to carry $i$ to $j$. The factor $v$ preserves
both copy numbers. Use it at the emitting end, and use
$u v^{-1}$ at the receiving end. This restores any permutation
of the copies in $u$.

On the source, complete the prescribed image
to carry all other required positions to distinct retained
labels. If a test needs the spare output grouped with its
mate, use the omitted position of that comparison. Use the
other section to position the opposite routes. It suffices
that this relabeling fix the two marked channels, as it does
for disjoint supports.

On the target, the part before the single through and the
part after it use only fixed returns at the larger guard.
At a join of units the fixed returns take each outgoing
through to the matching input fiber, by
Lemma~\ref{lem:channels}. Thus the smaller direct reply
reaches the very same first state of the emitting arm, and
the recorded inverse entrance leads to the required smaller
inverse question. There is no intervening smaller question.
The two statements on the receiving arm follow by reversing
the roles. They continue to hold when the smaller test is
varied since the first and last pieces just used stay fixed.
This proves the needed contacts without requiring any other
label to have short paths.

If all tested letters are retained, a transitive lift suffices,
with disjoint support from the lift used for opposite wires.
Fixing either short channel must fix its letter, since otherwise
the same path would end at a wrong label. For each new letter
choose one lift sending the marked letter there. Use its
translates of both channels, distinct for distinct letters,
and undo the lift at the other arm. The smaller pair can
position the remaining letters. This applies even to the
regular action of the Klein group on four letters.

There is a useful consequence for a chain of guards. If a test
at $F$ already comes from a still smaller guard, the same
test can be passed on through $G$ whenever its two chosen
copies at some $F$ label have short paths through $G$.
Indeed move the tested label to that label by the section
at $F$, insert $FGF$ in place of $F$, and undo the move.
The join calculation uses only the two short paths.
Consequently if such a test cannot be passed on, the two
selected copies require at least four visits to $G$ at
\emph{each} of the $m'$ labels retained at $F$. This costs
at least $2m'$ more visits than the baseline of one per
through of $F$. Surpluses on disjoint selected copies add.
\subsection{A bound on the cost of one test}\label{app:nearest}\label{sec:teen-price}

\begin{lemma}\label{sec:mark-estimate}\label{lem:mark-estimate}
At a nearest split $(d,e)$ on $N=d+e\ge11$ workers, mark a
direct and an inverse path for each of the $d$ labels. The mean
cost in this direction is strictly less than $d$, provided the
following conditions hold for singletons. Put $b=3$.
\begin{enumerate}
\item If $|J\cap J'|\ge3$ and $|H^c\cap H'^c|\ge b$, two
occurrences of a name in the same sign have the same label
unless both labels lie outside $J\cap J'$.
\item If $J=J'$ and $|H^c\cap H'^c|\ge b$, doubles at $y$
with the same two names satisfy $\pi^{-1}(y)\in H'$.
\item A direct name and an inverse name differ.
\end{enumerate}
At $(d,e)=(6,5)$ the bound improves to five if the same
conditions hold for $b=1$.
\end{lemma}

\begin{proof}
Fix $H,J$ and $y\in J$. Given the receiving arm, the inverse
first state and the first two direct entrance states are known,
while $\pi^{-1}(y)$ is uniform on $H$. List the possible preimages
of $y$ on doubles for each of these two direct positions, deleting
from the second list any already on the first. Write $r\ge s$ for
the two lengths in decreasing order. The conditional mean cost at
$y$ is at most $(2r+s)/d$. Each nonempty list uses one ordered pair
of names, called a slot. The two slots differ.

\head{Preimages per slot}
After fixing the lists, choose a uniform $h$-subset $V$ of $H$,
where $h=d-e+b$.
Conditional on $V$, all $L=\binom{N-h}{d-h}$ possible $H$ are
equally likely and any two have at least $b$ common opposite labels.
Fix $V,J,y$. If $c_y$ distinct signed names occur in the lists
over these $H$ and all arms, at most $c_y^2/4$ slots occur.
Give a nonempty list with $i$ entries outside $V$ weight
\[
              v_i=L\big/\binom{N-h-i}{d-h-i},
\]
and an empty list weight zero. Write $Z$ for the sum of the two
weights. By (ii) every $H$ using a slot contains the union of all
lists using that slot. If this union has $k$ entries outside $V$,
the slot occurs with probability at most $1/v_k$ and contributes
at most $v_k$ when used. Thus
$\ex(\sqrt Z\mid V,J,y)\le \sqrt{\ex(Z\mid V,J,y)}\le c_y/2$.

We bound $2r+s$ by $2p$ times the mean of $\sqrt Z$ in the other
order, fixing the lists before drawing $V$. For $N\le13$ use
the following values, with the special hypotheses in the last row.
\[
\begin{array}{cc|rrr}
 N&d&h&1000p&u\\\hline
 11&5&2&930&8\\
 11&6&4&1389&11\\
 12&6&3&1093&11\\
 13&6&2&945&11\\
 13&7&4&1247&11\\\hline
 11&6&2&1187&11
\end{array}
\]
For $1\le r\le d$, $0\le s\le\min(r,d-r)$, sum
$\sqrt{v_i+v_j}$ with multiplicities
$\binom ri\binom sj\binom{d-r-s}{d-h-i-j}$ and divide by
$\binom dh$, omitting $v_j$ for $s=0$. The check in
\texttt{mark\_price.py} rounds each root down to six decimal places.

For $N\ge14$ write $t=d-h=e-3\ge4$ and $x=1+2/t$.
Then $v_i\ge(7/8)i^2x^2$. Indeed, the first three factors
of $v_i$ are at least $2+3/t,2+4/t,2+5/t$, respectively.
The first is at least $7x/4$ and the second at least $2x$.
The product of all three is at least $8x^2$, and subsequent
factors are at least two. Now $2^i/i^2\ge8/9$ for $i\ge3$.
For the two lists we therefore have
$\sqrt Z\ge\sqrt{7/40}\,x(2i+j)$ by Cauchy--Schwarz.
Since $i,j$ have means $rt/d,st/d$, we may take
\[
                 p=\sqrt{10/7}\,d/(e-1).
\]
Take $u=2d-3$ for $d\ge7$.

\head{Labels per name}
Averaging in both orders bounds the mean cost by
$(p/d)\ex\sum_{y\in J}c_y$. By (iii) a name has only one
sign. For fixed $V$ it occurs at most once per $J$, by (i).
On any $u$-set we show it occurs on at most
$T=\binom{u-1}{d-1}$ choices of $J$. Averaging over $u$-sets
then bounds the probability of occurrence by $d/u$.

Call the label where this name occurs the mark of $J$.
If $k$ distinct marks are possible, at most
$k\binom{u-k}{d-1}\le T$ sets contain only their own mark
among them, by successive ratios. For $d\ge7$ this suffices.
Any two sets meet in at least three points, so (i) forbids
a mark in a set with a different mark.

For $(d,u)=(5,8),(6,11)$ fix a witness set for each mark.
Charge a marked set to each additional possible mark $z$ it
contains. It meets the witness for $z$ in at most two points,
so $z$ receives at most
\[
 E=\binom{u-d}{d-1}+(d-1)\binom{u-d}{d-2}
\]
charges, respectively $4,26$. If no set contains two marks,
the earlier count suffices. At $k=2$ suppose a set bearing
the first mark also contains the second. At most $E$ sets
do this. By comparison with that set, at most $E$ bear the
second mark. The total is at most $\binom{u-2}{d-1}+2E\le T$. For $k\ge3$ use
$k(\binom{u-k}{d-1}+E)\le T$, except for $d=6$, $k\ge10$.
Then each marked set has at least four additional marks,
so even $kE/4$ suffices.

Thus the mean cost is at most $(4N-1)p/u$, strictly below
the stated bounds by substitution for $N\le13$. For $N\ge14$
use $\sqrt{10/7}<6/5$ and $(4N-1)/(u(e-1))\le5/6$.
The latter ratio decreases with $e$ for fixed $d$, equals
$5/6$ at $(7,7)$ and for $d\ge8$ is largest at $e=d-1$,
where it decreases with $d$.
\end{proof}

\head{Why these conditions hold}
For (i) put the common mark on the emitting arm.
Use Lemma~\ref{ct:fresh} for a pair and the ordinary triple
tests if a third list stays fixed under edits. With a moving
third list use three common landings in
Lemma~\ref{ct:shadow}. If the receiving mark is new, retain
it as a fourth position and apply the fixed edit there.
For (ii) use Lemma~\ref{ct:preimage} or the local return in
Lemma~\ref{ct:shadow}. Besides the local return we have room
for the return through both arms and a reflected launch.
For a pair only the reflected launch needs a common opposite
wire. The local return uses a separate receiving wire.

For (iii) insert a column between the issuing arms.
The available rows $J,H'^c$ number $d,e$, each at least five
and one at least six. Use four forward and two opposite rows
in Lemma~\ref{ct:opposite}(i), or three of each with a moving
third list. To keep the specified forward row, take opposite
rows outside $J$ first, then common ones avoiding that row.
For the ordinary relay send the marked output to the inverse
mark. With a moving third list send it to a different input,
as in Lemma~\ref{ct:shadow}. The same placement works for the
ordinary triple tests. Appendix~\ref{app:six} explains the
numberings at small degrees.

\subsection{Unused questions}

\begin{lemma}\label{lem:three-minimum}
Consider a fixed deterministic network with three lists of $q\ge4$
questions, each answering by $p$ or $p^{-1}$ for the same
$p\in\Alt_q$. For every $p$, suppose $q$ starts require $p(i)$
and $q$ others require $p^{-1}(i)$, with separate exits. Further
starts can require fixed exits, all distinct. All paths must
finish at their required exits. Then both signs occur.
Minimize the number of questions asked, adding any fixed
nonnegative weights for visits to fixed positions. Each
weight is independent of the start and of $p$. At a
minimum at least $q-1$ questions go unused. At equality
the minority list is used in full.
\end{lemma}
\begin{proof}
Ignore starts reaching fixed exits without any question.
Contract the fixed operations. Mark each first question and
each reply leading to an exit, called a last. The paths are
disjoint. No later question can be first. Each kind of mark
occurs at least $2q$ times.

On a list with both marks, any first can give any last.
So the marks serve one fixed path or just one sign.
For a variable start, giving that last is equivalent to
requiring its exit, since for uniform $p$ both events have probability $1/q$.
By double transitivity this specifies the very same arrow of
$p$. Thus the list reads the required sign, with matching
indices, unless it has just one mark of each kind.

If two lists carry all firsts or all lasts and both have both
marks, each serves one sign in full. So there are only fixed
connections through the third list, either from known replies
to their own exits or from starts to their own questions.
There can be at most one such connection, since its first
could give any other's last. At a minimum it takes at most one
question. Make its first give its last. Both full lists
still use every reply, so no fixed visit is added.

The remaining case with a missing mark has a list
without firsts and another without lasts. The third serves
one sign in full, leaving exactly two questions per path of
the other sign. Calling that sign $p$ gives
$Vp^{\pm1}Rp^{\pm1}U=p$ for fixed permutations. At identity
$VRU=1$. Thus $V^{-1}pV=p^{\pm1}Rp^{\pm1}R^{-1}$.
Comparing inverses with substitution of $p^{-1}$ shows that
$p$ commutes with $RpR^{-1}$. For a three-cycle the supports
must coincide, since disjoint supports give a product moving
six points. Thus $R$ preserves every triple and is identity.
A double transposition now gives a contradiction.

Now every list has both marks. A list serving a fixed path
is handled as above. Otherwise one sign has a full list.
Call the remaining lists $B,C$ and their required sign $p$.
A reply that is not last cannot ask its own list. Indeed send a first
to that reply and the next question to a last. The start would require that last, although its
first question did not give it. Double transitivity allows the
two prescribed arrows.

Suppose $B$ has two or more firsts. It reads $p$. If a
nonlast reply $r$ asks $C(y)$, then $C$ has only one last,
for exit $r$, since every required exit needs a last.
Indeed if $C$ has two or more lasts, it also reads $p$, and taking
$p(x)=r,p(y)=s$ for a first $B(x)$ with $x\ne y$ and
a last $s\ne r$ on $C$ gives the wrong exit.
Thus all replies except $r$ on $B$ are last.
The chance that a first on $B$ gives $r$ is at least $2/q$,
whereas $C(y)$ gives its sole last with probability $1/q$.
So a path can return to $B$, where it repeats $r$ or ends
incorrectly. Hence every reply on $B$ is last.
Only a list with a single first can take a detour, adding
at most one question. The list with at least two firsts
reads the required sign, opposite to the full list's sign.
At equality it has $q-1$ firsts and receives the detour.
Thus in every equality case a full list of each sign is used.
\end{proof}

\subsection{Separating the two factors}\label{sec:split-supports}
\begin{lemma}\label{lem:split-supports}\label{lem:smallproduct}
At a full split $(d,e)$, $d,e\ge5$, we can take minimal
lifts of the two alternating groups on disjoint supports
except possibly for one orbit. Such an orbit is a Cartesian
product of transitive actions of the two factors and has
one physical sign. We call it a \emph{rectangle}.

There is no rectangle if $w<de+\min(d,e)$ or if each sign
has fewer than $de$ channels. In particular there is none
at a nearest split with $N\ge14$.
\end{lemma}
\begin{proof}
Take a minimal subgroup mapping onto the product. At a
moving point the stabilizer image $J$ is proper. If one
projection of $J$ is full, $J$ contains that factor. Otherwise
its intersection with the factor is trivial by simplicity,
so its index is at least the order of that factor times the
index of the other projection. This exceeds $w=4(d+e)-1$ if
the other projection is proper. If both are full, $J$ is the
graph of an isomorphism, so $d=e$ and the index again exceeds $w$.

When both projections are proper, the orbit has size at least
$de$. Since $2de>w$, there is at most one such orbit, its
kernel blocks are singletons and $J$ is the product of its
projections. This is the claimed rectangle. If $w<de+\min(d,e)$
it would be the only moving orbit, with projection indices
exactly $d,e$. Apply the one-orbit tests of
Section~\ref{app:aligned} to the rightward projection.
The other permutation is immaterial, since in the second test
every returning label relaunches the second input.

On an orbit assigned to the second factor the preimage of
the first preserves each kernel block. Its size $h$ in points
satisfies $h\le w/e<4+4d/5$. The pointwise stabilizer of the
block still projects fully. Otherwise the induced group on
the block would map onto $\Alt_d$ with transitive kernel.
For $h\le d$ this is impossible by $h!<h\,d!/2$.
For $h>d$ we have $h\le15$, excluded by
Lemma~\ref{lem:fewmoves}. Intersect these stabilizers using
perfectness and repeat for the other factor. The lifts
commute on the rectangle and have disjoint supports elsewhere.
Take a minimal lift inside each.
\end{proof}
\subsection{Counting paths at two nested guards}
\label{op:reserve}\label{app:reserve}

We sometimes find the two pairs at different guards. To use
both on one strip, we have to count paths of the outer guard
alongside paths of the inner one. The next lemma tells us when
the two counts are disjoint.

\begin{lemma}[Keeping the unused paths separate]\label{op:spare}
At an inner guard suppose all even permutations act on
$t$ ordinary copies, fixing everything else. Retain $r\ge3$
letters at an outer guard with $t$ copies and label
transport. Omit a single letter. If the inner copies form
a direct and an inverse pair, we may omit any number of
letters instead. Merge all omitted outputs with one
retained output, called the mate. Any comparison on the opposite
direction is held fixed while these permutations are varied.
It may include omissions of its own.
Whenever the inner permutation induces a bijection on the
retained letters, each path of the outer copies uses exactly
one real question of the inner copies. Every other outer path
avoids the inner copies altogether.
\end{lemma}
\begin{proof}
Call the omitted inputs spare. An arrow with a retained input
is real, as are all $t$ questions reading that arrow. The spare
arrows occupy all but one of the output group at the mate.
Keep them fixed and vary the $r$ real arrows with prescribed
parity. Every one of the $tr$ outer paths on these copies has a
prescribed label which can change, so must ask a real question.
This uses all $tr$ real questions on distinct paths.

On an outside path the first question to the inner copies,
if there is one, must be a spare direct. The first question
is fixed, while any inverse argument can be made real.
Let $z$ be its reply. Every member of the output group
can occur as $z$, and each can also occur on a real direct.
Its continuation cannot terminate, since the two kinds
of path have disjoint sets of exits. It cannot ask a real
direct, a singleton inverse or the inverse at $z$, since
this would give a second real question when $z$ is real.
For any other inverse in the group, make that question
real while keeping the first spare arrow to $z$. This
would put a real question on the outside path. Three real
arrows suffice to adjust parity in these choices.
With a single omission, every spare direct reply on
this path must thus call another spare direct. Indeed
at each such reply every inverse argument except its
own label is already real. Hence the path could never finish.

With $s$ omissions and just one direct copy, the $s+1$
possible replies to the first spare direct would each
have to call a spare direct. These calls are distinct.
Any two of the replies can occur together on different
paths, one at the first spare and the other on a real
arrow. There are only $s$ spare direct questions.
\end{proof}
\section{Can two factors share an orbit?}\label{app:rectangles}

\subsection{The two actions at small full splits}\label{sec:smallproduct}
Take a minimum guard $G$ of degrees $d,e$ in either order,
where
\[
    (d,e)\in\{(5,6),(6,6),(6,7)\},\qquad N=d+e .
\]
These are the nearest splits on eleven through thirteen workers.
By Lemma~\ref{lem:no-saturation} the number $M$ of channels
is at most $4N-2$.

\head{Small actions}
By the index argument in Lemma~\ref{lem:section}, an action
of index below ten on five, six or seven letters must be
natural or one of the exceptional sixes. The latter are
doubly transitive. At degree five a five-cycle permutes
the five other Sylow subgroups transitively. At six this
follows from the order of the permutation group. In either
case a point stabilizer is transitive on the natural labels.

By Lemma~\ref{lem:split-supports} the two minimal lifts
commute and have disjoint supports outside any common
rectangle. Both coordinate indices on such a rectangle
are below ten, since $10\min(d,e)>M$. Thus the list above
covers every possibility.

Each direction retains all its names at the comparison with two
opposite names. By Corollary~\ref{cor:anchors} and
Lemma~\ref{lem:firstlast}, with $s$ names it needs $2s$ distinct
first questions and as many distinct last replies. Below $3s$
points of support Lemma~\ref{lem:cheap} therefore gives two
copies. Their signs differ by Lemma~\ref{ct:short}, applied at the full guard on four
of the names. Thus they give a pair.

\subsection{Changing a wire while preserving a channel}
\label{sec:rect}

Suppose the lifts of Lemma~\ref{lem:smallproduct} share a
rectangle $T$. Call its physical direction positive, even if
it points left. Name the negative and positive source directions
$A,B$, of degrees $a,b$, respectively. Write $\alpha,\beta$
for their source permutations. At a natural coordinate of $T$
we call the corresponding label its \emph{name}. An exceptional
coordinate has no name. In natural coordinates the physical
reading on $T$ is $(\alpha^{-1},\beta)$.

\head{Positions outside the rectangle}
Write $M_+$ for the number of positive channels. There are
at least five and at most $4N-1-ab\le13$ channels outside $T$.
Indeed, if fewer than five, both minimal lifts fix them
pointwise. Vary the two lifts independently. Their product
is transitive on $T$. Launch on rightward letter 1, accepting
unless its output belongs to a given two-set. In that case
return along one leftward letter, sending all leftward
outputs back to rightward input 2. The source rejects just
when both rightward inputs hit the two-set.

Every reply on $T$ is possible at the target's first varying
question. Each still permits source acceptance, since it
prescribes at most one rightward arrow on a natural coordinate
and leaves any one image free on an exceptional one.
Thus no reply can lead by fixed operations to target
acceptance, contrary to the last question of an accepting
run. This proves the lower estimate. In particular $w-M\le8$.

A \emph{turn} from $i$ to $j$ is a word between copies of $G$ that
returns the source input $i$ to the opposite output $j$, transmitting
all other source wires unchanged. It preserves a target channel if it
takes its fiber through to the same channel.

\begin{lemma}\label{lem:turn-channel}
For $x\in T$, a turn from $i$ to $j$ preserving $x$ exists whenever
at least one of $i,j$ is not a name of $x$ on its coordinate.
\end{lemma}
\begin{proof}
Use either source direction as forward, of degree $d$,
and write $e$ for the other degree. By conjugating with
the two lifts only the two name matches matter. A coordinate
stabilizer can move its other letters transitively, all letters
in the exceptional case.

Take a random normalized strip as in Section~\ref{sec:arms}.
Count the positive paths of $T$ crossing an internal cut
more than once. At adjacent cuts the two counts sum to
at most $w-M$, since the $M$ paths cross each at least
once, every repeat adds two crossings, and one visit to
the intervening cell accounts for at most two crossings.
Fix a cut with mean count $z\le4$.

Fix $H$ in~\eqref{eq:wire}, with $S=H^c$. For a $(d-1)$-set
$C$, take trials $J_i=C\cup\{i\}$ for $i\notin C$.
Write $L_i R_i$ for the two arms in forward order and
$t_i:J_i^c\to S$ for the reverse bijection. Transport the two sets of source names along their arms
to $J_i$ and $S$. A singleton of $T$ has as color its crossing state. Within each trial
the colors are distinct. If trials $i,k$ share a color,
\[
                         L_i R_k L_k R_i
\]
turns $i$ onto $t_k(i)$ in the numbering of the first
cut, preserving its channel. Indeed $i$ takes the reverse
row at $R_k$, while every other wire passes by normalization.
The target follows the common state to the end of the
other trial and back through its other arm to that state.
The join of guards preserves its fiber by Lemma~\ref{lem:channels}.
This works in either sign.

Choose $H,C$ uniformly and independently. Distinguish a
uniform index $*$. Order the other $e$ indices uniformly
at random and match them uniformly
to $s_i\in S$. Put $t_k(i)=s_i$ for $i\ne k,*$ and
$t_k(*)=s_k$ for $k\ne *$. Fill out the strips as usual.
Each trial has the original law. Conditional on a uniform
ordinary trial's strip, $i$ and $s_i$ are independent uniform
members of $J_i,S$, since $i,*$ can be any members of
$J_i,J_i^c$ and then the matching is determined.
In the special trial $*$ is uniform in $J_*$.

Suppose the desired turn is impossible. Give every singleton
color weight one. In an ordinary trial $i$ give it bonus
$e$ if $i,s_i$ have the required matches. It then occurs
nowhere else. If a destination mismatch is required, give
a special-trial color bonus $e-1$ when $*$ has the required
input match. It can recur only when $s_k$ equals its destination
name, hence at most once. Thus a color has total weight
at most $e+1$.

For a destination mismatch the bonus probabilities in ordinary
and special trials are at least $(e-1)/(de)$ and $1/d$.
For a destination match the input must mismatch, so the
ordinary probability is at least $(d-1)/(de)$. Averaging
over the $e+1$ trials gives
\[
 w\ge(de-z)\left(1+\min\left\{\frac{e-1}{d},
           \frac{e(d-1)}{d(e+1)}\right\}\right)
 \ge \tfrac53(de-4)>4N-1 .
\]
Here $d,e$ are the two nearest degrees at $N=11,12,13$.
\end{proof}

\subsection{Excluding a shared orbit}
\begin{lemma}\label{lem:no-rectangle}
The lifts of Lemma~\ref{lem:smallproduct} at the splits under consideration have disjoint supports.
\end{lemma}
\begin{proof}
In fact at most twelve positions lie outside $T$, since
$M\le4N-2$. Take a direction of degree $d\ge6$. Nest $X=(d-1,2)$
under $G$ as in Section~\ref{sec:mark-test}.
We may send any $x\in T$ to any $y\in T$ while prescribing
both permutations at $X$, even with three opposite wires.

Start with a unit sending $x$ to $y$. At either end we
can move a wire $u$ into a vacancy $v$ by turns $h\to v$,
$u\to h$ in this travel order. Use a spare opposite $h$
avoiding the local channel's name. Both turns preserve
the channel by Lemma~\ref{lem:turn-channel}.
The wire $u$ passes the first turn, returns as $h$ at
the second and then travels forward as $v$. All other
required wires pass unchanged. Three moves exchange two wires.

At the tested input end move one wire so the resulting
vacancy differs from the local tested name. Just inside this
move use that vacancy to route the opposite outputs as
desired. At the other end route the tested outputs.
For each tested move there are two spare opposite wires,
one avoiding the local opposite name.

On the transported lists of Corollary~\ref{cor:anchors}
a first question and a last reply cannot both lie on $T$,
even on different paths. The preceding construction would
fix an exit while its required label varies. Thus every path
uses an outside position and every long path at least two.
A long negative path uses two negative traversals. A long
positive one uses a negative traversal and an end outside $T$.
Since three lists would already need fifteen positions,
there are exactly two lists and
at least $4(d-1)-12$ short paths. Their outside positions are
moved by the tested factor, since a permutation of the
retained letters alone can change each required answer.
At $(7,6)$ we need twelve such positions and have
at most $50-42=8$. At $(6,6)$ the two directions
each need eight positions on disjoint supports.

At $(6,5)$ nest $X$ via $Y=(5,3)$.
A single traversal on $T$ is unaffected at $Y$,
since it can be preserved while prescribing both
permutations. Every affected path thus uses one of the
twelve outside positions. Corollary~\ref{lem:symmetric-small}
and Lemma~\ref{ct:short} give a pair. Thus the copies at
$X$ have opposite signs by Lemma~\ref{lem:saturate}.

Some label has both paths short. Its two opposite marks
outside $T$ each cost six points, exhausting the budget.
Neither orbit can be exceptional, since fixing a mark and
the omitted letter would leave a group of order ten
transitive on the five remaining letters, although the
required answer must stay fixed. Thus both read the
prescribed natural label. Move these marks by the pure
lift, placing the two opposite wires by the other lift.
The four active labels leave two for parity at $G$.
This gives the four-letter tests of
Section~\ref{sec:short-transfer}. Lemma~\ref{lem:pressure}
requires $M+12-w<4$, contrary to $M\ge30+12$, $w=43$.
\end{proof}
\section{The first pair at a nearest split}\label{app:six}
We retain at least two opposite letters, always fixing their
source labels in a lift of the chosen factor alone. We may
apply Lemma~\ref{lem:firstlast} to any two lists of
Corollary~\ref{cor:anchors}. The only extra orbits $E$ in
Lemma~\ref{lem:section} are the exceptional six at degree
five or six and the ten partitions at degree six.

\subsection{Omitting one of six letters}
\begin{lemma}\label{lem:extra-switch}
On six letters the stabilizer of an exceptional point
contains a double transposition $(h\,y)(u\,v)$
for any distinct $h,y$. On five letters every transposition
moves all six Sylow five-subgroups.
\end{lemma}
\begin{proof}
For the first assertion conjugate any involution in the
stabilizer, which acts doubly transitively since fixing
a natural letter leaves a subgroup of order ten transitive
on the other five. For the second, a transposition
normalizing a five-cycle subgroup would either centralize
its generator or invert it. The centralizer is cyclic
of order five, and any inverter exchanges two pairs.
\end{proof}

\begin{lemma}\label{lem:drop-six}
At a guard $G$ suppose the even permutations of six letters
act on two natural copies and one extra orbit $E$, fixing
all other channels. Here $E$ is the exceptional six or the
ten partitions into two triples. Omit one letter, retaining
at least three opposite letters. The resulting guard $F$
has an ordinary pair on the five letters.
\end{lemma}
\begin{proof}
Write $m=|E|$ and omit $h$ with mate $y$.
Use ratios for all ordinary assignments. They induce
$\Sym_5$, since an odd permutation is corrected by
exchanging $h,y$ at the output. Count $z$ affected points
relative to the even subgroup of this ratio group. The support
is at most $12+m\le22$. We can fix all unaffected
points, since an offending orbit costs sixteen, leaving
fewer than ten elsewhere. Thus $z\ge15$ unless we have
a pair by Lemmas~\ref{lem:section} and~\ref{ct:short}.

Vary just even permutations fixing $h$. Every affected
path reads at least one of ten natural or $m$ extra
varying questions. On $E$ the action is on six Sylow
five-subgroups or ten pairs, the partners of $h$.
A path reading once has projected stabilizer containing
that of its question, hence equal by maximality. Indeed even
a pair stabilizer of order six in $\Alt_5$ is maximal
since no point stabilizer contains it.
At least $2z-10-m$ paths read once. If all these readings
are natural, $m=10$, $z=15$ and ten points carry natural
labels. The remaining five carry natural labels too by index. But fifteen
firsts and lasts are impossible since $E$ cannot supply
both.

Hence some single reading is extra. Its orbit has size
$c$ divisible by $m$. A single natural reading there would
force a natural point stabilizer into the extra stabilizer,
impossible by maximality. At most $m$ paths there read once,
so $2c-m\le10+m$, giving $c=m$. On fixing the unaffected
points this orbit still acts transitively, its stabilizer
fixing no letter. Comparing $(5,2)$ by first and last
gives $z\ge10+m$, so every question has a separate path.

Pick an extra path avoiding both natural spare questions.
On the ten, choose one separating $h,y$, among six.
An ordinary assignment preserving that question must
preserve its five-letter label by conjugation. On the
exceptional six, use Lemma~\ref{lem:extra-switch} with
$(h\,y)(u\,v)$, inducing a transposition on five letters.
On partitions exchange the parts, sending $h$ to $y$ and correcting
parity within a part. This changes the partners of $h$,
again impossible.
\end{proof}

\subsection{Two natural copies and one extra orbit}

We shall need the same observation for both five and six letters.
Read an outer direct and inverse pair on $d$ letters by varying
$p\in\Alt_d$ at an inner guard. Suppose the only varying questions
are two natural copies, in either reading, and an extra orbit $E$
of one sign. Use the exceptional six of Section~\ref{sec:smallproduct}
at degree five or six, or the action on the ten partitions into
two triples at degree six. For an inner action on
six letters we may also fix one letter and retain $d=5$. For partitions this gives the action on
the ten pairs by taking the partners of the fixed letter.

\begin{lemma}\label{lem:extra-visits}
Each path of the pair uses exactly its prescribed varying natural question,
in the correct reading. We may count additional disjoint paths
whose exits stay individually fixed. At each assignment at most
one of all these paths visits $E$. We may reduce this to one visit without using
any new positions elsewhere. At a minimum of total visits
at least five positions of $E$ are therefore unused.
\end{lemma}
\begin{proof}
Write $q=d$, $m=|E|$. Contract fixed operations.
At least one end of all $2q$ varying paths is natural
by first and last. Thus each uses just one natural question.
At some assignment one needs no extra question. Indeed
$m<2q$ except for the ten pairs. If all ten paths
always used an extra question, the number of paths of
one sign on the first natural list would be fixed at the
natural end, yet by transitivity its mean would be $5\cdot5/10$.

An immediate link at the other end identifies an entire
list, since every reply can occur at every argument.
With natural replies last this fixes all exits of that
list. With natural questions first it fixes all starts,
using inverse assignments. The argument and reading are
forced by double transitivity.

If just one list is identified, the entire other list
is delayed by $E$. Write $p$ for its required reading.
There are distinct questions $x_i$ and distinct replies
$y_j$ on $E$, $i,j\in[q]$, such that
\[
      p(X)=Y \quad\Longrightarrow\quad p(i)=z(n(j)),
\]
where $(X,Y)=(x_i,y_j)$ or its reverse, $n=p$ or $p^{-1}$,
and $z$ is a fixed bijection. Indeed, with natural replies
last take the first questions and a reply leading to each
natural argument $j$. With natural questions first take
the questions after the natural replies and a reply leading
to each exit. This gives $p^{-1}(j)=z(n^{-1}(i))$ instead,
so invert $p$ and interchange questions with replies.

Write $H_X,H_Y$ for the stabilizers of $X,Y$. Both have
order greater than $q$. For $n=p$, multiplying $p$ on
the right shows that $i,j$ have equal stabilizers in
$H_X$. Holding $X$ fixed and varying the other index
would give identical stabilizers on all letters, impossible.
For $n=p^{-1}$ the stabilizer of $j$ in $H_Y$ fixes the
entire orbit of $p(i)$ by multiplying on the left.
This excludes transitive $H_Y$, leaving only the ten
pairs. There $H_Y$ acts as $\Sym_3$ outside $Y$ and
exchanges the pair according to parity. Thus both
$j,p(i)$ must lie in $Y$. Varying $p$ gives $z(X)=Y$,
impossible with one index fixed.

Hence each path uses its prescribed natural argument
and reading. The segments outside the natural readings
have fixed distinct endpoints. Two cannot visit $E$, since
the first question on one could receive the last reply
of the other. Give the sole visitor its own last reply
at its first question. This leaves at least $m-1\ge5$
extra questions unused at a minimum, even when counting
fixed visits as well.
\end{proof}

\head{Tests on a smaller guard}
At a factor of degree at least four with four opposite routes,
we may use a transported pair or the two active lists of
Lemma~\ref{lem:triple-chart}. In the latter case that lemma gives
the same change on all ordered pairs of letters. If the passive
list is fixed by the changes, compose them to get the ordinary triple tests.
Otherwise it is a direct list carrying the same map. Use
Lemma~\ref{ct:shadow} on three of any four letters,
using a fixed edit if necessary. The simultaneous
symmetric group of the grouped comparison and its changes
act exactly on these lists even when some other unit has a
Klein translation. With an actual pair the ordinary
four-letter tests suffice.

When omitting one active position between guards, keep three
common wires, including any common marks. If the receiving mark
is fresh, keep it as well. Each arm has at least four retained
positions. At the larger guard place the prescribed mark and put
the omission outside the chosen positions. The other positions
can be numbered at the smaller stage, leaving two unmarked
companions to adjust parity even at degree five. If the mate
is specified too, this fixes at most three positions in all.

At most three opposite passages are required. Besides a local
return the other passages are a common return and the approach,
as detailed in Appendix~\ref{app:shifts}. Number these routes
at the caps. For rightward travel the initial approach is
unnecessary.

\subsection{The middle ranks on eleven workers}
Assume $N=11$, so $w=43$ and a full guard has at most
$42$ channels by Lemma~\ref{lem:no-saturation}.

\begin{lemma}\label{lem:five-guard}
At $F=(5,5)$ a lift on fewer than twenty channels yields
a pair or three natural copies.
\end{lemma}
\begin{proof}
Suppose instead that the two natural copies on one side
have an extra six. By Lemma~\ref{lem:same-ranks} we may
compare through $W=(6,5)$ with this side listed first.
Take disjoint minimal lifts there. The six-letter lift
has support of size at most $27$. Indeed if the five
uses fewer than fifteen channels, its pair gives a test,
so $M_W+10-43<5$ and at most $37-10$ remain. Otherwise
at most $42-15$ remain.

Omit $h$ with mate $y$. We show that none of the six
extra paths at $F$ can cross $W$ just once. A single
crossing must read a question whose projected stabilizer
$J\le\Alt_6$, on fixing $h$, lies in the stabilizer of
the required extra label. The latter has order ten.
A natural question is impossible. Indeed if $J$
fixes a letter it is its full stabilizer since a smaller
one costs thirty, and fixing $h$ leaves at least twelve.

If $J$ fixes no letter, twelve other positions are needed
by the first and last comparison at $(6,2)$. Its index
is at most fifteen, leaving only six, ten or fifteen.
At ten it acts transitively with stabilizers of order six.
At fifteen its order is $24$, and dividing by any possible
orbit length at most six cannot give a divisor of ten.
At six the action is exceptional. By Lemma~\ref{lem:extra-switch}
we can fix the question by a lift of $(h\,y)(u\,v)$,
inducing $(u\,v)$ at $F$ and moving every extra label.
This too is impossible.

Thus the first side needs at least $10+3\cdot6=28$ visits.
The second can act outside these sixteen paths' channels
at $F$, by taking commutators to kill the permutations inside
the first side's label fibers. Fifteen further paths would exceed $42$.
Hence this side has a pair. Its ten paths already give
$M_W\ge38$, excluding its test at $W$. But then they
need twenty visits, a contradiction.
\end{proof}

\begin{lemma}\label{lem:five-extra}
At $G=(5,6)$ in either orientation, if neither direction
has a pair then the five cannot have two natural copies
with an extra six.
\end{lemma}
\begin{proof}
Suppose it does. Call this side $A$ and the six $B$.
Take a disjoint minimal lift on $B$.
Keep $A$ and omit one $B$ letter to $F=(5,5)$. Varying
the sixteen $A$ questions gives a lift at $F$ on at
most sixteen positions. It must give a pair. Indeed
Lemma~\ref{lem:five-guard} leaves only three natural
copies as an alternative, but the extra orbit at $G$
cannot supply both a first and a last on these fifteen paths.

At most one direction can be tested, since $M_G\ge16+18$
and the sum of the two costs would be at least $M_G+22-43$.
A test on $A$ requires $M_G\le37$, one on $B$ requires
$M_G\le36$. If the $B$ lift costs less than $24$, it
gives three copies or two with an extra orbit. Thus
at $F$ we have a pair or a grouped triple in $B$.
Minimize visits on the two active lists on either side
jointly over the real permutations. In addition to
at least ten visits per direction, or twenty without
a test, reserve five unused questions on $A$ by
Lemma~\ref{lem:extra-visits} and at least four on $B$
by Lemma~\ref{lem:three-minimum}, the passive real
questions of a grouped triple, or Lemma~\ref{lem:extra-visits}. This gives at least $39$
with a test and $49$ without one, both impossible.

\head{A larger six-letter lift}
Let its support size be $24\le m\le26$. Neither test
is possible. Minimize on the $A$ pair alone with $B$
at identity. Its twenty or more visits use at most
eleven positions of $A$ by Lemma~\ref{lem:extra-visits}.
Varying $B$ gives, off this pair, a lift at $F$ on at
most $42-20-5=17$ positions. Thus $B$ gives a pair
or triple at $F$ by Lemma~\ref{lem:five-guard}.

Every single traversal of a $B$ path reads a natural
position over the required retained letter. Indeed as
above, a nonnatural orbit leaves twelve positions outside
it, so its stabilizer is exceptional or preserves two
triples. On fixing the spare, neither fixes a retained
letter. Nor does a spare natural position.
Write $s\le4$ for the number of natural positions
per letter. Two matched single traversals of a pair would
test $B$. In the preimage of the letter stabilizer the
two marked positions have at most four joint images,
since their signed multiplicities sum to at most four.
Fixing both therefore still projects onto $\Alt_5$ on
the other letters, so we can place the omission and its
mate. A $B$ pair would now take twenty visits. Minimizing
again with the $B$ paths included gives $20+20+5>42$.

With three lists at least twelve of the fifteen $B$ paths
are single at the original minimum, since each longer path
costs two extra visits. Thus $s\ge3$. In the preimage
fixing the spare take the last derived subgroup. It still
projects onto $\Alt_5$ and fixes all $s$ spare positions.
Its orbits on the real natural positions have sizes
divisible by five. At most one moving orbit misses the
twelve singles. Indeed for $s=4$ there are at most eight
unmarked real positions and no other moving orbit. For
$s=3$ fewer than five real positions remain unmarked,
and at most eight positions lie off the natural blocks.
There can be at most one such orbit, an exceptional six
still transitive on fixing the spare.

No first or last visit of an $A$ path to these moving
positions can use an orbit with a single. Otherwise an
$A$ first could receive a $B$ terminal reply or conversely.
Thus at most one $A$ path visits, and we can shorten
it to one visit. Now the $A$ paths use at most eleven
positions in $A$, at most $s+1$ in $B$ and at most
$42-16-24$ elsewhere. Their total is at most $11+5+2=18$,
below twenty.
\end{proof}

\subsection{The first pair at every size}
\begin{proposition}\label{prop:nearest}\label{prop:nearest-small}
At every ordered nearest split on $N\ge11$ workers
at least one direction has a pair.
\end{proposition}
\begin{proof}
Suppose a nearest split $G=(d,e)$ has no pair.
By Lemmas~\ref{lem:split-supports} and~\ref{lem:no-rectangle}
we have disjoint minimal lifts, and
$M_G\le4N-2$ by Lemma~\ref{lem:no-saturation}.
At least one lift costs less than four times its degree.
Each such lift gives a triple or, at six, two natural copies
with an extra orbit. Use Lemma~\ref{lem:section},
excluding the extra orbit at five by Lemma~\ref{lem:five-extra}.
In particular both lifts need at least three times their
degrees. The chosen lifts can still be taken disjoint.
A pure lift on the other side acts within each transported
label, so taking derived subgroups kills this action on sets
of size at most three.

\head{Choosing which letter to omit first}
We record just what we need from the strict cost bounds
in Lemma~\ref{lem:mark-estimate}.
At a nearest split the two bounds sum to $N$. For
the side of degree $d$ we have $d\le 2d-e+1$.

By the strip inequality a test in degree $d$ costs at
least $M_G+2d-w$. Testing both directions would cost at
least $M_G+2N-w\ge N+1$, which is impossible. If one
lift costs at least four times its degree, neither test
is possible. Indeed $M_G\ge3d+4e$ would require costs
at least $d+1$ and $2e-d+1$ respectively.
Thus we may call the directions $A,B$ in such an order
that $A$ has a lift of size below $4d$ but no test.

\head{Omitting one letter}
Omit one $A$ letter, giving $F=(d-1,e)$. A triple gives
a pair or a grouped triple by Lemmas~\ref{ct:short}
and~\ref{lem:triple-chart}. An extra orbit gives a pair
by Lemma~\ref{lem:drop-six}. Either way the counted $A$
paths use or reserve at least $5d-6$ positions at $G$.
Indeed $4(d-1)$ visits are necessary since no test is
possible. For a grouped triple count the unmerged letters
by the contact test. The mate itself needs four visits by
Lemma~\ref{lem:triple-chart}. For a third list reserve
the $d-1$ real questions on its paths, separate from
the active paths even if this list moves. For a pair
minimize the total visits over the even permutations of
the real letters, including any further paths with fixed
exits that we wish to count. Lemma~\ref{lem:three-minimum}
leaves $d-2$ real questions unused, or
Lemma~\ref{lem:extra-visits} leaves at least five extra
positions unused.

Fix this reference and vary only the $B$ lift.
The resulting ratios at $F$ lift $\Alt_e$ alone.
Taking derived subgroups fixes the active $A$ lists pointwise.
Each moving point outside these lists requires a distinct
$B$ question on its reference path, separate from all
the positions just counted. Thus the $B$ lift at $F$
costs at most $M_G-5d+6\le4e+4-d<4e$. Again we get
a pair, a triple, or two natural copies with an extra orbit
at six. For $e=5$ use Lemma~\ref{lem:five-guard}.

\head{Neither test is possible at $G$}
It remains to exclude the $B$ test when the $B$ lift at
$G$ costs less than $4e$. We need only exclude the test
from a pair if $B$ at $F$ has a pair.

For a triple at $G$, at least $2e$ replies lead to $B$ exits of $F$ without another
$B$ question. The first such question on a counted $A$ path
can receive any reply on its list. Hence visits by $A$
are confined to one list and one path, since each counted path
has a fixed distinct exit and the first question on one
visitor could receive the last reply of another. Give the visitor its last reply at
its first question. No $A$ visit is added, so the count
for $A$ overlaps the three lists in at most one position.

With an extra orbit at $G$, a triple at $F$ is impossible
by first and last, since only the twelve natural questions
can supply both. For a pair at $F$, include these paths
in the minimum and apply Lemma~\ref{lem:extra-visits}
also on $B$. Again at most one $B$ position is visited
by $A$. If both guards have an extra orbit, their sizes
must agree. Each of the twelve natural paths at $F$
needs a varying question. Each extra path needs at least
two if the sizes differ, since its stabilizer cannot
contain either other stabilizer. This exceeds the
$12+|E|$ available. At equal sizes every $B$ question
is on a separate $B$ path.

Consequently $M_G\ge5d-7+3e$. The $B$ test would
cost at least $N-6$. Since $e\le N-6$ unless $d=5$,
only $(d,e)=(5,6)$ remains.
Here, unless $B$ has a pair at $F$, there is no
overlap at all. A triple needs all
eighteen questions and extra orbits were just treated.
This raises the necessary cost to six. A test from a
pair at $F$ uses three common labels and a common opposite
route, since all six tested letters are retained, so
Lemma~\ref{lem:mark-estimate} gives the strict bound of
five for it as well.

\head{Passing the obstruction to $F$}
A short $B$ path through $G$ uses a question of its pure
lift whose stabilizer fixes the required letter. Otherwise
the exit could be held fixed while changing its label.
Hence a short pair passes a test to $G$ even without a
section there, using the lift and its inverse for the
mark and the disjoint $A$ lift for the other wires.
If $F$ had a $B$ pair its $4e$ visits would exceed $M_G$
together with the $5d-6$ counted for $A$. Include these
$B$ paths in the minimization when $A$ gives a pair.

For a triple or two natural copies with an extra orbit,
some $B$ letter has all its natural paths short. Otherwise
there would be at least $5e$ visits for $B$, since the
extra orbit has at least $e$ paths. Together with $4(d-1)$
visits for $A$ this exceeds $w$. Thus no test using
natural marks of $B$ is possible at $F$. Move the marks
to that letter by the $F$ lift and undo the move after
the comparison.

\head{Omitting a second letter}
Omit a $B$ letter to $K=(d-1,e-1)$. Each direction at
$K$ gives a pair or a grouped triple, comparing $A$ from
$G$ and $B$ from $F$. The active lists are disjoint. Each active list is preserved
by every unit, and a unit acting trivially on its letters must
fix it pointwise. This holds even if a passive list on four
letters admits translations. Use a
product of two units of $F$ in this comparison. The
first $U_\alpha$ is the comparison through $G$ varying
the $d-1$ real $A$ letters by $\alpha$ and fixing
$B$. The second $V_\beta$ uses the $B$ lift at $F$ to
vary its real letters by $\beta$. Both omissions may
group the spare output with a mate. Each through of the
product uses one through of each unit, matched
bijectively at the join.

Count the paths on the selected lists at $K$.
At each choice of the two permutations normalize the output
again. This lets us take that choice as the reference
without changing the active lists or the long path at a mate. Two active
lists on $A$ require $4(d-1)$ visits at $G$ since a short
pair would test $A$ there. Likewise the two on $B$ require
$4(e-1)$ visits to $V_\beta$, hence to $G$, since a
short pair would test $B$ at $F$. For a grouped triple the mate
already costs four visits.
With an extra orbit the two readings use the natural marks by
Lemma~\ref{lem:extra-visits}.

Minimize total visits to $G$ and $V_\beta$ jointly over
the even real permutations, counting only the two active
lists on each side. Fixing either assignment leaves its two
lists with individually prescribed exits. With $\beta$
fixed, the comparison through $G$ omits one $A$ letter.
With $\alpha$ fixed, the comparison through the second
unit omits one $B$ letter. The other unit forms part of
the fixed wiring in each case. For a triple
reserve the real questions on the passive paths, which
remain separate even at degree four. These questions,
the unused real questions for a pair or the unused extra
positions add at least $d-2$ and $e-2$ on the two sides
respectively. The join matches throughs bijectively on
each sign. Thus a reserved $B$ position at $V_\beta$ is
matched to an uncounted through of $U_\alpha$. Its label,
natural or exceptional, can be moved by the pure $B$ lift
at $G$. Hence it uses a $B$ question there, separate from
all reserved $A$ positions. This contradicts
$M_G\le4N-2$, since
\[
        M_G\ge4(d-1)+4(e-1)+(d-2)+(e-2)=5N-12>4N-2 .\qedhere
\]
\end{proof}
\section{Obtaining the second pair}\label{app:shifts}
\label{sec:one-pair-eleven}

We keep three labels on the side with a pair and every
label on the other side. First we need two ways of turning a wire.

\begin{lemma}[Turning two labels]\label{lem:shift-turn}
Suppose the first side at $(a,b)$ has a pair, where
$a\ge5,b\ge6$. Both sides have pairs at $(a-2,b-2)$.
\end{lemma}
\begin{proof}
Reduce $b$ by two, retaining the first pair by
Lemma~\ref{lem:aligned-small}. Then reduce $a$ twice by
Corollary~\ref{ct:pairchart}. In the turned comparison
of Lemma~\ref{lem:two}, a double transposition exchanging
two retained first labels and the two spares induces one
transposition in each direction. The ratio to the reference
unit moves at most eight channels by the changed-question
count. Four of them belong to the first pair. Take two such
ratios with the same first transposition and overlapping
second ones. Their product fixes the first pair pointwise
and lifts a second-factor three-cycle on at most eight
other channels. Apply Lemma~\ref{ct:short}.
\end{proof}

\begin{lemma}[Passing a wire around the spare]\label{lem:bypass}
Suppose $G$ realizes all even permutations of $q+1$ letters
on $t$ copies alone, and $Y$ has $t$ copies with transport
on $q\ge4$ retained letters. Suppose we omit at least one
opposite letter. Then
\[
                            M_G\ge M_Y+2t .
\]
We can arrange that the $t$ paths at a chosen retained
letter $x$ each use three or more traversals of $G$.
\end{lemma}
\begin{proof}
Write $h$ for the omitted input. In an aligned comparison
turn output $x$ onto the spare opposite letter and send
output $h$ to $x$. At the other end turn the spare into
input $h$, as in Figure~\ref{fig:turn}. For every inner
permutation the result is a bijection. If an input reaches
$x$, it travels around to $h$ and uses its output, with
$h$ interpreted as $x$. If $h$ itself maps to $x$, no
retained input takes this detour.

Take the identity as reference. A rotation on three letters
not including both $x,h$ induces that same rotation with
$h$ replaced by $x$ if present. The $3t$ changed questions
therefore lie on $3t$ distinct paths, exactly the $t$
at each of the three affected letters. Varying the triple
locates the questions at each letter on its own $t$
paths, with those at $h$ on the $t$ paths at $x$.

The directions also agree. A changed direct question
gives the reference reply at the next letter of the cycle.
Its suffix uses no further changed question, so that
the new exit is at the next letter. Only a direct path
can do this, since an inverse path must exit at the preceding
letter. The reverse argument applies to inverse questions.
Thus each path at $x$ traverses $G$ twice in its own
direction, with at least one opposite traversal in between.
\end{proof}

\subsection{Three copies on the second side}

Let $R=(a,b)$ be a nearest split with $a\le b$ and a first
pair. Put
\[
 H=(3,b),\qquad K=(3,b-1),\qquad F=(3,b-2),\qquad r=M_H-6.
\]
The first pair descends to all three guards. The second
pair of Lemma~\ref{lem:shift-turn} passes to $F$ as well.
On reducing just the first degree, a second rotation lifts
on at most six positions, so use Lemma~\ref{ct:short}.

Suppose the second side has three copies at $H$. Both signs
occur. Indeed, compare the second pair at $F$ through $H$,
fixing both spare arrows and varying the other $b-2\ge4$
arrows evenly. Apply Lemma~\ref{lem:three-minimum}.
Grouping one second output at $H$ now gives a pair or a
grouped triple at $K$ by Lemmas~\ref{ct:short}
and~\ref{lem:triple-chart}. With mixed signs two returns
suffice, leaving one wire for a reflected launch.

\head{What a short path gives}
Count the $2a$ first paths at $R$ and $r$ other paths at
$H$ as in Lemma~\ref{lem:nested}. The first pair at $R$
can place any three opposite wires at the three retained
positions. Two letters remain for parity, and this does
not change the other paths.

A single traversal of $H$ from a second pair supplies an
extra list. Matched singles give an ordinary test on the
second side, impossible since Lemma~\ref{lem:pressure}
would give $2a+r\le2N+1$ whereas $r\ge3b$.
This works also through both omissions. In factoring
the reference as in Section~\ref{sec:short-transfer}, the four
test letters at $F$ have distinct representatives at $H$.
At each step use their real inputs and the corresponding
real outputs, one per grouped landing. The section at $H$
can place these four representatives as needed since
$b\ge6$. Singles from two different copies give two lists,
even at different assignments. Each singleton comparison
prescribes just one mark per arm, and the two arms can be
prepared independently.

Thus for $k=0,1,2$ extra lists Lemma~\ref{lem:pressure}
gives respectively
\[
 r-4b+1\le(3-k-1/N)\alpha_a,\qquad
 r\le4b+2,\ 4b,\ 4b-1,
\]
using $\alpha_a<2N/(2N-1)$.

\head{If $K$ has a pair}
Throughout the comparisons from $F$ through $K$ and $H$,
a first rotation changes six exits with only six varying
questions. Thus no other path uses any of those six positions. Each matched pair needs at least four visits.
For either choice of spare arrow minimize visits over the
real assignments of that class. Lemma~\ref{lem:three-minimum}
leaves $b-2$ real positions unused, so $r\ge5(b-1)-1$.
Some path is single since $6(b-1)>4b+2$. Thus $r\le4b$,
leaving only $b=6$ and $r=24$.

At both minima we have exactly twenty visits. Each matched
pair therefore has lengths one and three, and every spare
question is used, since all four unused positions are real.
Suppose every single at these minima uses the same copy.
If it is inverse, every inverse path is single. But the
inverse start at the mate must first ask whichever of
the two grouped outputs is real, a different question
at the two minima. Its first question is fixed.
If the copy is direct, every direct path is single.
Each of the two grouped replies on this copy is real at
one minimum and therefore leads immediately to the mate exit.
Yet both replies occur together, one at the spare question.
This contradicts disjointness. Thus two different lists
supply singles, giving $r\le23$, impossible.

\head{If $K$ has a triple}
Suppose a matched pair at $F$ passes through $K$ in single
visits. By the section at $K$ we can place both marks at
any one letter there. If at some letter all three paths
from $K$ through $H$ are short, both marks pass to $H$,
impossible. Otherwise $r\ge5(b-1)>4b$. At some letter
just one path is long, since $7(b-1)>4b+2$. At least
one of the two marks passes there, giving $r\le4b$.

Thus the pair at $F$ needs $4(b-2)$ visits to $K$ and
reserves $b-3$ positions as before, giving
$M_K-6\ge5(b-2)-1$. The paths outside both systems
at $K$ avoid both at $H$ by Lemma~\ref{op:spare}.
Replacing the $3(b-1)$ second positions at $K$ by the
$3b$ at $H$ adds three, so $r\ge5b-8$.

Some letter at $K$ has all three paths short through $H$.
Otherwise $r\ge M_K-6+2(b-1)>4b+2$. Its two active marks
test the second direction at $H$.

Even for Lemma~\ref{ct:shadow} we need only the three
retained opposite routes on each arm. The two returns
leave one for the reflected launch. In the preimage test
one return is local. Indeed, write $P,P'$ for the emitting
sets in the two trials, with equal receiving sets. For
$x\in P\setminus P'$ choose $c,d\in P^c\cap(P')^c$
for the common return and the approach. The receiving
arm uses the three distinct rows
$(T')^{-1}(x),(T')^{-1}(c),(T')^{-1}(d)$, the first
for the local return. The emitting arm needs only $c,d$.
The letter with three short paths is unmerged, since
the mate has a long path. For a fresh receiving mark we retain three common landings
and put the mark on the fourth input as before. The omitted
position can be put elsewhere and the two unmarked common
companions can be interchanged to correct parity.

The first direction contributes less than four in mean
score by the one-direction calculation in
Lemma~\ref{lem:pressure}. The second contributes less than
$b$ by Lemma~\ref{lem:mark-estimate}. But the strip
requires at least
\[
                   2a+r+2N-w\ge 3b-7>4+b.
\]
This excludes three copies.

\subsection{Moving one letter to the other side}

Write $d=a-1$ and $e=b+1$. The guards used below are
\[
       R=(a,b),\quad J=(d,b),\quad Y=(d-1,b),\quad
       H=(3,b),\quad X=(d,e).
\]
Here $R$ is the original full split, with $a\le b$ and
a first pair. The first pair passes to $J,Y,H$ by
Corollary~\ref{ct:pairchart}, and $Y=H$ when $d=4$.
We need a second pair at $H$. The one-direction count above
gives $M_H-6\le4b+2$ independently of the second action.

\head{A price at the neighboring split}
Whenever the first direction can be tested at $X$ by an
ordinary pair,
\begin{equation}\label{eq:one-shift}
                         M_X+2d-w<3.
\end{equation}
Indeed, use the one-direction proof of
Lemma~\ref{lem:pressure} with $\alpha_d=1$. Two opposite
sets always meet in at least $e-d\ge2$ points. Thus a
name pays at just one label of a fixed mask, and in the
comparison with an adjacent mask only the case $t\ge2$
occurs. If the adjacent mask pays, the mean payment
is at most $(9/4)/e^2<1/N$. For the comparison of opposite
first states choose two opposite inputs outside the
entire active set.

For the price at one label use the array of supports in
Appendix~\ref{sec:slots}. There are no exceptional masks
since opposite sets always meet. We need the maximum score
of the array to have mean at most $c-1$ for $c$ names.
First choose a uniform set of $2d+1$ points, then a uniform
$d$-subset as the emitting set. Given the first set, ignore
all slots whose supports are not contained in it. Apply
the array bound at the smaller half of $2d+1$, whose
constant is below one. For $d=4$ instead enlarge the
emitting set uniformly to a five-set on the eleven points.
This can only increase the score, so use the same bound
at five. This proves~\eqref{eq:one-shift}, since $w/N-1<3$.

\head{The group information we need}
At $H$ the first pair is fixed under every second lift.
So at most $4b+2$ positions remain. For $b\ge7$ use
Lemma~\ref{lem:section}, and for $b=6$ use
Corollary~\ref{lem:symmetric-small}. Thus we have two
to four positions per second label with transport.
If there are at most three they form a section. Two give a pair by
Lemma~\ref{ct:short}. We have already excluded three.

\head{Two copies of each sign}
Suppose there are four. Compare $F=(3,b-2)$ through $H$.
A first rotation
moves six channels at both guards. Hence its six changing
questions lie on six distinct first paths. The paths of the
second pair therefore avoid both first lists at $H$.
Suppose the two signs occur unequally. There must be at least one copy
of each sign since the $b-2$ paths of each sign need
at least that many positions of their sign and only two
positions are unaccounted for. The less frequent sign
has at most $b+2$ positions left.

A single second path through $H$ gives one extra list
and matched singles give a second test, just as in the
preceding subsection. To check this without assuming
a section, take the full preimage of $\Alt_b$ acting on
the second letters alone. A point on the four lists has
stabilizer image the full letter stabilizer, since the
fiber has at most four positions and $\Alt_{b-1}$ has
no proper subgroup of index at most four. The at most
two other positions off the first pair have full stabilizer
image. Thus a single path must read its own letter, since
otherwise a lift fixing that position could change the
required answer. We can move the mark to any letter and
place three companions as needed, using the two spare
letters for parity. For a matched pair use one lift for
both marks. Fixing the mark on the majority sign already
fixes the one on the other sign, which is unique there
at its letter.

Hence there is no matched single, since testing both
directions would give $2a+4b\le2N+1$. There must be some
single, since otherwise each sign needs
$3(b-2)>b+2$ positions. Thus $M_H-6\le4b$ by the
one-list estimate above. Now only $b$ positions of
the minority sign remain, whereas the two paths at each
letter require at least two each way, and $2(b-2)>b$.
This proves that both signs occur twice.

\head{Separating the two actions at $X$}
The $4b$ second paths at $H$ avoid the first pair at
$J$ by Lemma~\ref{op:spare}. Thus each sign at $X$
needs at least $d+2b$ channels, leaving at most
$3d+2e+1<de$ in the other sign. For $d\ge5$ the proof
of Lemma~\ref{lem:split-supports} therefore gives
disjoint lifts of the alternating groups.

For $d=4$ it suffices to lift the Klein group on the
first side. At these ranks $(4,7)$ take a minimal group
over $\Alt_4\times\Alt_7$. Each moving orbit costs at
most $27$ positions and its projected stabilizer is
proper. If the projection onto $\Alt_7$ is full, the
stabilizer image contains that factor, since otherwise
its index is at least $|\Alt_7|$. There are at least
three kernel blocks. The preimage of the second factor
can fix each block pointwise while retaining projection.
Otherwise its action on that block would map onto
$\Alt_7$ with transitive kernel on at most nine points,
impossible by Lemma~\ref{lem:primitivepart}. Intersect
these pointwise stabilizers by perfectness.

On each remaining orbit, project onto the cosets of the
proper second projection of a stabilizer. There are at
least seven cosets, each with at most three points.
The preimage of the first factor acts within these fibers.
Its subgroup fixing them pointwise must still project
onto at least the Klein group. Otherwise its action on
the fibers together would have quotient $\Alt_4$. But
any subgroup of a product of groups $\Sym_3$ has a normal
subgroup of odd order with two-group quotient. This
property passes to quotients and fails for $\Alt_4$.
This proves the required separation.

\head{Counting the second copies at $X$}
For $d\ge5$ a first lift with fewer than $3d$ positions
gives a pair at $X$ by Lemma~\ref{lem:keep-pair} with
$J$. Thus~\eqref{eq:one-shift} leaves the second lift
at most $4e+1$ points outside that pair. Otherwise it
uses at most $w-3d\le5e-3$ points.

At $d=4$, $e=7$ each sign at $X$ needs $d+2b=16$
channels, so the seven's direction has at most $27$.
There is a second pair at $(3,4)$ as above. Thus
$M_X\le42$ by Corollary~\ref{lem:four-seven-free}.
The first lift uses at least eight positions, since
a nonidentity Klein element changes all eight first
paths at $J$. This leaves at most thirty-four points.

In every case Lemma~\ref{lem:section} gives at most
four second copies, since $5e-3\le37$ at $e=8$. This
section remains disjoint from the first lift since it
moves only affected points. Fixing the spare, the $4b$
paths at $H$ need distinct real questions. Hence there
are exactly four copies.

\head{Using the two lifts}
Compare $H$ through $J$ and then $X$, grouping the spare
second letter of $X$ with a mate. At $J$ use a pure first
permutation to correct any change of the first labels in the
inner comparison. Such a correction is available by
Corollary~\ref{ct:pairchart}. It does not alter the second
paths of $H$, since they avoid the first pair at $J$.
Thus we may count those $4b$ paths together with the $2d$
first-pair paths of $J$. Their visits to $X$ are disjoint.

These $4b$ paths exhaust the real questions in both
ordinary classes. The first-pair paths at $J$ avoid even
the spare questions by the proof of Lemma~\ref{op:spare}.
Indeed a spare direct reply on such a path could also
be a real reply on a second path, which cannot lead to
a first-pair exit at $J$. Only $4d-1$ positions remain
for the $2d$ first paths, so one first letter has both
paths short.

This tests the first direction at $X$. A first lift
fixing either port fixes its letter by the answer at $J$.
Thus both ports lie in its support, and we can transport
the marks to every letter. The first pair at $J$ numbers
the other retained letters. Use the second section for
the opposite wires. Consequently~\eqref{eq:one-shift} holds.

Now pass one second wire around the spare first letter in
comparing $X$ with $Y$, as in Lemma~\ref{lem:bypass}.
Put $H$ outside $Y$. We may count the $2(d-1)$ first-pair
paths at $Y$ together with the $4b$ second paths at $H$
as before. Indeed the detour always gives a unit at $Y$,
and its returns already occur at the outer guard.
Apply the three-cycle argument of Lemma~\ref{lem:bypass}
to these $4b$ paths. The labels transported at $H$
suffice even if a unit permutes the four positions at a
label. The four paths at the detour each cost two extra
visits. Thus
\[
              M_X\ge 2(d-1)+4b+8=w-2d+3,
\]
contrary to~\eqref{eq:one-shift}.

\begin{proposition}\label{prop:shifted}
If each ordered nearest split has a pair on at least one
side, then at each such split the two conditions in
Proposition~\ref{prop:access} hold with $t=3$.
\end{proposition}
\begin{proof}
Write $a$ for the size of the side with a pair and $b$ for the
other size. If $a\le b$ we obtained both pairs at $(3,b)$.
If $a=b+1$, apply the hypothesis at $(b,a)$. The
second side has a pair there, or gains one at $(3,a)$
by the first case. Reduce the opposite side to three
if necessary by Lemma~\ref{lem:aligned-small}, then
the second side by one by Corollary~\ref{ct:pairchart}.
The original first pair descends to $(3,b)$ as well.
Lemma~\ref{lem:same-ranks} puts them together.
\end{proof}
\medskip
\keepstart{8}
\phantomsection
\section*{Acknowledgments}
\addcontentsline{toc}{section}{Acknowledgments}
\begingroup\small
I thank my advisor, Christos Kapoutsis, for his guidance and
support. I also thank Adam Ghaida for his help checking the
proof in my earlier work~\cite{Arif2026}.

\head{Use of language models}
I contributed the initial ideas and worked through the proposed
constructions and arguments with OpenAI's Codex Astra Ultra.
Astra developed most of the mathematics presented here, including
the traversal for the upper bound, the permutation comparisons,
and the counting arguments for the lower bound. It also helped
write and run the verification code and prepare the manuscript.
I take responsibility for the paper and any errors.
\par\endgroup
\markboth{}{References}
\phantomsection
\addcontentsline{toc}{section}{References}
\begingroup
\small
\let\paperbibliography\thebibliography
\renewcommand{\thebibliography}[1]{%
  \paperbibliography{#1}\setlength{\itemsep}{1.1pt}\setlength{\parsep}{0pt}}

\endgroup

\begin{thebibliography}{10}

\bibitem{Arif2026}
Sudais Arif.
\newblock A factor-two lower bound for complementing two-way deterministic finite automata.
\newblock Preprint, \href{https://arxiv.org/abs/2610.18897}{arXiv:2610.18897}, 2026.

\bibitem{Birget1989}
Jean-Camille Birget.
\newblock Concatenation of inputs in a two-way automaton.
\newblock {\em Theoret. Comput. Sci.}, 63:141--156, 1989.
\newblock \href{https://doi.org/10.1016/0304-3975(89)90075-3}{\nolinkurl{doi:10.1016/0304-3975(89)90075-3}}.

\bibitem{DixonMortimer1996}
John~D. Dixon and Brian Mortimer.
\newblock {\em Permutation Groups}, volume 163 of {\em Graduate Texts in Mathematics}.
\newblock Springer, New York, 1996.
\newblock \href{https://doi.org/10.1007/978-1-4612-0731-3}{\nolinkurl{doi:10.1007/978-1-4612-0731-3}}.

\bibitem{GMP}
Viliam Geffert, Carlo Mereghetti, and Giovanni Pighizzini.
\newblock Complementing two-way finite automata.
\newblock {\em Inform. Comput.}, 205(8):1173--1187, 2007.
\newblock \href{https://doi.org/10.1016/j.ic.2007.01.008}{\nolinkurl{doi:10.1016/j.ic.2007.01.008}}.

\bibitem{Hall1935}
Philip Hall.
\newblock On representatives of subsets.
\newblock {\em J. London Math. Soc.}, 10:26--30, 1935.
\newblock \href{https://doi.org/10.1112/jlms/s1-10.37.26}{\nolinkurl{doi:10.1112/jlms/s1-10.37.26}}.

\bibitem{Howie1995}
John~M. Howie.
\newblock {\em Fundamentals of Semigroup Theory}, volume~12 of {\em London Math. Soc. Monographs, New Series}.
\newblock Clarendon Press, Oxford, 1995.
\newblock \href{https://doi.org/10.1093/oso/9780198511946.001.0001}{\nolinkurl{doi:10.1093/oso/9780198511946.001.0001}}.

\bibitem{JiraskovaOkhotin2017}
Galina Jir{\'a}skov{\'a} and Alexander Okhotin.
\newblock On the state complexity of operations on two-way finite automata.
\newblock {\em Inform. Comput.}, 253:36--63, 2017.
\newblock \href{https://doi.org/10.1016/j.ic.2016.12.007}{\nolinkurl{doi:10.1016/j.ic.2016.12.007}}.

\bibitem{Kapoutsis2005}
Christos Kapoutsis.
\newblock Removing bidirectionality from nondeterministic finite automata.
\newblock In {\em {MFCS} 2005}, volume 3618 of {\em {LNCS}}, pages 544--555. Springer, 2005.
\newblock \href{https://doi.org/10.1007/11549345_47}{\nolinkurl{doi:10.1007/11549345_47}}.

\bibitem{Kapoutsis2018}
Christos~A. Kapoutsis.
\newblock Optimal {2DFA} algorithms for one-way liveness on two and three symbols.
\newblock In {\em Adventures Between Lower Bounds and Higher Altitudes}, volume 11011 of {\em {LNCS}}, pages 33--48. Springer, 2018.
\newblock \href{https://doi.org/10.1007/978-3-319-98355-4_3}{\nolinkurl{doi:10.1007/978-3-319-98355-4_3}}.

\bibitem{kuncokhotin2020}
Michal Kunc and Alexander Okhotin.
\newblock Reversibility of computations in graph-walking automata.
\newblock {\em Inform. Comput.}, 275:104631, 2020.
\newblock \href{https://doi.org/10.1016/j.ic.2020.104631}{\nolinkurl{doi:10.1016/j.ic.2020.104631}}.

\bibitem{Lubell1966}
David Lubell.
\newblock A short proof of {Sperner}'s lemma.
\newblock {\em J. Combin. Theory}, 1(2):299, 1966.
\newblock \href{https://doi.org/10.1016/S0021-9800(66)80035-2}{\nolinkurl{doi:10.1016/S0021-9800(66)80035-2}}.

\bibitem{martynovaokhotin2021}
Olga Martynova and Alexander Okhotin.
\newblock Lower bounds for graph-walking automata.
\newblock In {\em {STACS} 2021}, volume 187 of {\em {LIPIcs}}, pages 52:1--52:13. Schloss Dagstuhl, 2021.
\newblock \href{https://doi.org/10.4230/LIPIcs.STACS.2021.52}{\nolinkurl{doi:10.4230/LIPIcs.STACS.2021.52}}.

\bibitem{OpenAIComplementation2026}
{OpenAI}.
\newblock An exponential state lower bound for two-way nondeterministic complementation.
\newblock Preprint, \href{https://github.com/openai/math/blob/main/preprints/An-exponential-state-lower-bound-for-two-way-nondeterministic-complementation-September-25-2026/paper.pdf}{\mbox{OpenAI Math (PDF)}}, September 2026.

\bibitem{OpenAILiveness2026}
{OpenAI}.
\newblock An exponential two-way deterministic state lower bound for one-way liveness.
\newblock Preprint, \href{https://github.com/openai/math/blob/main/preprints/An-exponential-two-way-deterministic-state-lower-bound-for-one-way-liveness-September-25-2026/main.pdf}{\mbox{OpenAI Math (PDF)}}, September 2026.

\bibitem{Pighizzini2012}
Giovanni Pighizzini.
\newblock Two-way finite automata: Old and recent results.
\newblock {\em {EPTCS}}, 90:3--20, 2012.
\newblock \href{https://doi.org/10.4204/EPTCS.90.1}{\nolinkurl{doi:10.4204/EPTCS.90.1}}.

\bibitem{RabinScott1959}
Michael~O. Rabin and Dana Scott.
\newblock Finite automata and their decision problems.
\newblock {\em {IBM} J. Res. Dev.}, 3(2):114--125, 1959.
\newblock \href{https://doi.org/10.1147/rd.32.0114}{\nolinkurl{doi:10.1147/rd.32.0114}}.

\bibitem{SakodaSipser1978}
William~J. Sakoda and Michael Sipser.
\newblock Nondeterminism and the size of two way finite automata.
\newblock In {\em Proc. 10th {ACM} Symposium on Theory of Computing}, STOC '78, pages 275--286. ACM, 1978.
\newblock \href{https://doi.org/10.1145/800133.804357}{\nolinkurl{doi:10.1145/800133.804357}}.

\bibitem{Shepherdson1959}
J.~C. Shepherdson.
\newblock The reduction of two-way automata to one-way automata.
\newblock {\em {IBM} J. Res. Dev.}, 3(2):198--200, 1959.
\newblock \href{https://doi.org/10.1147/rd.32.0198}{\nolinkurl{doi:10.1147/rd.32.0198}}.

\bibitem{Sipser1980}
Michael Sipser.
\newblock Halting space-bounded computations.
\newblock {\em Theoret. Comput. Sci.}, 10(3):335--338, 1980.
\newblock \href{https://doi.org/10.1016/0304-3975(80)90053-5}{\nolinkurl{doi:10.1016/0304-3975(80)90053-5}}.

\bibitem{Sperner1928}
Emanuel Sperner.
\newblock Ein {Satz} {\"u}ber {Untermengen} einer endlichen {Menge}.
\newblock {\em Math. Z.}, 27:544--548, 1928.
\newblock \href{https://doi.org/10.1007/BF01171114}{\nolinkurl{doi:10.1007/BF01171114}}.

\bibitem{Yan2008}
Qiqi Yan.
\newblock Lower bounds for complementation of {$\omega$}-automata via the full automata technique.
\newblock {\em Log. Methods Comput. Sci.}, 4(1):5:1--5:20, 2008.
\newblock \href{https://doi.org/10.2168/LMCS-4(1:5)2008}{\nolinkurl{doi:10.2168/LMCS-4(1:5)2008}}.

\end{thebibliography}
\end{document}